\pdfoutput=1
\documentclass[11pt]{article}

\usepackage{epsfig,latexsym,amsfonts,amsmath,amsthm,amssymb,amsbsy,multirow,slashed,wasysym,textcomp,cite,comment,subfigure,wrapfig,datetime,mathtools,cancel,mathrsfs,pict2e}
\usepackage{datetime2}
\usepackage[font={footnotesize,sl},bf]{caption}

\usepackage{braket}
\usepackage{setspace}
\usepackage{tikz}
\usetikzlibrary{math}
\usetikzlibrary{calc}
\usetikzlibrary{decorations.pathreplacing}
\usetikzlibrary{decorations.pathmorphing}
\usetikzlibrary{decorations.markings}
\usetikzlibrary{arrows.meta}
\usetikzlibrary{positioning}

\usepackage{xcolor}
\definecolor{oldmauve}{rgb}{0.4, 0.19, 0.28}
\definecolor{pansypurple}{rgb}{0.47, 0.09, 0.29}
\definecolor{burgundy}{rgb}{0.5, 0.0, 0.13}
\definecolor{carminepink}{rgb}{0.92, 0.3, 0.26}
\definecolor{blue(pigment)}{rgb}{0.2, 0.2, 0.6}
\definecolor{darkseagreen}{rgb}{0.56, 0.74, 0.56}
\definecolor{darkspringgreen}{rgb}{0.09, 0.45, 0.27}
\definecolor{ceruleanblue}{rgb}{0.16, 0.32, 0.75}

\definecolor{navyblue}{RGB}{0,0,128}

\numberwithin{equation}{section}

\def\bea{\begin{eqnarray}}
\def\eea{\end{eqnarray}}
\newcommand{\beq}{\begin{eqnarray}}
\newcommand{\eqq}{\end{eqnarray}}
 \newcommand{\badat}{\begin{alignedat}}
 \newcommand{\eadat}{\end{alignedat}}

\newcommand{\eal}[1]{\be \begin{aligned} #1 \end{aligned}\end{equation}} 
\newcommand{\eqn}[1]{\be #1 \end{equation}} 
\newcommand{\eqa}[1]{\bea  #1\end{eqnarray}}

\long\def\new#1\endnew{{\bf #1}}		
\long\def\del#1\enddel{}

\def\del{\partial}

\newcommand{\be}{\begin{eqnarray}}
\newcommand{\en}{\end{eqnarray}}

\numberwithin{equation}{section} % equation numbers follow sections

\usepackage{pict2e}
\makeatletter
\newcommand{\loplus}{\mathbin{\mathpalette\dog@lsemi{+}}}
\newcommand{\dog@lsemi}[2]{\dog@semi{#1}{#2}{270,90}}
\newcommand{\dog@semi}[3]{%
  \begingroup
  \sbox\z@{$\m@th#1#2$}%
  \setlength{\unitlength}{\dimexpr\ht\z@+\dp\z@\relax}%
  \makebox[\wd\z@]{\raisebox{-\dp\z@}{%
    \begin{picture}(1,1)
    \linethickness{\variable@rule{#1}}
    \roundcap
    \put(0.5,0.5){\makebox(0,0){\raisebox{\dp\z@}{$\m@th#1#2$}}}
    \put(0.5,0.5){\arc[#3]{0.5}}
    \end{picture}%
  }}%
  \endgroup
}
\newcommand{\variable@rule}[1]{%
  \fontdimen8  
  \ifx#1\displaystyle\textfont3\else
    \ifx#1\textstyle\textfont3\else
      \ifx#1\scriptstyle\scriptfont3\else
        \scriptscriptfont3\relax
  \fi\fi\fi
}
\makeatother

\author{}
\numberwithin{equation}{section} % equation numbers follow sections
\usepackage{hyperref}
\usepackage{orcidlink}

\begin{document}

\begin{titlepage}

  \thispagestyle{empty}

 \begin{flushright}
%NORDITA 2022-084 \\
% UUITP-55/22 \\
 \end{flushright}

%\vskip2cm

  \begin{center}

%{\Large\textbf{Flat Space/Carrollian Limit of AdS/CFT Spinning Correlators}}

{\LARGE\textbf{Spinning Carrollian Correlators}}

\vskip1cm 
Junxi Ma$^\dagger$\footnote{\fontsize{8pt}{10pt}\selectfont\ \href{mailto:junxi.ma@durham.ac.uk}{junxi.ma@durham.ac.uk}
},\quad
Romain Ruzziconi$^\star$\footnote{\fontsize{8pt}{10pt}\selectfont\ \href{mailto:romainruzziconi@fas.harvard.edu}{romainruzziconi@fas.harvard.edu}
}

\vskip0.5cm

\normalsize
\medskip

$^\dagger$\textit{Department of Mathematical Sciences, Durham University \\
Stockton Road, Durham DH1 3LE, UK}

\vspace{2mm}

$^\star$\textit{Center for the Fundamental Laws of Nature, Harvard University \\
17 Oxford Street, Cambridge, MA 02138, USA} \\

\vspace{2mm}

$^\star$\textit{Black Hole Initiative, Harvard University \\
20 Garden Street, Cambridge, MA 02138, USA}

\vspace{2mm}

$^\star$\textit{Centre de Physique Théorique, École polytechnique, CNRS\\
91128 Palaiseau Cedex, France}

\vspace{2mm}

\end{center}

\vskip0.5cm

\abstract{We study the Carrollian limit of spinning conformal primary representations and their correlators in CFT$_3$. We classify the spinning conformal Carrollian primary multiplets that arise in this limit depending on the relative scalings of their components and determine the form of their two- and three-point functions. We find electric and magnetic branches, as well as a decoupling between temporal and purely transverse components. Applying this analysis to spinning holographic correlators in AdS$_4$/CFT$_3$, we recover Carrollian amplitudes for massless spinning particles, namely their flat-space scattering amplitudes expressed in position space at null infinity. Taking the flat-space limit of the Witten diagrams directly in position space reproduces these amplitudes, providing a strong consistency check of the correspondence between the bulk and boundary limits. Our analysis also clarifies how the transverse components of a conformal Carrollian primary multiplet at $\mathscr{I}$ encode the two helicities of a massless bulk field, and how flat-space propagators enter both the computation of Carrollian amplitudes and the Kirchhoff--d'Adh\'emar formula for holographic bulk reconstruction.}

\end{titlepage}
\setcounter{page}{2}

\setcounter{tocdepth}{3}
\tableofcontents

\section{Introduction}

The Carrollian group is obtained as a contraction of the Poincar\'e
group by taking the speed of light to zero, $c\to0$~\cite{Levy1965}.
This is the opposite limit to the more familiar non-relativistic
Galilean contraction, in which $c\to\infty$. The conformal Carrollian
group is an infinite-dimensional conformal extension of the Carrollian
group. It is isomorphic
to the Bondi--Metzner--Sachs group \cite{Duval:2014uva}, the asymptotic symmetry group
of gravity in asymptotically flat spacetimes \cite{Bondi:1962px,Sachs:1962wk,Sachs:1962zza}. As such, theories
invariant under the conformal Carrollian group, referred to as
Carrollian CFTs, have recently come to play a central role in the
codimension-one formulation of flat-space holography. More precisely,
the Carrollian holography proposal suggests that gravity in a
four-dimensional asymptotically flat spacetime is dual to a
three-dimensional Carrollian CFT living at its null infinity
$\mathscr{I}$~\cite{Ruzziconi:2026bix}.

 A central motivation for this proposal is its relation to AdS/CFT
\cite{Maldacena:1997re,Gubser:1998bc,Witten:1998qj}, through a
correspondence between the flat-space limit in the AdS bulk,
$\ell\to\infty$, and the Carrollian limit in the dual boundary theory,
$c\to0$. This correspondence was first explored at the level of
classical solutions of Einstein's equations and their holographic
interpretation
\cite{Barnich:2012aw,Ciambelli:2018wre,Compere:2019bua,Campoleoni:2023fug,Geiller:2022vto,Bekaert:2026cib}.
It was subsequently established for holographic correlators describing
bulk scalar interactions. In position space, the flat-space limit of
tree-level Witten diagrams was shown to agree with the Carrollian limit
of the corresponding Lorentzian CFT correlators~\cite{Alday:2024yyj}.
We also refer to
\cite{deGioia:2022fcn,deGioia:2023cbd,Bagchi:2023fbj,Bagchi:2023cen,Marotta:2024sce,Kraus:2024gso,deGioia:2024yne,deGioia:2025mwt,Kulkarni:2025qcx,Surubaru:2025fmg,Adamo:2025bfr,Marotta:2025qjh,Berenstein:2025tts,VicenteMarto:2026soj,Nguyen:2026rwt,Nguyen:2026dpa,Bagchi:2026bka}
for related developments.

The resulting Carrollian CFT correlators encode the scattering
amplitudes of massless bulk scalars in a position-space basis at null
infinity $\mathscr{I}$. For this reason, they are referred to as
Carrollian amplitudes
\cite{Donnay:2022aba,Bagchi:2022emh,Donnay:2022wvx,Mason:2023mti}, see also \cite{Banerjee:2019prz,Salzer:2023jqv,Nguyen:2023miw,Liu:2024nfc,Stieberger:2024shv,Ruzziconi:2024zkr,Kulp:2024scx, Nguyen:2025sqk,Ammon:2025jmy,Ammon:2026svb, Majumdar:2026grd}.
The flat-space/Carrollian limit correspondence therefore provides a
controlled route towards a holographic description of asymptotically
flat gravity starting from explicit realisations of
AdS/CFT~\cite{Lipstein:2025jfj}. In top-down examples, a further
subtlety arises when the radius of the compact space scales with the
AdS radius, so that the extra dimensions decompactify in the
flat-space limit. This issue was recently addressed in
\cite{Eden:2026ulx} using master correlators in AdS$_5\times$S$^5$
that encode the entire tower of Kaluza--Klein modes on the sphere. Taking a careful order of limits allows one to recover the flat-space supergravity amplitudes with unrestricted
ten-dimensional kinematics.

Non-relativistic CFTs based on conformal extensions of Galilean symmetry
have been studied extensively
\cite{Niederer:1972zz,Hagen:1972pd,Henkel:1993sg,Mehen:1999nd,Nishida:2007pj,Nishida:2010tm,Golkar:2014mwa,Goldberger:2014hca}
and have found applications in holography
\cite{Son:2008ye,Balasubramanian:2008dm,Goldberger:2008vg,Maldacena:2008wh,Taylor:2008tg,Volovich:2009yh}.
Their Carrollian counterparts, on the other hand, have only recently attracted wider attention, in part because of the connection to flat-space holography described above. Representations of the conformal Carrollian
algebra and the associated primary fields have been studied in
\cite{Bagchi:2016bcd,Bagchi:2019xfx,Chen:2021xkw,Saha:2023hsl}, and their
realisation at null infinity was discussed in~\cite{Donnay:2022wvx,Nguyen:2023vfz,Ruzziconi:2026isv}.
The constraints that the conformal Carrollian Ward identities impose
on two- and three-point functions were analysed in
\cite{Chen:2021xkw,Bagchi:2022emh,Donnay:2022wvx,Nguyen:2023miw}.
The Carrollian operator product expansion has also been studied through
the collinear limits of scattering amplitudes~\cite{Mason:2023mti}
and directly from conformal Carrollian symmetry~\cite{Nguyen:2025sqk}.
We also refer to
\cite{Basu:2018dub,Bagchi:2019xfx,Bagchi:2019clu,Gupta:2020dtl,Grumiller:2020elf,Henneaux:2021yzg,Chen:2023pqf,Hao:2021urq,Hao:2022xhq,Rivera-Betancour:2022lkc,Baiguera:2022lsw,Hidalgo:2026ggx,Ecker:2024czx,Grumiller:2025rtm,Bagchi:2024efs,Bagchi:2026emg}
for explicit constructions of Carrollian field theories.

The goals of this paper are fourfold. We aim to \emph{(i)} determine how
spinning conformal primary representations reorganise into multiplets of
the conformal Carrollian algebra in the $c\to0$ limit, \emph{(ii)} study
the Carrollian limit of their two- and three-point functions,
\emph{(iii)} refine the flat-space holographic dictionary for massless
spinning fields and clarify its relation to the AdS/CFT dictionary, and
\emph{(iv)} take the flat-space limit of spinning Witten diagrams,
thereby extending the correspondence between the flat-space limit in
the bulk and the Carrollian limit at the boundary to spinning correlators.

To address these questions, the paper is organised as follows.

\vspace{-0.5cm}

\paragraph{Conformal Carrollian primary multiplets
(Sec.~\ref{secc:Conformal Carrollian primary multiplets}).}
First, we study spinning conformal Carrollian multiplets, building on
earlier work on Carrollian representations and their
correlators~\cite{Bagchi:2016bcd,Bagchi:2019xfx,Chen:2021xkw,Nguyen:2023vfz,Saha:2023hsl}. Starting from a spinning
conformal primary in CFT$_3$, we systematically determine how the
relative scalings of its components with $c$ determine the multiplet
obtained in the Carrollian limit. We classify all possibilities of multiplets obtained in the limit
and focus on two of them, which we call the lower and upper multiplets.
For each, we use the global conformal Carrollian Ward identities to
determine the allowed two-point functions of its components. We identify
their electric and magnetic branches and show how components carrying temporal
$u$ indices decouple from the purely spatial components. We also study how current conservation is realised in the limit.

\paragraph{Carrollian limit of spinning correlators
(Sec.~\ref{sec:spinning-correlators}).}
Second, we take the Carrollian limit directly in the two-point functions
of spinning CFT$_3$ primaries. With the appropriate electric or magnetic
scaling, we recover the structures obtained in the preceding section
from the Ward identities. We then extend the analysis to spinning
three-point functions using the conformal tensor structures
of~\cite{Costa:2011mg}, focusing on the electric branch of the lower
multiplet. We specialise the result to three structures of holographic
interest. The first corresponds to a gauge field coupled to two
scalars~\cite{Costa:2014kfa}, while the other two arise from the cubic
Yang--Mills interaction and the higher-derivative $F^3$
interaction~\cite{Baumann:2024ttn}.

\paragraph{Spinning Carrollian amplitudes
(Sec.~\ref{sec:Spinning Carrollian amplitudes}).}
Third, we revisit the holographic description of massless spinning
particles in flat space. At null infinity, their radiative data
transform as conformal Carrollian primary singlets of dimension
$\Delta=1$~\cite{Donnay:2022wvx,Nguyen:2023vfz,Mason:2023mti}. By contrast, in
AdS$_4$, a massless field of integer spin $s\geq1$ is dual to a
conserved spin-$s$ primary of dimension $\Delta=s+1$. We reconcile
these descriptions by identifying the two extreme-helicity transverse components
of the electric lower multiplet with the $s$-th time derivatives of
the dimension-one radiative boundary fields. These are the spatial components with all
indices along $z$ or all along $\bar z$. The decoupling of components
carrying $u$ indices in the leading radiative correlators explains why
the two helicities transform as singlets in scattering amplitudes.
For spin one, we give explicit flat-space bulk-to-bulk and
bulk-to-boundary propagators and use them to compute Carrollian
amplitudes from position-space diagrams. We also show how the bulk-to-boundary propagators enter the
Kirchhoff--d'Adh\'emar formula~\cite{Penrose:1980yx,Penrose:1985bww},
which reconstructs a free massless field from its radiative data at
null infinity.

\paragraph{Flat-space limit in the bulk
(Sec.~\ref{sec:Flat-space limit in the bulk}).}

Fourth, we study the flat-space limit of spinning holographic
correlators. Earlier work extracted flat-space gluon and graviton
amplitudes from momentum-space correlators of conserved currents and
stress tensors~\cite{Raju:2012zr,Raju:2012zs,Farrow:2018yni,Jain:2022ujj,Marotta:2024sce}.
Flat-space limits have also been studied in Mellin space for correlators
with spinning external operators~\cite{Goncalves:2014rfa,Chu:2023pea}. Here we take the limit entirely in
position space, extending the scalar analysis of~\cite{Alday:2024yyj}.
We show that the AdS bulk-to-bulk and bulk-to-boundary propagators reduce to their flat-space counterparts. The three cubic Witten
diagrams considered here then reduce diagram by diagram to the
position-space diagrams of Section~\ref{sec:feynman-rules}. This makes
the correspondence between the bulk flat-space limit and the boundary
Carrollian limit explicit. Finally, the flat-space limit of the bulk-to-boundary propagator
in the GKPW prescription~\cite{Gubser:1998bc,Witten:1998qj} yields the
kernel entering the Kirchhoff--d'Adh\'emar
formula~\cite{Penrose:1980yx,Penrose:1985bww}. By reconstructing a free
massless field from its radiative data at null infinity, this formula
provides the flat-space analogue of Lorentzian bulk reconstruction
in AdS/CFT~\cite{Hamilton:2006az,Kabat:2012hp}.

In Section~\ref{sec:Conclusion}, we summarise our results and discuss
directions for future work. Several appendices provide technical
details of the derivations.

\section{Conformal Carrollian primary multiplets}
\label{secc:Conformal Carrollian primary multiplets}

\subsection{Symmetry generators}

We begin by taking the Carrollian limit of the generators of
$\mathfrak{so}(3,2)$, the conformal algebra of a Lorentzian CFT$_3$. We write the spacetime coordinates $x^a= (cu, z, \bar{z})$, where $u\in \mathbb{R}$ and $z \in \mathbb{C}$, in which the flat space metric takes the form
\begin{equation}\label{eq:bondi-metric}
ds^2=\eta_{ab}\,dx^a dx^b
    =-(dx^0)^2+2\,dx^1dx^2
    =-c^2du^2+2\,dz\,d\bar z.
\end{equation}  A conformal Killing vector $\xi^a$ for this metric satisfies
\begin{equation}\label{eq:cke}
-c^2\,\partial_z\xi^u + \partial_u\xi^{\bar z} = 0 ,\quad
-c^2\,\partial_{\bar z}\xi^u + \partial_u\xi^{z} = 0 ,\quad
\partial_u\xi^u = \tfrac12\!\left(\partial_{\bar z}\xi^{\bar z} + \partial_z\xi^z\right),\quad \partial_z\xi^{\bar z}  = \partial_{\bar z}\xi^{z}=0 .
\end{equation}
Writing $\partial\equiv\partial_z$ and
$\bar\partial\equiv\partial_{\bar z}$, the most general solution of
\eqref{eq:cke} for $c\neq0$ is
\begin{align}
\xi^u
&=
T+\frac{u}{2}\bigl(\partial Y+\bar\partial\bar Y\bigr)
+\frac{c^2u^2}{2}\,\partial\bar\partial T,
\nonumber\\
\xi^z
&=
Y+c^2u\,\bar\partial T
+\frac{c^2u^2}{4}\,\bar\partial^2\bar Y,
\qquad
\xi^{\bar z}
=
\bar Y+c^2u\,\partial T
+\frac{c^2u^2}{4}\,\partial^2Y.
\label{eq:general-CKV}
\end{align}
Here the parameters $T=T(z,\bar z)$, $Y=Y(z)$, and
$\bar Y=\bar Y(\bar z)$ satisfy
\begin{equation}
\partial^2T=\bar\partial^2T=0,
\qquad
\partial^3Y=\bar\partial^3\bar Y=0.
\label{eq:general-CKV-constraints}
\end{equation} Thus,
\eqref{eq:general-CKV} contains ten real parameters, as expected for
$\mathfrak{so}(3,2)$. This algebra is generated by evaluating the Lie bracket 
\begin{equation}\label{eq:modified-bracket}
\big[\xi_1(T_1,Y_1,\bar Y_1),\,\xi_2(T_2,Y_2,\bar Y_2)\big]
 = \xi_{12}(T_{12},Y_{12},\bar Y_{12}) ,
\end{equation}
yielding
\begin{align}
T_{12}
&=
Y_1\partial T_2
+\bar Y_1\bar\partial T_2
-\frac{1}{2}
\left(
\partial Y_1+\bar\partial\bar Y_1
\right) T_2
-(1\leftrightarrow2),
\nonumber\\
Y_{12}
&=
Y_1\partial Y_2
+c^2T_1\bar\partial T_2
-(1\leftrightarrow2),
\nonumber\\
\bar Y_{12}
&=
\bar Y_1\bar\partial\bar Y_2
+c^2T_1\partial T_2
-(1\leftrightarrow2).
\label{eq:finite-c-parameter-bracket}
\end{align}
Each conformal generator is obtained by substituting
the corresponding triple $(T,Y,\bar Y)$ into Eq.~\eqref{eq:general-CKV}.

\begin{table}[t]
\centering
\renewcommand{\arraystretch}{1.25}
\begin{tabular}{l c}
\hline
Conformal generator & $(T,Y,\bar Y)$ \\
\hline
Time translation $H$
& $(1,0,0)$
\\
Spatial translation $P$
& $(0,1,0)$
\\
Spatial translation $\bar P$
& $(0,0,1)$
\\
Spatial rotation $J$
& $(0,z,-\bar z)$
\\
Boost $B$
& $(z,0,0)$
\\
Boost $\bar B$
& $(\bar z,0,0)$
\\
Dilatation $D$
& $(0,z,\bar z)$
\\
Temporal special conformal transformation $K_u$
& $(z\bar z,0,0)$
\\
Spatial special conformal transformation $K$
& $(0,z^2,0)$
\\
Spatial special conformal transformation $\bar K$
& $(0,0,\bar z^2)$
\\
\hline
\end{tabular}
\caption{Conformal generators and their corresponding parameters
$(T,Y,\bar Y)$.}
\label{tab:conformal-generators}
\end{table}

In these coordinates, the Carrollian limit is implemented by taking $c\to 0$. The metric \eqref{eq:bondi-metric} becomes degenerate in the limit, 
\begin{equation} \label{degenerate metric}
    ds^2_C = 0 du^2 + 2 dz d\bar z,   
\end{equation}
and the equations \eqref{eq:cke} become the conformal Carrollian Killing equations: 
\begin{equation}\label{eq:ckeCarr}
 \partial_u\xi^{\bar z}_{\mathrm C} = 0 ,\quad
 \partial_u\xi^{z}_{\mathrm C} = 0 ,\quad
\partial_u\xi^u_{\mathrm C} = \tfrac12\!\left(\partial_{\bar z}\xi^{\bar z}_{\mathrm C} + \partial_z\xi^z_{\mathrm C}\right),\quad \partial_z\xi^{\bar z}_{\mathrm C}  = \partial_{\bar z}\xi^{z}_{\mathrm C}=0 .
\end{equation}
The most general solution to these equations is
\begin{align}
\xi^u_{\mathrm C}
&=
T(z,\bar z)
+\frac{u}{2}
 \bigl(\partial Y(z)+\bar\partial\bar Y(\bar z)\bigr),\qquad
\xi^z_{\mathrm C}
=
Y(z),
\qquad
\xi^{\bar z}_{\mathrm C}
=
\bar Y(\bar z).
\label{eq:general-Carrollian-CKV}
\end{align}
Here $T(z,\bar z)$ is arbitrary, while $Y(z)$ and
$\bar Y(\bar z)$ are arbitrary holomorphic and antiholomorphic
functions, respectively. This gives the infinite-dimensional
conformal Carrollian algebra. By contrast, the regular $c\to0$ limit
of \eqref{eq:general-CKV} retains the polynomial restrictions
\eqref{eq:general-CKV-constraints} and yields its finite-dimensional
contracted subalgebra, sometimes referred to as the global conformal Carrollian algebra \cite{Ruzziconi:2026bix}. The explicit form of the generators of this algebra is obtained by plugging the values of the parameters of Table \ref{tab:conformal-generators} into \eqref{eq:general-Carrollian-CKV}.

\subsection{Scalar}

We now implement the Carrollian limit on the transformation
laws of conformal primaries. In this process, we show how a relativistic
conformal primary multiplet reorganizes into conformal Carrollian primary
multiplets and recover the intrinsic Carrollian CFT definitions
\cite{Bagchi:2019xfx,Donnay:2022wvx,Saha:2023hsl,Nguyen:2023vfz,Chen:2023pqf}.
See also Section~6.1 of \cite{Ruzziconi:2026bix} for a review of these representations.

Let us first consider a CFT scalar conformal primary
$\mathcal O^\Delta(u,z,\bar z)$.
Using \eqref{eq:general-CKV}, its infinitesimal transformation reads as
\begin{align}
\delta_\xi\mathcal O^\Delta
&=
\xi^a\partial_a\mathcal O^\Delta
+\frac{\Delta}{3}\left(\partial_a\xi^a\right)\mathcal O^\Delta
\nonumber\\
&=
\Biggl\{
\left[
T+\frac{u}{2}\left(\partial Y+\bar\partial\bar Y\right)
+\frac{c^2u^2}{2}\partial\bar\partial T
\right]\partial_u
\nonumber\\
&\quad
+\left(
Y+c^2u\bar\partial T
+\frac{c^2u^2}{4}\bar\partial^2\bar Y
\right)\partial
+\left(
\bar Y+c^2u\partial T
+\frac{c^2u^2}{4}\partial^2Y
\right)\bar\partial
\nonumber\\
&\quad
+\frac{\Delta}{2}\left(\partial Y+\bar\partial\bar Y\right)
+\Delta c^2u\partial\bar\partial T
\Biggr\}\mathcal O^\Delta.
\label{eq:scalar-transf}
\end{align}
We write
\begin{equation} \label{eq:expansion c}
 \mathcal O^\Delta
 =c^{\rho_{\mathcal O}}
 \left[
 \widehat{\mathcal O}^{\Delta}
 +\sum_{n=1}^{\infty}c^{2n}\widehat{\mathcal O}_{(2n)}
 \right],
 \qquad
 \widehat{\mathcal O}_{(0)}\equiv\widehat{\mathcal O}^{\Delta}, 
\end{equation}
where $\rho_\mathcal{O}$ is a constant that has to be provided to define the limit. In Section \ref{sec3:Spin 0}, we will see that this number is constrained to particular values by requiring a non-vanishing Carrollian two-point function in the $c \to0$ limit of a CFT two-point function. The above expansion proceeds in even powers of $c$ relative to the leading
scaling, as suggested by the $c$-dependence of the conformal Killing
vectors in Eq.~\eqref{eq:general-CKV}. The subleading coefficients
$\widehat{\mathcal O}_{(2n)}$ are sometimes called replicas of
$\mathcal O^\Delta$~\cite{Campoleoni:2023fug}.

Expanding~\eqref{eq:scalar-transf} as $c\to0$ and matching the coefficients of $c^{\rho_{\mathcal O}}$ on both sides, we obtain
\begin{align}
\delta_{\xi_{\mathrm C}}\widehat{\mathcal O}^{\Delta}
={}&
\Biggl[
\left(
T+\frac{u}{2}\left(\partial Y+\bar\partial\bar Y\right)
\right)\partial_u
+Y\partial+\bar Y\bar\partial
+\frac{\Delta}{2}\left(\partial Y+\bar\partial\bar Y\right)
\Biggr]\widehat{\mathcal O}^{\Delta}.
\label{eq:scalar-Carroll-transf}
\end{align}
This is the expected transformation
of a scalar conformal Carrollian primary singlet of dimension $\Delta$. Equivalently, this corresponds to the transformation of a conformal Carrollian primary of weights $(k,\bar{k}) = (\Delta/ 2, \Delta/2)$ \cite{Ruzziconi:2026bix}. Strictly
speaking, the contraction produces a global conformal Carrollian primary,
or quasi-primary, because the parameters inherited from the finite-$c$
conformal Killing vectors remain subject to
\eqref{eq:general-CKV-constraints}. Relaxing these restrictions after the
limit gives the transformation under the extended conformal Carrollian
algebra, up to terms involving $\partial^2 T$, $\bar\partial^2 T$, $\partial^3 Y$, $\bar \partial^3 \bar Y$.

More generally, matching the coefficient of $c^{\rho_{\mathcal O}+2n}$ in
Eq.~\eqref{eq:scalar-transf} gives, for $n\geq 0$,
\begin{align}
 \delta_{\xi_{\mathrm C}}\widehat{\mathcal O}_{(2n)}
 ={}&
 \Biggl[
 \left(T+\frac{u}{2}(\partial Y+\bar\partial\bar Y)\right)\partial_u
 +Y\partial+\bar Y\bar\partial
 +\frac{\Delta}{2}(\partial Y+\bar\partial\bar Y)
 \Biggr]\widehat{\mathcal O}_{(2n)}
 \nonumber\\
 &+
 \Biggl[
 \frac{u^2}{2}\partial\bar\partial T\,\partial_u
 +\left(u\bar\partial T+\frac{u^2}{4}\bar\partial^2\bar Y\right)\partial
 +\left(u\partial T+\frac{u^2}{4}\partial^2Y\right)\bar\partial
 +\Delta u\partial\bar\partial T
 \Biggr]\widehat{\mathcal O}_{(2n-2)} .
 \label{eq:scalar-subleading-transf}
\end{align}
At $n=0$, only the first line contributes, and we recover~\eqref{eq:scalar-Carroll-transf}. For $n\geq1$, each replica has the same homogeneous transformation of dimension $\Delta$. The order-$c^2$ term in the parent conformal generator gives the mixing with the preceding replica in the second line. In particular,
$\widehat{\mathcal O}_{(2)}$ mixes with $\widehat{\mathcal O}^{\Delta}$, while
$\widehat{\mathcal O}_{(4)}$ mixes with $\widehat{\mathcal O}_{(2)}$, as obtained by setting
$n=1$ and $n=2$ in \eqref{eq:scalar-subleading-transf}.

Let us now study the consequences of global conformal Carrollian invariance
for the two-point functions within the multiplet
$(\widehat{\mathcal O}^{\Delta},\widehat{\mathcal O}_{(2)},\ldots)$. To do so, we
start from the parent CFT$_3$ Ward identity for the two-point function,
\begin{equation}
 \delta_\xi\big\langle
 \mathcal O^{\Delta_1}(x_1)\mathcal O^{\Delta_2}(x_2)
 \big\rangle
 =\mathcal W_\xi(c)G(c)=0,
 \label{parent CFT WI}
\end{equation}
where $G(c)$ denotes the two-point function and $\mathcal W_\xi(c)$
the corresponding differential operator. Expanding in powers of $c$
within each branch, we write
\begin{align}
 \mathcal W_\xi(c)
 &=\mathcal W_{\xi_{\mathrm C}}^{(0)}+c^2\mathcal W_{\xi_{\mathrm C}}^{(2)},\nonumber\\
 G(c)
 &= c^{\rho_{\mathcal O_1}+\rho_{\mathcal O_2}}
       \sum_{n=0}^{\infty}c^{2n}G^{(2n)},
 \qquad
 G^{(0)}=\big\langle\widehat{\mathcal O}^{\Delta_1}(x_1)
                     \widehat{\mathcal O}^{\Delta_2}(x_2)\big\rangle . \label{eq:notations}
\end{align}
Here $\mathcal W_{\xi_{\mathrm C}}^{(0)}$ and $\mathcal W_{\xi_{\mathrm C}}^{(2)}$ denote the
differential operators in the first and second lines of the scalar
transformation law \eqref{eq:scalar-subleading-transf}, respectively, summed over the two insertions.
Substituting these expansions into~\eqref{parent CFT WI} and matching
powers of $c$ gives
\begin{align}
 \mathcal W_{\xi_{\mathrm C}}^{(0)}G^{(0)}&=0,
 \label{global 2pt}\\
 \mathcal W_{\xi_{\mathrm C}}^{(0)}G^{(2n)}
 &=-\mathcal W_{\xi_{\mathrm C}}^{(2)}G^{(2n-2)},\qquad n\geq1 .
 \label{eq:scalar-replica-Ward-main}
\end{align}

Let us first focus on the leading Ward identity~\eqref{global 2pt},
which expresses global conformal Carrollian invariance of the two-point
function of two scalar conformal Carrollian primary singlets
transforming as in~\eqref{eq:scalar-Carroll-transf}. At generic
dimensions, its solution takes the familiar form
\begin{equation}
 \big\langle\widehat{\mathcal O}^{\Delta_1}(x_1)
             \widehat{\mathcal O}^{\Delta_2}(x_2)\big\rangle
 =
 \frac{C_{\mathrm M}\,\delta_{\Delta_1,\Delta_2}}
      {z_{12}^{\Delta_1}\bar z_{12}^{\Delta_1}}
 +\frac{C_{\mathrm E}}{u_{12}^{\Delta_1+\Delta_2-2}}\,
  \delta^{(2)}(z_{12}),
 \label{eq:scalar-Carrollian-two-point}
\end{equation}
where $u_{12} = u_1 - u_2$, $z_{12} = z_1 - z_2$ and $\bar z_{12} = \bar z_1 - \bar z_2$. Here the first term is the magnetic branch (M), which is independent
of $u_{12}$, while the second term is the electric branch (E), which
is spatially ultralocal \cite{Chen:2021xkw,Donnay:2022wvx}. Three- and four-point functions have also
been studied, and we refer to Section~6.3 of~\cite{Ruzziconi:2026bix}
for details. In Section ~\ref{sec:Two-point functions}, we will discuss how \eqref{eq:scalar-Carrollian-two-point} arises in the $c\to 0$ limit of a specified CFT two-point function, following~\cite{Alday:2024yyj}. This procedure will fix $C_{\mathrm M}$ and $C_{\mathrm E}$ in terms of the normalization of the parent CFT two-point function.

Let us now look at the Ward identities for the replica two-point
functions, Eq.~\eqref{eq:scalar-replica-Ward-main}. The superscript on
$G^{(2n)}$ denotes the total power of $c$ from both insertions,
relative to the leading scaling. For example, for $n=1$, we have
\begin{equation}
 G^{(2)}
 =
 \big\langle\widehat{\mathcal O}_{1,(2)}(x_1)
             \widehat{\mathcal O}^{\Delta_2}(x_2)\big\rangle
 +
 \big\langle\widehat{\mathcal O}^{\Delta_1}(x_1)
             \widehat{\mathcal O}_{2,(2)}(x_2)\big\rangle .
\end{equation}
More generally, all pairings with $p+q=n$ contribute to the same
coefficient $G^{(2n)}$, and Eq.~\eqref{eq:scalar-replica-Ward-main}
constrains their sum.

To solve these identities, consider the two boosts $T=z$ and $T=\bar z$.
Using translation invariance, their action at order $c^{2n}$ gives
\begin{align}
 z_{12}\partial_{u_{12}}G^{(2n)}
 &=-u_{12}\partial_{\bar z_{12}}G^{(2n-2)},\nonumber\\
 \bar z_{12}\partial_{u_{12}}G^{(2n)}
 &=-u_{12}\partial_{z_{12}}G^{(2n-2)},\qquad n\geq1 .
 \label{eq:scalar-replica-boost-main}
\end{align}
The leading electric Ward identity allows unequal dimensions. At the
next order, placing $x_2$ at the origin and using the two boost
identities and the dilatation identity in the special conformal
identity with $T=z\bar z$ gives
$(\Delta_1-\Delta_2)u_{12}G^{(0)}=0$. We therefore take
$\Delta_1=\Delta_2=\Delta$ for a nonzero leading correlator at
separated times. The remaining global Ward identities are then automatically
satisfied.

In the magnetic branch, the first boost takes a term proportional to
$u_{12}^{2j-2}/(z_{12}\bar z_{12})^{\Delta+j-1}$ at the preceding order
to a term proportional to
$u_{12}^{2j}/(z_{12}\bar z_{12})^{\Delta+j}$, with relative coefficient
$(\Delta+j-1)/(2j)$. In the electric branch, one uses
\begin{equation*}
 z_{12}(\partial_{z_{12}}\partial_{\bar z_{12}})^j\delta^{(2)}(z_{12})
 =-j\,\partial_{\bar z_{12}}
       (\partial_{z_{12}}\partial_{\bar z_{12}})^{j-1}
       \delta^{(2)}(z_{12}) .
\end{equation*}
The boost then generates one further derivative
$\partial_{z_{12}}\partial_{\bar z_{12}}$ of the delta function and two
further powers of $u_{12}$, with relative coefficient
$1/[2j(j+1-\Delta)]$. At each order we can also add a solution of the
homogeneous Ward identities~\eqref{global 2pt}, with independent
coefficients $C_{\mathrm M,n}$ and $C_{\mathrm E,n}$. 

Iterating from $C_{\mathrm M,0}=C_{\mathrm M}$ and
$C_{\mathrm E,0}=C_{\mathrm E}$, we obtain
\begin{align}
 G_{\mathrm M}^{(2n)}
 &=\sum_{j=0}^{n}
 C_{\mathrm M,n-j}\,\frac{(\Delta)_j}{2^j j!}\,
 \frac{u_{12}^{2j}}{(z_{12}\bar z_{12})^{\Delta+j}},
 \label{eq:scalar-magnetic-expansion-main}\\
 G_{\mathrm E}^{(2n)}
 &=\sum_{j=0}^{n}
 C_{\mathrm E,n-j}\,
 \frac{u_{12}^{2j+2-2\Delta}}{2^j j!(2-\Delta)_j}\,
 (\partial_{z_{12}}\partial_{\bar z_{12}})^j\delta^{(2)}(z_{12}) .
 \label{eq:scalar-electric-expansion-main}
\end{align}
Here $(a)_j=a(a+1)\cdots(a+j-1)$ is the rising Pochhammer
symbol, with $(a)_0=1$. We give the magnetic expression at $z_{12}\neq0$ and the electric
one at $u_{12}\neq0$. These expressions hold at generic $\Delta$. When
$(2-\Delta)_j$ vanishes, the power-law recursion requires a separate
distributional analysis.

The $n=0$ terms reproduce the magnetic and electric branches
of~\eqref{eq:scalar-Carrollian-two-point}. At higher orders, the terms
with $j\geq1$ are fixed by the lower-order correlators, while the
$j=0$ terms carry the two new constants at that order. Importantly, keeping
the replicas preserves the two-point function \eqref{eq:scalar-Carrollian-two-point} of the first components of the multiplet, upon imposing $\Delta_1 = \Delta_2$ for the electric branch.

\subsection{Spin 1}

Let us now consider a spin-one CFT conformal primary $\mathcal J_a^\Delta$
with a lower spacetime index. Its infinitesimal conformal transformation is
\begin{equation}
\delta_\xi\mathcal J_a^\Delta
=
\xi^b\partial_b\mathcal J_a^\Delta
+\partial_a\xi^b\mathcal J_b^\Delta
+\frac{\Delta-1}{3}
\partial_b\xi^b\mathcal J_a^\Delta.
\label{eq:vector-primary-general-transf}
\end{equation}
Using \eqref{eq:general-CKV}, the exact finite-$c$
transformations of its components are
\begin{align}
\delta_\xi\mathcal J_u^\Delta
={}&
\Biggl\{
\left[
T+\frac{u}{2}\left(\partial Y+\bar\partial\bar Y\right)
+\frac{c^2u^2}{2}\partial\bar\partial T
\right]\partial_u
+\left(
Y+c^2u\bar\partial T
+\frac{c^2u^2}{4}\bar\partial^2\bar Y
\right)\partial
\nonumber\\
&\quad
+\left(
\bar Y+c^2u\partial T
+\frac{c^2u^2}{4}\partial^2Y
\right)\bar\partial
+\frac{\Delta}{2}\left(\partial Y+\bar\partial\bar Y\right)
+\Delta c^2u\partial\bar\partial T
\Biggr\}\mathcal J_u^\Delta
\nonumber\\
&\quad
+c^2\left(
\bar\partial T+\frac{u}{2}\bar\partial^2\bar Y
\right)\mathcal J_z^\Delta
+c^2\left(
\partial T+\frac{u}{2}\partial^2Y
\right)\mathcal J_{\bar z}^\Delta,
\label{eq:Ju-finite-c-transf}
\\
\delta_\xi\mathcal J_z^\Delta
={}&
\Biggl\{
\left[
T+\frac{u}{2}\left(\partial Y+\bar\partial\bar Y\right)
+\frac{c^2u^2}{2}\partial\bar\partial T
\right]\partial_u
+\left(
Y+c^2u\bar\partial T
+\frac{c^2u^2}{4}\bar\partial^2\bar Y
\right)\partial
\nonumber\\
&\quad
+\left(
\bar Y+c^2u\partial T
+\frac{c^2u^2}{4}\partial^2Y
\right)\bar\partial
+\frac{\Delta+1}{2}\partial Y
+\frac{\Delta-1}{2}\bar\partial\bar Y
+\Delta c^2u\partial\bar\partial T
\Biggr\}\mathcal J_z^\Delta
\nonumber\\
&\quad
+\left(
\partial T+\frac{u}{2}\partial^2Y
\right)\mathcal J_u^\Delta,
\label{eq:Jz-finite-c-transf}
\\
\delta_\xi\mathcal J_{\bar z}^\Delta
={}&
\Biggl\{
\left[
T+\frac{u}{2}\left(\partial Y+\bar\partial\bar Y\right)
+\frac{c^2u^2}{2}\partial\bar\partial T
\right]\partial_u
+\left(
Y+c^2u\bar\partial T
+\frac{c^2u^2}{4}\bar\partial^2\bar Y
\right)\partial
\nonumber\\
&\quad
+\left(
\bar Y+c^2u\partial T
+\frac{c^2u^2}{4}\partial^2Y
\right)\bar\partial
+\frac{\Delta-1}{2}\partial Y
+\frac{\Delta+1}{2}\bar\partial\bar Y
+\Delta c^2u\partial\bar\partial T
\Biggr\}\mathcal J_{\bar z}^\Delta
\nonumber\\
&\quad
+\left(
\bar\partial T+\frac{u}{2}\bar\partial^2\bar Y
\right)\mathcal J_u^\Delta.
\label{eq:Jzb-finite-c-transf}
\end{align}

Allowing the components to scale differently, 
\begin{equation}
\mathcal J_a^\Delta
=
c^{\rho_a}\widehat{\mathcal J}_a^\Delta + \mathcal{O} (c^{\rho_a+2})  ,
\qquad
a\in\{u,z,\bar z\},
\label{eq:J-general-rescaling}
\end{equation}
the leading small-$c$ transformations become
\begin{align}
\delta_\xi\widehat{\mathcal J}_u^\Delta
={}&
\Biggl\{
\left[
T+\frac{u}{2}\left(\partial Y+\bar\partial\bar Y\right)
\right]\partial_u
+Y\partial+\bar Y\bar\partial
+\frac{\Delta}{2}\left(\partial Y+\bar\partial\bar Y\right)
\Biggr\}\widehat{\mathcal J}_u^\Delta
\nonumber\\
&\quad
+c^{2+\rho_z-\rho_u}
\left(
\bar\partial T+\frac{u}{2}\bar\partial^2\bar Y
\right)\widehat{\mathcal J}_z^\Delta
+c^{2+\rho_{\bar z}-\rho_u}
\left(
\partial T+\frac{u}{2}\partial^2Y
\right)\widehat{\mathcal J}_{\bar z}^\Delta + \mathcal{O}(c^2),
\label{eq:Ju-scaled-transf}
\\
\delta_\xi\widehat{\mathcal J}_z^\Delta
={}&
\Biggl\{
\left[
T+\frac{u}{2}\left(\partial Y+\bar\partial\bar Y\right)
\right]\partial_u
+Y\partial+\bar Y\bar\partial
+\frac{\Delta+1}{2}\partial Y
+\frac{\Delta-1}{2}\bar\partial\bar Y
\Biggr\}\widehat{\mathcal J}_z^\Delta
\nonumber\\
&\quad
+c^{\rho_u-\rho_z}
\left(
\partial T+\frac{u}{2}\partial^2Y
\right)\widehat{\mathcal J}_u^\Delta + \mathcal{O}(c^2)
,
\label{eq:Jz-scaled-transf}
\\
\delta_\xi\widehat{\mathcal J}_{\bar z}^\Delta
={}&
\Biggl\{
\left[
T+\frac{u}{2}\left(\partial Y+\bar\partial\bar Y\right)
\right]\partial_u
+Y\partial+\bar Y\bar\partial
+\frac{\Delta-1}{2}\partial Y
+\frac{\Delta+1}{2}\bar\partial\bar Y
\Biggr\}\widehat{\mathcal J}_{\bar z}^\Delta
\nonumber\\
&\quad
+c^{\rho_u-\rho_{\bar z}}
\left(
\bar\partial T+\frac{u}{2}\bar\partial^2\bar Y
\right)\widehat{\mathcal J}_u^\Delta + \mathcal{O}(c^2).
\label{eq:Jzb-scaled-transf}
\end{align}
Finiteness of the $c\to 0$ limit therefore requires
\begin{equation}
0\leq\rho_u-\rho_z\leq2,
\qquad
0\leq\rho_u-\rho_{\bar z}\leq2.
\label{eq:J-finiteness-conditions}
\end{equation}
For the generic strict inequalities
$0<\rho_u-\rho_z<2$ and $0<\rho_u-\rho_{\bar z}<2$, all component
mixings disappear and the transformation of each component reduces to the one of a conformal Carrollian primary singlet. Let us now focus on the endpoints of the conditions \eqref{eq:J-finiteness-conditions}, which yield non-trivial multiplets.

\subsubsection{Lower multiplet}
\label{sec:Lower multiplet}

At the lower endpoints, we have 
\begin{equation}
\rho_u=\rho_z=\rho_{\bar z}\equiv\rho,
\qquad
\mathcal J_a^\Delta
=
c^\rho\widehat{\mathcal J}_a^\Delta + \mathcal{O}(c^{\rho + 2}), \qquad  a = u, z, \bar{z} .
\label{eq:J-rescaling-final}
\end{equation} This scaling corresponds to a choice where the one-form components scale in the same way with $c$, while the vector components scale differently. 

Implementing \eqref{eq:J-rescaling-final} in  \eqref{eq:Ju-scaled-transf}, \eqref{eq:Jz-scaled-transf} and \eqref{eq:Jzb-scaled-transf} yields the following conformal Carrollian multiplet:
\begin{align}
\delta_{\xi_{\mathrm C}}\widehat{\mathcal J}_u^\Delta
={}&
\Biggl[
\left(
T+\frac{u}{2}\left(\partial Y+\bar\partial\bar Y\right)
\right)\partial_u
+Y\partial+\bar Y\bar\partial
+\frac{\Delta}{2}\left(\partial Y+\bar\partial\bar Y\right)
\Biggr]\widehat{\mathcal J}_u^\Delta,
\label{eq:Ju-transf}
\\
\delta_{\xi_{\mathrm C}}\widehat{\mathcal J}_z^\Delta
={}&
\Biggl[
\left(
T+\frac{u}{2}\left(\partial Y+\bar\partial\bar Y\right)
\right)\partial_u
+Y\partial+\bar Y\bar\partial
+\frac{\Delta+1}{2}\partial Y
+\frac{\Delta-1}{2}\bar\partial\bar Y
\Biggr]\widehat{\mathcal J}_z^\Delta
\nonumber\\
&\quad
+\left(
\partial T+\frac{u}{2}\partial^2Y
\right)\widehat{\mathcal J}_u^\Delta,
\label{eq:Jz-transf}
\\
\delta_{\xi_{\mathrm C}}\widehat{\mathcal J}_{\bar z}^\Delta
={}&
\Biggl[
\left(
T+\frac{u}{2}\left(\partial Y+\bar\partial\bar Y\right)
\right)\partial_u
+Y\partial+\bar Y\bar\partial
+\frac{\Delta-1}{2}\partial Y
+\frac{\Delta+1}{2}\bar\partial\bar Y
\Biggr]\widehat{\mathcal J}_{\bar z}^\Delta
\nonumber\\
&\quad
+\left(
\bar\partial T+\frac{u}{2}\bar\partial^2\bar Y
\right)\widehat{\mathcal J}_u^\Delta.
\label{eq:Jzb-transf}
\end{align}
The three components therefore carry Carrollian weights
\begin{equation}
\widehat{\mathcal J}^{\Delta}_z:
\left(\frac{\Delta+1}{2},\frac{\Delta-1}{2}\right),
\qquad
\widehat{\mathcal J}^{\Delta}_u:
\left(\frac{\Delta}{2},\frac{\Delta}{2}\right),
\qquad
\widehat{\mathcal J}^{\Delta}_{\bar z}:
\left(\frac{\Delta-1}{2},\frac{\Delta+1}{2}\right).
\label{eq:J-weights}
\end{equation} The terms proportional to
$\widehat{\mathcal J}_u^\Delta$ make the three components an
indecomposable conformal Carrollian multiplet. Notice that, since $\widehat{\mathcal J}_u^\Delta$ transforms
homogeneously, one may consistently impose
$\widehat{\mathcal J}_u^\Delta=0$. The two remaining components,
$\widehat{\mathcal J}_z^\Delta$ and $\widehat{\mathcal J}_{\bar z}^\Delta$,
then each transform as a conformal Carrollian primary singlet.
This observation will be of particular interest for holography.

For a spin-one conformal Carrollian primary multiplet, the Ward identities
\begin{equation}
\delta_{\xi_C}
\left\langle
\widehat{\mathcal J}^{\Delta_1}_a(x_1)
\widehat{\mathcal J}^{\Delta_2}_b(x_2)
\right\rangle
=0
\label{eq:spin-one-two-point-Ward-identity}
\end{equation}
determine the allowed two-point structures. As in the scalar case,
the leading Ward identities on the electric branch allow independent
values of $\Delta_1$ and $\Delta_2$. A non-vanishing two-point
function in the parent CFT requires $\Delta_1=\Delta_2$, a condition
that also follows from the Ward identities at order $c^2$. The full derivation for general spin $s$ is provided in Appendix~\ref{sec:Ward identities constraints on the two-point functions}, with the spin-$1$ case worked out explicitly in Appendix~\ref{app:ward-spin-one-components}. In particular, these identities imply
the decoupling of the temporal sector. The independent transverse structures can be
written in terms of their magnetic and electric branches as follows: 
\begin{align}
\left\langle
\widehat{\mathcal J}^{\Delta_1}_z(x_1)
\widehat{\mathcal J}^{\Delta_2}_z(x_2)
\right\rangle_{\mathrm{M/E}}
&=
\begin{cases}
\displaystyle
\frac{C_{zz}^{\mathrm M}}
{z_{12}^{\Delta_1+1}\bar z_{12}^{\Delta_2-1}} \delta_{\Delta_1, \Delta_2},
& \mathrm{M},
\\[8pt]
0,
& \mathrm{E},
\end{cases}
\label{eq:Jzz-WI}
\\[6pt]
\left\langle
\widehat{\mathcal J}^{\Delta_1}_z(x_1)
\widehat{\mathcal J}^{\Delta_2}_{\bar z}(x_2)
\right\rangle_{\mathrm{M/E}}
&=
\begin{cases}
0,
& \mathrm{M},
\\[6pt]
\displaystyle
\frac{C_{z\bar z}^{\mathrm E}}
{u_{12}^{\Delta_1 + \Delta_2-2}}\,
\delta^{(2)}(z_{12}),
& \mathrm{E},
\end{cases}
\label{eq:Jzbarz-WI}
\\[6pt]
\left\langle
\widehat{\mathcal J}^{\Delta_1}_u(x_1)
\widehat{\mathcal J}^{\Delta_2}_a(x_2)
\right\rangle_{\mathrm M}
&=
\left\langle
\widehat{\mathcal J}^{\Delta_1}_u(x_1)
\widehat{\mathcal J}^{\Delta_2}_a(x_2)
\right\rangle_{\mathrm E}
=0,
\qquad a=u,z,\bar z.
\label{eq:Ju-decoupling-WI}
\end{align}
The $\bar z\bar z$ correlator is the complex conjugate of
Eq.~\eqref{eq:Jzz-WI}.

\subsubsection{Upper multiplet}

At the upper endpoints of the inequalities \eqref{eq:J-finiteness-conditions}, we have 
\begin{equation} 
    \rho_u= \rho_z +2, \qquad \rho_u =\rho_{\bar z} +2 . 
\end{equation} This scaling corresponds to a choice where the vector components scale in the same way with $c$, while the one-form components scale differently:
\begin{equation} \label{upper multiplet}
    \mathcal{J}_u^\Delta = c^{\rho+2} \widehat{\mathcal{J}}^\Delta_u + \mathcal{O}(c^{\rho +4}) , \qquad \mathcal{J}_z^\Delta = c^\rho \widehat{\mathcal{J}}^\Delta_z + \mathcal{O}(c^{\rho+2}), \qquad \mathcal{J}_{\bar z}^\Delta = c^\rho \widehat{\mathcal{J}}_{\bar z}^\Delta + \mathcal{O}(c^{\rho+2})
\end{equation} with $\rho = \rho_z = \rho_{\bar z}$. These behaviors in $c$ yield a conformal Carrollian multiplet in the limit:
\begin{align}
\delta_{\xi_{\mathrm C}}\widehat{\mathcal J}_u^\Delta
={}&
\Biggl\{
\left[
T+\frac{u}{2}\left(\partial Y+\bar\partial\bar Y\right)
\right]\partial_u
+Y\partial+\bar Y\bar\partial
+\frac{\Delta}{2}\left(\partial Y+\bar\partial\bar Y\right)
\Biggr\}\widehat{\mathcal J}_u^\Delta
\nonumber\\
&\quad
+
\left(
\bar\partial T+\frac{u}{2}\bar\partial^2\bar Y
\right)\widehat{\mathcal J}_z^\Delta
+
\left(
\partial T+\frac{u}{2}\partial^2Y
\right)\widehat{\mathcal J}_{\bar z}^\Delta,
\label{eq:Ju-scaled-transf-option1}
\\
\delta_{\xi_{\mathrm C}}\widehat{\mathcal J}_z^\Delta
={}&
\Biggl\{
\left[
T+\frac{u}{2}\left(\partial Y+\bar\partial\bar Y\right)
\right]\partial_u
+Y\partial+\bar Y\bar\partial
+\frac{\Delta+1}{2}\partial Y
+\frac{\Delta-1}{2}\bar\partial\bar Y
\Biggr\}\widehat{\mathcal J}_z^\Delta ,
\label{eq:Jz-scaled-transf-option1}
\\
\delta_{\xi_{\mathrm C}}\widehat{\mathcal J}_{\bar z}^\Delta
={}&
\Biggl\{
\left[
T+\frac{u}{2}\left(\partial Y+\bar\partial\bar Y\right)
\right]\partial_u
+Y\partial+\bar Y\bar\partial
+\frac{\Delta-1}{2}\partial Y
+\frac{\Delta+1}{2}\bar\partial\bar Y
\Biggr\}\widehat{\mathcal J}_{\bar z}^\Delta .
\label{eq:Jzb-scaled-transf-option1}
\end{align}
Notice that, since the components $\widehat{\mathcal J}_z^\Delta$ and $\widehat{\mathcal J}_{\bar z}^\Delta$ transform homogeneously, one may consistently set them to zero. The remaining component
$\widehat{\mathcal J}_u^\Delta$ would then transform as a conformal Carrollian primary singlet.

Invariance of the two-point function under the global conformal Carrollian symmetries implies the following form for the correlators:
\begin{align}
\left\langle
\widehat{\mathcal J}^{\Delta_1}_u(x_1)
\widehat{\mathcal J}^{\Delta_2}_u(x_2)
\right\rangle_{\mathrm{M/E}}
&=
\begin{cases}
\displaystyle
\frac{C_{uu}^{\mathrm M}}
{z_{12}^{\Delta_1}\bar z_{12}^{\Delta_2}}\,
\delta_{\Delta_1,\Delta_2},
& \mathrm{M},
\\[8pt]
\displaystyle
\frac{C_{uu}^{\mathrm E}}
{u_{12}^{\Delta_1+\Delta_2-2}}\,
\delta^{(2)}(z_{12}),
& \mathrm{E},
\end{cases}
\label{eq:upper-Juu-WI}
\\[6pt]
\left\langle
\widehat{\mathcal J}^{\Delta_1}_u(x_1)
\widehat{\mathcal J}^{\Delta_2}_i(x_2)
\right\rangle_{\mathrm{M/E}}
&=
\left\langle
\widehat{\mathcal J}^{\Delta_1}_i(x_1)
\widehat{\mathcal J}^{\Delta_2}_u(x_2)
\right\rangle_{\mathrm{M/E}}
=0,
\qquad i=z,\bar z,
\label{eq:upper-Jui-WI}
\\[6pt]
\left\langle
\widehat{\mathcal J}^{\Delta_1}_i(x_1)
\widehat{\mathcal J}^{\Delta_2}_j(x_2)
\right\rangle_{\mathrm M}
&=
\left\langle
\widehat{\mathcal J}^{\Delta_1}_i(x_1)
\widehat{\mathcal J}^{\Delta_2}_j(x_2)
\right\rangle_{\mathrm E}
=0,
\qquad i,j=z,\bar z.
\label{eq:upper-Jij-WI}
\end{align}
Once more, the $u$-sector decouples from the $(z, \bar z)$-sector. However, by contrast with the above lower multiplet, the non-trivial two-point functions are now between the $\widehat{\mathcal J}^{\Delta}_u$ operators.

In Appendix~\ref{sec:Mixed multiplet}, we explore a more exotic case in which we take the upper and lower endpoints of the first and second inequalities in \eqref{eq:J-finiteness-conditions}, respectively. In this case, the components ${\mathcal{J}}_z^\Delta$ and ${\mathcal{J}}_{\bar z}^\Delta$ do not scale in the same way. The resulting multiplet has the following chain of transformations: $\widehat{\mathcal{J}}_{\bar z}^\Delta \to \widehat{\mathcal{J}}_u^\Delta \to \widehat{\mathcal{J}}_z^\Delta$, where each arrow indicates that the variation of one component contains a term proportional to the next.

\subsection{Current conservation}
\label{sec:sec:current conservation}

A particularly interesting type of spin-$1$ conformal primary is a conserved
current in a unitary CFT$_3$, for which $\Delta=2$. We suppress this
dimension label throughout the section. In the coordinates $(u,z,\bar z)$,
with $x^0=cu$ and metric \eqref{eq:bondi-metric}, current conservation
reads
\begin{equation}
 \partial_a\mathcal J^a
 =-\frac{1}{c^2}\partial_u\mathcal J_u
   +\partial_z\mathcal J_{\bar z}
   +\partial_{\bar z}\mathcal J_z=0 .
 \label{full conservation}
\end{equation}
It follows that the charge
\begin{equation}
 Q[\Sigma]=\int_\Sigma d^2\Sigma_a\,\mathcal J^a
\end{equation}
is invariant under deformations of the oriented 2-surface $\Sigma$
that keep its boundary fixed.

At the quantum level, let $X=\mathcal O_1(x_1)\cdots\mathcal O_n(x_n)$ be a string of conformal primaries
and let $q_i$ denote the action of the symmetry generator on
$\mathcal O_i$, with the conventional Ward-identity phase included
in $q_i$. The time-ordered Ward identity is
\begin{align}
 &-\frac{1}{c^2}\partial_u\langle\mathcal J_u(x)X\rangle
 +\partial_z\langle\mathcal J_{\bar z}(x)X\rangle
 +\partial_{\bar z}\langle\mathcal J_z(x)X\rangle=
 \frac{1}{2c}\sum_{i=1}^n
 \delta(u-u_i)\delta^{(2)}(z-z_i)\,
 q_i\cdot\langle X\rangle .
 \label{quantum conservation}
\end{align}
The factor $1/(2c)$ follows from the invariant volume element
$2c\,du\,d^2z$.
Integrating over spacetime and assuming vanishing boundary flux gives
the global Ward identity $\sum_i q_i\cdot\langle X\rangle=0$.

\subsubsection{Lower multiplet}

Let us now discuss what current conservation becomes in the Carrollian
limit. For the lower multiplet, all components have the same leading
scaling, as in Eq.~\eqref{eq:J-rescaling-final}. Since the temporal
derivative in Eq.~\eqref{full conservation} comes with a factor
$c^{-2}$, we must keep the first correction to $\mathcal J_u$ explicit:
\begin{equation} \label{subexpJu}
 \mathcal J_u=c^{\rho_{\mathcal J}}
 \bigl(\widehat{\mathcal J}_u+c^2\widehat{\mathcal J}_u^{(2)}
       + \mathcal{O}(c^4)\bigr),
 \qquad
 \mathcal J_i=c^{\rho_{\mathcal J}}
 \bigl(\widehat{\mathcal J}_i+\mathcal O(c^2)\bigr),
 \qquad i=z,\bar z .
\end{equation}
Here $\widehat{\mathcal J}_a\equiv\widehat{\mathcal J}_a^{(0)}$. After removing the common factor $c^{\rho_{\mathcal J}}$, the terms
of order $c^{-2}$ and $c^0$ give, respectively,
\begin{equation}
 \partial_u\widehat{\mathcal J}_u=0,
 \qquad
 -\partial_u\widehat{\mathcal J}_u^{(2)}
 +\partial_z\widehat{\mathcal J}_{\bar z}
 +\partial_{\bar z}\widehat{\mathcal J}_z=0 .
 \label{2 conservations}
\end{equation}

The first equation gives time conservation at each angle. The scaling
of $\mathcal J_u$ fixes the normalisation of the charge on the cut
$\Sigma_u$ of constant $u$. With the orientation induced by $du\,d^2z$,
\begin{equation}
 Q[\Sigma_u]=-\frac{2}{c}\int d^2z\,\mathcal J_u,
 \qquad
 \widehat Q[\Sigma_u]
 =\lim_{c\to0}c^{1-\rho_{\mathcal J}}Q[\Sigma_u]
 =-2\int d^2z\,\widehat{\mathcal J}_u .
\end{equation}
Thus $\partial_u\widehat Q[\Sigma_u]=0$. The corresponding generator
is $\widehat q_i=\lim_{c\to0}c^{1-\rho_{\mathcal J}}q_i$.

The second equation relates the angular flux through a closed contour
$C=\partial D$ to the change of the subleading temporal charge inside
$D$. At fixed $u$, Stokes' theorem gives
\begin{equation}
 i\oint_C\bigl(\widehat{\mathcal J}_{\bar z}\,d\bar z
               -\widehat{\mathcal J}_z\,dz\bigr)
 =2\,\partial_u\int_D d^2z\,\widehat{\mathcal J}_u^{(2)} .
\end{equation}
Thus the flux through the cylinder over $C$, integrated from $u_-$
to $u_+$, is fixed by the difference of the endpoint integrals.

At the quantum level, we expand the parent Ward identity
\eqref{quantum conservation} in a fixed vacuum. Considering the $c$-expansion as in \eqref{eq:expansion c}, at order $c^2$, the
correction can come from the current or from any one of the other
insertions. Writing $\widehat X=\widehat{\mathcal O}_1\cdots
\widehat{\mathcal O}_n$ the string of conformal Carrollian primaries, we denote the latter sum by
\begin{equation}
 \widehat X^{(2)}
 =\sum_{j=1}^{n}
 \widehat{\mathcal O}_1\cdots\widehat{\mathcal O}_{j-1}
 \widehat{\mathcal O}_j^{(2)}
 \widehat{\mathcal O}_{j+1}\cdots\widehat{\mathcal O}_n .
\end{equation}
For an even expansion through this order, write
\begin{equation}
 c^{1-\rho_{\mathcal J}}q_i=q_i^{(0)}+c^2q_i^{(2)}+\mathcal{O}(c^4),
 \qquad q_i^{(0)}=\widehat q_i .
\end{equation}
The leading Ward identity is
\begin{equation}
 -\partial_u\langle\widehat{\mathcal J}_u(x)\widehat X\rangle
 =\frac12\sum_i\delta(u-u_i)\delta^{(2)}(z-z_i)\,
 q_i^{(0)}\cdot\langle\widehat X\rangle .
 \label{first WI}
\end{equation}
At the next order we obtain
\begin{align}
 &-\partial_u\Bigl(
 \langle\widehat{\mathcal J}_u^{(2)}(x)\widehat X\rangle
 +\langle\widehat{\mathcal J}_u(x)\widehat X^{(2)}\rangle
 \Bigr)
 +\partial_z\langle\widehat{\mathcal J}_{\bar z}(x)\widehat X\rangle
       +\partial_{\bar z}\langle\widehat{\mathcal J}_z(x)\widehat X\rangle
 \nonumber\\
 &\qquad=\frac12\sum_i\delta(u-u_i)\delta^{(2)}(z-z_i)
 \Bigl(q_i^{(2)}\cdot\langle\widehat X\rangle
       +q_i^{(0)}\cdot\langle\widehat X^{(2)}\rangle\Bigr).
 \label{second WI}
\end{align}
Away from the insertions, $\partial_u\widehat{\mathcal J}_u=0$ gives
$\partial_u\langle\widehat{\mathcal J}_u(x)\widehat X^{(2)}\rangle=0$.
Equation~\eqref{second WI} then reduces to the second conservation law
in~\eqref{2 conservations} inserted in $\langle\,\cdot\,\widehat X\rangle$.
At an insertion, the time derivative can also produce a contact term. In Appendix \ref{sec:Conservation of the two-point function}, we show explicitly that the Carrollian two-point function for the lower multiplet is conserved in the above sense. 

Integrating~\eqref{first WI} over $u$ and assuming equal endpoint
contributions gives charge conservation at each angle,
\begin{equation}
 \sum_i\delta^{(2)}(z-z_i)\,q_i^{(0)}\cdot\langle\widehat X\rangle=0 .
\end{equation}
Integrating~\eqref{second WI} over the angular plane, with vanishing
flux at spatial infinity, gives the Ward identity for the subleading
cut charge,
\begin{align}
 &-2\partial_u\int d^2z\,
 \Bigl(\langle\widehat{\mathcal J}_u^{(2)}(x)\widehat X\rangle
      +\langle\widehat{\mathcal J}_u(x)\widehat X^{(2)}\rangle\Bigr)
 =\sum_i\delta(u-u_i)
 \Bigl(q_i^{(2)}\cdot\langle\widehat X\rangle
      +q_i^{(0)}\cdot\langle\widehat X^{(2)}\rangle\Bigr).
\end{align}

\subsubsection{Upper multiplet}

For the upper multiplet, the relative scaling in
Eq.~\eqref{upper multiplet} is
$\rho_u=\rho_z+2=\rho_{\bar z}+2$. The extra factor of $c^2$ in
$\mathcal J_u$ compensates the $c^{-2}$ in
Eq.~\eqref{full conservation}. All three terms therefore enter at
the same order and give a single Carrollian conservation law,
\begin{equation}
 -\partial_u\widehat{\mathcal J}_u
 +\partial_z\widehat{\mathcal J}_{\bar z}
 +\partial_{\bar z}\widehat{\mathcal J}_z=0 .
 \label{eq:upper-current-conservation}
\end{equation}

The scaling $\mathcal J_u=c^{\rho_u}\widehat{\mathcal J}_u$ fixes
the normalisation of the charge on a constant-$u$ cut. With the same
orientation as above,
\begin{equation}
 Q[\Sigma_u]=-\frac{2}{c}\int d^2z\,\mathcal J_u,
 \qquad
 \widehat Q[\Sigma_u]
 =\lim_{c\to0}c^{1-\rho_u}Q[\Sigma_u]
 =-2\int d^2z\,\widehat{\mathcal J}_u .
\end{equation}
Integrating Eq.~\eqref{eq:upper-current-conservation} over the
$(z,\bar z)$ plane gives $\partial_u\widehat Q[\Sigma_u]=0$ when
the angular flux at infinity vanishes. The corresponding generator
is $\widehat q_i=\lim_{c\to0}c^{1-\rho_u}q_i$, whenever this limit
exists on $\widehat X$.

At the quantum level, Eq.~\eqref{quantum conservation} gives
\begin{align}
 &-\partial_u\langle\widehat{\mathcal J}_u(x)\widehat X\rangle
 +\partial_z\langle\widehat{\mathcal J}_{\bar z}(x)\widehat X\rangle
 +\partial_{\bar z}\langle\widehat{\mathcal J}_z(x)\widehat X\rangle
=
 \frac12\sum_{i=1}^n\delta(u-u_i)\delta^{(2)}(z-z_i)\,
 \widehat q_i\cdot\langle\widehat X\rangle .
 \label{eq:upper-current-Ward}
\end{align}
A finite nonzero charge action corresponds to
$q_i\sim c^{\rho_u-1}\widehat q_i$. In particular, a fixed nonzero
generator retains its original normalisation for $\rho_u=1$. In Appendix \ref{sec:Conservation of the two-point function}, we show explicitly that the Carrollian two-point function for the upper multiplet is conserved in the above sense. Finally, integrating \eqref{eq:upper-current-Ward} over spacetime and neglecting boundary fluxes gives
\begin{equation}
 \sum_{i=1}^n\widehat q_i\cdot\langle\widehat X\rangle=0 .
\end{equation}

\subsection{Spin $s$}
\label{sec:Spins}

The same contraction applies to a symmetric, traceless spin-$s$
conformal primary. For $m+l+n=s$, we use the component notation
\begin{equation}
\mathcal T^\Delta_{m,l,n}
\equiv
\mathcal T^\Delta_{z^m u^l\bar z^n}.
\label{eq:spin-s-component-notation}
\end{equation}
Components containing both a $z$ and a $\bar z$ index are not
independent. Indeed, at finite $c$, tracelessness implies
\begin{equation}
\mathcal T^\Delta_{m,l+2,n}
=
2c^2\mathcal T^\Delta_{m+1,l,n+1}.
\label{eq:spin-s-trace-relation}
\end{equation}
We therefore choose the $2s+1$ independent components satisfying
$mn=0$, and use \eqref{eq:spin-s-trace-relation} to reconstruct
the remaining components before taking the Carrollian limit.

For a component scaling as
$\mathcal T^\Delta_{m,l,n}
=c^{\rho_{m,l,n}}\widehat{\mathcal T}^\Delta_{m,l,n}$,
finiteness of the transformation law in the $c \to 0$ limit requires
\begin{align}
0\le
\rho_{m-1,l+1,0}-\rho_{m,l,0}
\le2,
&\qquad m\ge1,
\nonumber\\
0\le
\rho_{0,l+1,n-1}-\rho_{0,l,n}
\le2,
&\qquad n\ge1.
\label{eq:spin-s-finiteness}
\end{align}
Strict inequalities remove the corresponding component mixing. Compared to the spin-one case, for $s>1$, further
patterns can be obtained by choosing the endpoints separately
along the different links. Below, we consider two coherent endpoint choices extending the
lower and upper spin-one multiplets.

In all cases, the component
$\widehat{\mathcal T}^\Delta_{m,l,n}$ has Carrollian weights
\begin{equation}
(k,\bar k)
=
\left(
\frac{\Delta+m-n}{2},
\frac{\Delta-m+n}{2}
\right).
\label{eq:spin-s-weights}
\end{equation}
The transformation laws below are written on the independent basis:
a shifted component is included only when its multiplicities
are non-negative and it satisfies $mn=0$, after the trace
relation has been used.

\subsubsection{Lower multiplet}

The lower multiplet is obtained by imposing equal scaling on
the independent components:
\begin{equation}
\mathcal T^\Delta_{m,l,n}
=
c^{\rho_{\mathcal T}}\big(
\widehat{\mathcal T}^\Delta_{m,l,n} + \mathcal{O}(c^{2}) \big) ,
\qquad mn=0  .
\label{eq:spin-s-lower-scaling}
\end{equation}
Using the finite-$c$ trace relation \eqref{eq:spin-s-trace-relation} before taking the limit gives
\begin{align}
\delta_{\xi_{\rm C}}
\widehat{\mathcal T}^{\Delta}_{m,l,n}
={}&
\left[
\left(
T+\frac{u}{2}
(\partial Y+\bar\partial\bar Y)
\right)\partial_u
+Y\partial+\bar Y\bar\partial
+\frac{\Delta+m-n}{2}\partial Y
+\frac{\Delta-m+n}{2}\bar\partial\bar Y
\right]
\widehat{\mathcal T}^{\Delta}_{m,l,n}
\nonumber\\
&+
\left(m+\frac{l}{2}\right)
\left(
\partial T+\frac{u}{2}\partial^2Y
\right)
\widehat{\mathcal T}^{\Delta}_{m-1,l+1,n}
\nonumber\\
&+
\left(n+\frac{l}{2}\right)
\left(
\bar\partial T+\frac{u}{2}\bar\partial^2\bar Y
\right)
\widehat{\mathcal T}^{\Delta}_{m,l+1,n-1}.
\label{eq:spin-s}
\end{align}
The coefficients $m+l/2$ and $n+l/2$ include the contributions
generated by eliminating the dependent trace components.
For $s=1$, this reproduces
Eqs.~\eqref{eq:Ju-transf}--\eqref{eq:Jzb-transf}. For $s=2$, the independent components are
$\widehat{\mathcal T}_{uu}^\Delta$,
$\widehat{\mathcal T}_{uz}^\Delta$,
$\widehat{\mathcal T}_{u\bar z}^\Delta$,
$\widehat{\mathcal T}_{zz}^\Delta$ and
$\widehat{\mathcal T}_{\bar z\bar z}^\Delta$.
Their holomorphic transformations are
\begin{align}
\delta_{\xi_{\rm C}}
\widehat{\mathcal T}^{\Delta}_{uu}
={}&
\left[
\left(
T+\frac{u}{2}
(\partial Y+\bar\partial\bar Y)
\right)\partial_u
+Y\partial+\bar Y\bar\partial
+\frac{\Delta}{2}
(\partial Y+\bar\partial\bar Y)
\right]
\widehat{\mathcal T}^{\Delta}_{uu},
\label{eq:Tuu}
\\[6pt]
\delta_{\xi_{\rm C}}
\widehat{\mathcal T}^{\Delta}_{uz}
={}&
\left[
\left(
T+\frac{u}{2}
(\partial Y+\bar\partial\bar Y)
\right)\partial_u
+Y\partial+\bar Y\bar\partial
+\frac{\Delta+1}{2}\partial Y
+\frac{\Delta-1}{2}\bar\partial\bar Y
\right]
\widehat{\mathcal T}^{\Delta}_{uz}
\nonumber\\
&+
\frac{3}{2}
\left(
\partial T+\frac{u}{2}\partial^2Y
\right)
\widehat{\mathcal T}^{\Delta}_{uu},
\label{eq:Tuz}
\\[6pt]
\delta_{\xi_{\rm C}}
\widehat{\mathcal T}^{\Delta}_{zz}
={}&
\left[
\left(
T+\frac{u}{2}
(\partial Y+\bar\partial\bar Y)
\right)\partial_u
+Y\partial+\bar Y\bar\partial
+\frac{\Delta+2}{2}\partial Y
+\frac{\Delta-2}{2}\bar\partial\bar Y
\right]
\widehat{\mathcal T}^{\Delta}_{zz}
\nonumber\\
&+
2\left(
\partial T+\frac{u}{2}\partial^2Y
\right)
\widehat{\mathcal T}^{\Delta}_{uz}.
\label{eq:Tzz}
\end{align}
The transformations of
$\widehat{\mathcal T}_{u\bar z}^\Delta$ and
$\widehat{\mathcal T}_{\bar z\bar z}^\Delta$
follow by exchanging $z$ and $\bar z$.
In particular, the coefficient $3/2$ in \eqref{eq:Tuz}
contains the contribution
$c^2\mathcal T_{z\bar z}^\Delta
=\mathcal T_{uu}^\Delta/2$.

For the two components, let
$h_i=k_i-\bar k_i=m_i-n_i$ denote their Carrollian spins associated with spatial rotation (not to be confused with the spin $s$ of the multiplet). As derived explicitly in
Appendix~\ref{sec:Ward identities constraints on the two-point functions}, the global conformal Carrollian Ward identities admit the following two-point solution:
\begin{align}
&\left\langle
\widehat{\mathcal T}^{\Delta_1}_{m_1,l_1,n_1}(x_1)
\widehat{\mathcal T}^{\Delta_2}_{m_2,l_2,n_2}(x_2)
\right\rangle_{\mathrm{M/E}}
\nonumber\\
&\qquad=
\begin{cases}
\displaystyle
\frac{C_{12}^{\mathrm M}}
{z_{12}^{\Delta_1+h_1}
 \bar z_{12}^{\Delta_2-h_1}}\,
\delta_{\Delta_1,\Delta_2}\delta_{h_1,h_2},
&\mathrm M,\quad l_1=l_2=0,
\\[12pt]
\displaystyle
\frac{C_{12}^{\mathrm E}}
{u_{12}^{\Delta_1+\Delta_2-2}}\,
\delta^{(2)}(z_{12})\delta_{h_1,-h_2},
&\mathrm E,\quad l_1=l_2=0,
\\[8pt]
0,
&l_1+l_2>0.
\end{cases}
\label{eq:Non-van-2pt}
\end{align}
The magnetic branch pairs equal Carrollian spins, whereas the electric
branch pairs opposite Carrollian spins.
Equation~\eqref{eq:Non-van-2pt} displays the generic case;
additional distributional contact structures can occur at
exceptional dimensions. For $s=2$, the nonzero structures are explicitly
\begin{align}
\left\langle
\widehat{\mathcal T}^{\Delta_1}_{zz}(x_1)
\widehat{\mathcal T}^{\Delta_2}_{zz}(x_2)
\right\rangle_{\mathrm{M/E}}
&=
\begin{cases}
\displaystyle
\frac{C_{zz,zz}^{\mathrm M}}
{z_{12}^{\Delta_1+2}\bar z_{12}^{\Delta_2-2}}\,
\delta_{\Delta_1,\Delta_2},
&\mathrm M,
\\[8pt]
0,&\mathrm E,
\end{cases}
\\[6pt]
\left\langle
\widehat{\mathcal T}^{\Delta_1}_{\bar z\bar z}(x_1)
\widehat{\mathcal T}^{\Delta_2}_{\bar z\bar z}(x_2)
\right\rangle_{\mathrm{M/E}}
&=
\begin{cases}
\displaystyle
\frac{C_{\bar z\bar z,\bar z\bar z}^{\mathrm M}}
{z_{12}^{\Delta_1-2}\bar z_{12}^{\Delta_2+2}}\,
\delta_{\Delta_1,\Delta_2},
&\mathrm M,
\\[8pt]
0,&\mathrm E,
\end{cases}
\\[6pt]
\left\langle
\widehat{\mathcal T}^{\Delta_1}_{zz}(x_1)
\widehat{\mathcal T}^{\Delta_2}_{\bar z\bar z}(x_2)
\right\rangle_{\mathrm{M/E}}
&=
\begin{cases}
0,&\mathrm M,
\\[6pt]
\displaystyle
\frac{C_{zz,\bar z\bar z}^{\mathrm E}}
{u_{12}^{\Delta_1+\Delta_2-2}}\,
\delta^{(2)}(z_{12}),
&\mathrm E.
\end{cases}
\label{eq:spin-two-lower-two-point}
\end{align}
The reversed opposite-boundary-spin pairing follows by exchanging
the insertions.
Every correlator containing at least one
$\widehat{\mathcal T}_{uu}^\Delta$,
$\widehat{\mathcal T}_{uz}^\Delta$ or
$\widehat{\mathcal T}_{u\bar z}^\Delta$
vanishes in this solution.

\subsubsection{Upper multiplet}
\label{sec:Upper multiplet}

The upper multiplet is obtained by choosing
\begin{equation}
\mathcal T^\Delta_{m,l,n}
=
c^{\rho_{\mathcal T}+2l}\big(
\widehat{\mathcal T}^\Delta_{m,l,n} + \mathcal{O}(c^{2})\big) ,
\qquad mn=0.
\label{eq:spin-s-upper-scaling}
\end{equation}
The resulting transformations are
\begin{align}
\delta_{\xi_{\rm C}}
\widehat{\mathcal T}^{\Delta}_{m,l,n}
={}&
\left[
\left(
T+\frac{u}{2}
(\partial Y+\bar\partial\bar Y)
\right)\partial_u
+Y\partial+\bar Y\bar\partial
+\frac{\Delta+m-n}{2}\partial Y
+\frac{\Delta-m+n}{2}\bar\partial\bar Y
\right]
\widehat{\mathcal T}^{\Delta}_{m,l,n}
\nonumber\\
&+
l\left(
\partial T+\frac{u}{2}\partial^2Y
\right)
\widehat{\mathcal T}^{\Delta}_{m,l-1,n+1}
\nonumber\\
&+
l\left(
\bar\partial T+\frac{u}{2}\bar\partial^2\bar Y
\right)
\widehat{\mathcal T}^{\Delta}_{m+1,l-1,n}.
\label{eq:spin-s-upper}
\end{align}
The mixing now proceeds from components with more temporal
indices towards those with fewer temporal indices. For $s=2$, the scaling is
\begin{align}
\mathcal T^\Delta_{zz}
&=c^{\rho_{\mathcal T}}
\widehat{\mathcal T}^\Delta_{zz}   + \mathcal{O}(c^{\rho_{\mathcal T} +2}),
&
\mathcal T^\Delta_{uz}
&=c^{\rho_{\mathcal T}+2}
\widehat{\mathcal T}^\Delta_{uz}  + \mathcal{O}(c^{\rho_{\mathcal T} +4}),
&
\mathcal T^\Delta_{uu}
&=c^{\rho_{\mathcal T}+4}
\widehat{\mathcal T}^\Delta_{uu}  + \mathcal{O}(c^{\rho_{\mathcal T} +6}),
\end{align}
together with the barred counterparts.
The holomorphic transformations are
\begin{align}
\delta_{\xi_{\rm C}}
\widehat{\mathcal T}^{\Delta}_{zz}
={}&
\left[
\left(
T+\frac{u}{2}
(\partial Y+\bar\partial\bar Y)
\right)\partial_u
+Y\partial+\bar Y\bar\partial
+\frac{\Delta+2}{2}\partial Y
+\frac{\Delta-2}{2}\bar\partial\bar Y
\right]
\widehat{\mathcal T}^{\Delta}_{zz},
\\[6pt]
\delta_{\xi_{\rm C}}
\widehat{\mathcal T}^{\Delta}_{uz}
={}&
\left[
\left(
T+\frac{u}{2}
(\partial Y+\bar\partial\bar Y)
\right)\partial_u
+Y\partial+\bar Y\bar\partial
+\frac{\Delta+1}{2}\partial Y
+\frac{\Delta-1}{2}\bar\partial\bar Y
\right]
\widehat{\mathcal T}^{\Delta}_{uz}
\nonumber\\
&+
\left(
\bar\partial T+\frac{u}{2}\bar\partial^2\bar Y
\right)
\widehat{\mathcal T}^{\Delta}_{zz},
\\[6pt]
\delta_{\xi_{\rm C}}
\widehat{\mathcal T}^{\Delta}_{uu}
={}&
\left[
\left(
T+\frac{u}{2}
(\partial Y+\bar\partial\bar Y)
\right)\partial_u
+Y\partial+\bar Y\bar\partial
+\frac{\Delta}{2}
(\partial Y+\bar\partial\bar Y)
\right]
\widehat{\mathcal T}^{\Delta}_{uu}
\nonumber\\
&+
2\left(
\bar\partial T+\frac{u}{2}\bar\partial^2\bar Y
\right)
\widehat{\mathcal T}^{\Delta}_{uz}
+
2\left(
\partial T+\frac{u}{2}\partial^2Y
\right)
\widehat{\mathcal T}^{\Delta}_{u\bar z}.
\label{eq:spin-two-upper}
\end{align}
The remaining transformations follow by exchanging $z$ and
$\bar z$.

The upper-multiplet two-point functions are supported entirely
in the all-temporal component:
\begin{align}
\left\langle
\widehat{\mathcal T}^{\Delta_1}_{0,s,0}(x_1)
\widehat{\mathcal T}^{\Delta_2}_{0,s,0}(x_2)
\right\rangle_{\mathrm{M/E}}
&=
\begin{cases}
\displaystyle
\frac{C_{\mathrm{upper}}^{\mathrm M}}
{z_{12}^{\Delta_1}\bar z_{12}^{\Delta_2}}\,
\delta_{\Delta_1,\Delta_2},
&\mathrm M,
\\[8pt]
\displaystyle
\frac{C_{\mathrm{upper}}^{\mathrm E}}
{u_{12}^{\Delta_1+\Delta_2-2}}\,
\delta^{(2)}(z_{12}),
&\mathrm E.
\end{cases}
\label{eq:spin-s-upper-two-point}
\end{align}
All correlators involving any other independent component vanish,
up to the usual scalar contact-term ambiguities at exceptional
dimensions. For $s=2$, this becomes
\begin{align}
\left\langle
\widehat{\mathcal T}^{\Delta_1}_{uu}(x_1)
\widehat{\mathcal T}^{\Delta_2}_{uu}(x_2)
\right\rangle_{\mathrm{M/E}}
&=
\begin{cases}
\displaystyle
\frac{C_{\mathrm{upper}}^{\mathrm M}}
{z_{12}^{\Delta_1}\bar z_{12}^{\Delta_2}}\,
\delta_{\Delta_1,\Delta_2},
&\mathrm M,
\\[8pt]
\displaystyle
\frac{C_{\mathrm{upper}}^{\mathrm E}}
{u_{12}^{\Delta_1+\Delta_2-2}}\,
\delta^{(2)}(z_{12}),
&\mathrm E.
\end{cases}
\label{eq:spin-two-upper-two-point}
\end{align}
Every correlator containing
$\widehat{\mathcal T}_{uz}^\Delta$,
$\widehat{\mathcal T}_{u\bar z}^\Delta$,
$\widehat{\mathcal T}_{zz}^\Delta$ or
$\widehat{\mathcal T}_{\bar z\bar z}^\Delta$
vanishes in these branches.

\subsubsection{Decoupling of the $u$-components}

For a field of spin $s\geq 1$, we have seen that the Ward identities for the the lower- and upper-multiplets select different components of the two-point function. In the lower multiplet, every two-point function with at least one
$u$ index vanishes. Only
the two transverse components $\widehat{\mathcal T}^{\Delta}_{z^s}$
and $\widehat{\mathcal T}^{\Delta}_{\bar z^s}$ contribute.
The electric branch pairs only opposite Carrollian spins, so that
$\widehat{\mathcal T}^{\Delta}_{z^s}$ pairs with
$\widehat{\mathcal T}^{\Delta}_{\bar z^s}$. The magnetic branch
pairs only equal Carrollian spins, so that each component pairs with itself. In the upper multiplet, only the two-point function of the
zero Carrollian spin component $\widehat{\mathcal T}^{\Delta}_{u^s}$ with
itself is selected. It has both a magnetic and an electric branch
for generic $\Delta$.

As will be explained in Section \ref{sec:Spinning Carrollian amplitudes}, in flat-space holography, the two transverse components of the lower multiplet,
$\widehat{\mathcal T}^{\Delta}_{z^s}$ and
$\widehat{\mathcal T}^{\Delta}_{\bar z^s}$, describe the two radiative
modes of a four-dimensional massless spin-$s$ field. The decoupling of the $u$-components
therefore gives a boundary interpretation of the bulk helicity-projection.

\section{Carrollian limit of spinning correlators}
\label{sec:spinning-correlators}

In the previous section, we explained how spinning conformal primaries reorganize into conformal Carrollian primary multiplets in the $c\to0$ limit. We derived the corresponding Ward identities and used them to constrain the two-point functions. In this section, we study the $c\to0$ limit of spinning correlators in CFT$_3$. We first show that the limit of the spinning two-point functions reproduces the structures obtained in the previous section. We then analyze the limit of spinning three-point functions for a class of holographically relevant interactions.

\subsection{Two-point functions}
\label{sec:Two-point functions}

\subsubsection{Spin 0}
\label{sec3:Spin 0}

A two-point function in CFT$_3$ vanishes unless the two conformal
dimensions and spins agree, so we set $\Delta_1=\Delta_2=\Delta$ throughout.
The Lorentzian time-ordered two-point function of a scalar primary field is
\begin{equation}
\label{eq:2pt-scalar-CFT}
    \left\langle
        \mathcal O^\Delta(x_1)\mathcal O^\Delta(x_2)
    \right\rangle
    =
    \frac{C(\Delta)}{(x_{12}^2+i\eta)^\Delta}
    =
    \frac{C(\Delta)}
    {\left(-c^2u_{12}^2+2|z_{12}|^2+i\eta\right)^\Delta},
\end{equation}
where $x_{12}^a=(cu_{12},z_{12},\bar z_{12})$, $x_{12}^2=\eta_{ab}x_{12}^a x_{12}^b$ and $\eta_{ab}$ as in \eqref{eq:bondi-metric}.
Here and below, $\eta>0$ denotes the infinitesimal time-ordering
prescription, with $\eta\to0^+$. The scalar two-point function is completely fixed by $3d$ conformal
invariance, up to the overall normalization $C(\Delta)$.

The Carrollian limit of \eqref{eq:2pt-scalar-CFT}, studied in~\cite{Alday:2024yyj, Kulkarni:2025qcx}, yields two
branches, depending on the scaling $\rho_{\mathcal O}$ chosen
in~\eqref{eq:expansion c}. We write both contractions as
$\lim_{c\to0}c^{-2\rho_{\mathcal O}}$, with
$\rho_{\mathcal O}=0$ and $\rho_{\mathcal O}=1-\Delta$ denoting
the scalings to obtain the magnetic and electric branches, respectively:
\begin{equation}
\label{eq:2pt-scalar-branches}
    \lim_{c\to0}c^{-2\rho_{\mathcal O}}
    \left\langle
        \mathcal O_\Delta(x_1)\mathcal O_\Delta(x_2)
    \right\rangle
    =
    \begin{cases}
        \displaystyle
        \frac{C(\Delta)}
        {2^\Delta z_{12}^{\Delta}\bar z_{12}^{\Delta}},
        &\rho_{\mathcal O}=0,
        \\[8pt]
        \displaystyle
        \frac{\pi C(\Delta)}{2(\Delta-1)}
        \frac{\delta^{(2)}(z_{12})}
        {\left(-u_{12}^2+i\eta\right)^{\Delta-1}},
        &\rho_{\mathcal O}=1-\Delta.
    \end{cases}
\end{equation}
The magnetic expressions are understood at $z_{12}\ne0$, whereas
the electric limits are distributional limits in the transverse
coordinates at $u_{12}\ne0$, initially for
$\operatorname{Re}\Delta>1$. In particular, the magnetic
limit need not exist as a distribution on the whole transverse plane
without subtracting terms supported at $z_{12}=0$.
We use $\int d^2z\,\delta^{(2)}(z)f(z,\bar z)=f(0,0)$, with
$d^2z=d(\operatorname{Re}z)\,d(\operatorname{Im}z)$.
The scalar value $\Delta=1$ requires a separate logarithmic analysis \cite{Donnay:2022wvx,Mason:2023mti,Fredenhagen:2026pia}.

These are precisely the magnetic and electric structures derived from
the Carrollian Ward identities
in~\eqref{eq:scalar-Carrollian-two-point}, with
$\Delta_1=\Delta_2=\Delta$, and $C_{\mathrm{E}}$ and $C_{\mathrm{M}}$ fixed in terms of $C(\Delta)$. Hence a non-vanishing electric
two-point function fixes $\rho_{\mathcal O}=1-\Delta$, while
a non-vanishing magnetic two-point function fixes
$\rho_{\mathcal O}=0$.

Let us now keep the higher-order terms in~\eqref{eq:expansion c}. We use the same notations as in \eqref{eq:notations}. At
relative order $c^{2n}$, the parent two-point function determines the
sum $G^{(2n)}$ of all pairings in which the two insertions contribute
orders $c^{2p}$ and $c^{2q}$ with $p+q=n$. In the magnetic scaling ($\rho_\mathcal{O} =0$), expanding
Eq.~\eqref{eq:2pt-scalar-CFT} in $c$ at $z_{12}\neq0$ gives
\begin{equation}
 G_{\mathrm M}^{(2n)}
 =\frac{C(\Delta)}{2^\Delta}
  \frac{(\Delta)_n}{2^n n!}\,
  \frac{u_{12}^{2n}}{(z_{12}\bar z_{12})^{\Delta+n}} .
\end{equation} 

In the electric scaling ($\rho_{\mathcal O}=1-\Delta$), we set $z_{12}=cw$ and expand a transverse
test function about $z_{12}=0$. At order $c^{2n}$, the angular integral
selects the term proportional to $w^n\bar w^n$, giving
\begin{equation}
 G_{\mathrm E}^{(2n)}
 =\frac{\pi C(\Delta)}{2(\Delta-1)}
  \frac{u_{12}^{2n}}{2^n n!(2-\Delta)_n}\,
  \frac{(\partial_{z_{12}}\partial_{\bar z_{12}})^n
        \delta^{(2)}(z_{12})}
       {(-u_{12}^2+i\eta)^{\Delta-1}} .
\end{equation}
This is the part supported at $z_{12}=0$. 

The $n=0$ terms reproduce~\eqref{eq:2pt-scalar-branches}. At higher
orders, both expressions reproduce the terms fixed recursively by
the Ward identities in \eqref{eq:scalar-magnetic-expansion-main} and \eqref{eq:scalar-electric-expansion-main}. For the parent correlator with fixed normalisation $C(\Delta)$, only the homogeneous coefficients $C_{\mathrm M,0}$ and $C_{\mathrm E,0}$ are nonzero, and both are fixed by $C(\Delta)$. In the full electric expansion, the
magnetic contribution also enters at order $c^{2\Delta-2}$. When the
two series overlap, logarithms can appear, already at order $c^2$
for $\Delta=2$.

\subsubsection{Spin 1}
\label{sec:climitspin1}

Let us now extend this result to the spin-$1$ case. The CFT$_3$
two-point function of a spin-one conformal primary is
\begin{equation}
\label{eq:2pt-J}
    \left\langle
        \mathcal J^\Delta_{a}(x_1)
        \mathcal J^\Delta_{b}(x_2)
    \right\rangle
    =
    \frac{C(\Delta)}{(x_{12}^2+i\eta)^\Delta}
    \left(
        \eta_{ab}
        -\frac{2x_{12,a}x_{12,b}}{x_{12}^2+i\eta}
    \right).
\end{equation}
Here $a,b$ refer to the coordinates
$x^a = (x^0,z,\bar z)=(cu,z,\bar z)$, so that $\mathcal J_{u}^\Delta =c\,\mathcal J_{0}^\Delta$.

\paragraph{Lower multiplet}
As in the scalar case, the $c\to0$ limit depends on the scaling
chosen in~\eqref{eq:J-general-rescaling}. We first consider the lower
multiplet, for which
\begin{equation}
\label{eq:2pt-J-common-rescaling}
    \rho_u=\rho_z=\rho_{\bar z}=\rho_{\mathcal J},
    \qquad
    \mathcal J^\Delta_a
    =c^{\rho_{\mathcal J}}\widehat{\mathcal J}^\Delta_a + \mathcal{O}(c^{\rho_{\mathcal J} +2}),
    \qquad a=u,z,\bar z.
\end{equation}
The transverse components of opposite Carrollian spin yield
\begin{equation}
\label{eq:2pt-transverse}
    \lim_{c\to0}c^{-2\rho_{\mathcal J}}
    \left\langle
        \mathcal J^\Delta_{\bar z}(x_1)
        \mathcal J^\Delta_z(x_2)
    \right\rangle
    =
    \begin{cases}
        0, & \rho_{\mathcal J}=0,
        \\[6pt]
        \displaystyle
        \frac{\pi C(\Delta)}{2\Delta}
        \frac{\delta^{(2)}(z_{12})}
             {(-u_{12}^2+i\eta)^{\Delta-1}},
        & \rho_{\mathcal J}=1-\Delta.
    \end{cases}
\end{equation}
The transverse components with equal Carrollian spin instead contribute only to the
magnetic branch:
\begin{equation}
\label{eq:2pt-like-helicity}
    \lim_{c\to0}c^{-2\rho_{\mathcal J}}
    \left\langle
        \mathcal J^\Delta_z(x_1)
        \mathcal J^\Delta_z(x_2)
    \right\rangle
    =
    \begin{cases}
        \displaystyle
        -\frac{C(\Delta)}
              {2^\Delta z_{12}^{\Delta+1}\bar z_{12}^{\Delta-1}},
        & \rho_{\mathcal J}=0,
        \\[8pt]
        0, & \rho_{\mathcal J}=1-\Delta.
    \end{cases}
\end{equation}
The $\bar z\bar z$ result follows by exchanging $z$ and $\bar z$. Every correlator containing $\mathcal J^\Delta_u$ vanishes in both branches:
\begin{equation}
\label{eq:2pt-temporal-decoupling}
    \lim_{c\to0}c^{-2\rho_{\mathcal J}}
    \left\langle
        \mathcal J^\Delta_u(x_1)
        \mathcal J^\Delta_a(x_2)
    \right\rangle
    =0,
    \qquad
    a=u,z,\bar z,
    \qquad
    \rho_{\mathcal J}=0,\;1-\Delta.
\end{equation}
This decoupling concerns the limiting two-point functions of the
lower multiplet. It does not imply
$\widehat{\mathcal J}^\Delta_u=0$ as an operator identity. 

The above results for the two-point functions agree with those obtained in Section \ref{sec:Lower multiplet} from the Ward identities. In particular, they require particular electric/magnetic scalings $\rho_\mathcal{J}$ in \eqref{eq:J-rescaling-final} to obtain non-trivial results.  

\paragraph{Upper multiplet}
For the upper multiplet, we take
\begin{equation}
\label{eq:2pt-J-upper-rescaling}
    \rho_z=\rho_{\bar z}=\rho_{\mathcal J},
    \qquad
    \rho_u=\rho_{\mathcal J}+2.
\end{equation}
At fixed $z_{12}\ne0$, the unrescaled $uu$ correlator is of order
$c^2$. In the electric limit, its integral over the transverse plane
scales as $c^{4-2\Delta}$ for generic $\Delta$. The magnetic and
electric branches therefore correspond to $\rho_{\mathcal J}=-1$
and $\rho_{\mathcal J}=-\Delta$, respectively. The temporal
components yield
\begin{equation}
\label{eq:2pt-upper-temporal}
    \lim_{c\to0}c^{-2(\rho_{\mathcal J}+2)}
    \left\langle
        \mathcal J^\Delta_u(x_1)
        \mathcal J^\Delta_u(x_2)
    \right\rangle
    =
    \begin{cases}
        \displaystyle
        -\frac{C(\Delta)}
              {2^\Delta z_{12}^\Delta\bar z_{12}^\Delta},
        & \rho_{\mathcal J}=-1,
        \\[8pt]
        \displaystyle
        \frac{\pi C(\Delta)(\Delta-2)}{2\Delta(\Delta-1)}
        \frac{\delta^{(2)}(z_{12})}
             {(-u_{12}^2+i\eta)^{\Delta-1}},
        & \rho_{\mathcal J}=-\Delta.
    \end{cases}
\end{equation}
Every two-point function containing $\mathcal J^\Delta_z$ or
$\mathcal J^\Delta_{\bar z}$ vanishes in both branches. For a
conserved current, $\Delta=2$, the electric $uu$ coefficient also
vanishes, up to contact terms at full spacetime coincidence. Again, these results are compatible with the general expressions derived from the Ward identities in Section \ref{sec:Upper multiplet}.

\subsubsection{Spin $s$}

The same analysis applies to a symmetric tracefree spin-$s$
conformal primary $\mathcal T^\Delta_{a_1\cdots a_s}$.
For $s\ge1$, its CFT$_3$ two-point function can be written as
\begin{equation}
\label{eq:2pt-spin-s-CFT}
    \left\langle
        \mathcal T^\Delta_{a_1\cdots a_s}(x_1)
        \mathcal T^\Delta_{b_1\cdots b_s}(x_2)
    \right\rangle
    =
    \frac{C_s(\Delta)}
    {(x_{12}^2+i\eta)^\Delta}
    \operatorname{STF}_{a_1\cdots a_s}
    \operatorname{STF}_{b_1\cdots b_s}
    \left[
        I_{a_1b_1}(x_{12})\cdots I_{a_sb_s}(x_{12})
    \right],
\end{equation}
where
\begin{equation}
    I_{ab}(x)=\eta_{ab}-\frac{2x_a x_b}{x^2+i\eta},
\end{equation}
and $\operatorname{STF}$ denotes symmetrization with unit weight
and subtraction of all traces with $\eta_{ab}$. Using the notation
$\mathcal T^\Delta_{m,l,n}
=\mathcal T^\Delta_{z^m u^l\bar z^n}$,
with $m+l+n=s$, tracelessness gives
\begin{equation}
\label{eq:2pt-spin-s-trace}
    \mathcal T^\Delta_{m,l+2,n}
    =2c^2\mathcal T^\Delta_{m+1,l,n+1}.
\end{equation}
The Carrollian spin of each component is
$h=k-\bar k=m-n$.

\paragraph{Lower multiplet}
We use the $2s+1$ independent
components with $mn=0$ and first choose the lower-multiplet scaling
\begin{equation}
\label{eq:2pt-spin-s-lower-rescaling}
    \mathcal T^\Delta_{m,l,n}
    =c^{\rho_{\mathcal T}}\widehat{\mathcal T}^\Delta_{m,l,n}
    +\mathcal O(c^{\rho_{\mathcal T}+2}),
    \qquad mn=0.
\end{equation}
Trace subtraction does not affect the components with extremal Carrollian spins $h=\pm s$,
since $\eta_{zz}=\eta_{\bar z\bar z}=0$.
The two-point function of components with opposite Carrollian spins
gives
\begin{equation}
\label{eq:2pt-spin-s-opposite}
    \lim_{c\to0}c^{-2\rho_{\mathcal T}}
    \left\langle
        \mathcal T^\Delta_{z^s}(x_1)
        \mathcal T^\Delta_{\bar z^s}(x_2)
    \right\rangle
    =
    \begin{cases}
        0,&\rho_{\mathcal T}=0,
        \\[6pt]
        \displaystyle
        \frac{\pi C_s(\Delta)}{2(\Delta+s-1)}
        \frac{\delta^{(2)}(z_{12})}
        {\left(-u_{12}^2+i\eta\right)^{\Delta-1}},
        &\rho_{\mathcal T}=1-\Delta.
    \end{cases}
\end{equation}
The two-point function of components with equal Carrollian spins
instead gives
\begin{equation}
\label{eq:2pt-spin-s-equal}
    \lim_{c\to0}c^{-2\rho_{\mathcal T}}
    \left\langle
        \mathcal T^\Delta_{z^s}(x_1)
        \mathcal T^\Delta_{z^s}(x_2)
    \right\rangle
    =
    \begin{cases}
        \displaystyle
        \frac{(-1)^s C_s(\Delta)}
        {2^\Delta z_{12}^{\Delta+s}\bar z_{12}^{\Delta-s}},
        &\rho_{\mathcal T}=0,
        \\[8pt]
        0,&\rho_{\mathcal T}=1-\Delta.
    \end{cases}
\end{equation}
The anti-holomorphic result follows by exchanging $z$ and $\bar z$.
In the electric limit, setting $z_{12}=cw$ shows that a pairing
with $l_1+l_2>0$ is suppressed by at least $c^{l_1+l_2}$.
Such components also vanish in the magnetic limit. Hence
\begin{equation}
\label{eq:2pt-spin-s-temporal}
    \lim_{c\to0}c^{-2\rho_{\mathcal T}}
    \left\langle
        \mathcal T^\Delta_{m_1,l_1,n_1}(x_1)
        \mathcal T^\Delta_{m_2,l_2,n_2}(x_2)
    \right\rangle
    =0,
    \qquad
    l_1+l_2>0,
    \quad m_i n_i=0,
\end{equation}
for $\rho_{\mathcal T}=0$ and $\rho_{\mathcal T}=1-\Delta$.
Since the only independent components with $l=0$ have
Carrollian spins $h=\pm s$,
these results reproduce
the magnetic structure with equal Carrollian spins
and the electric structure with opposite Carrollian spins
derived from the lower-multiplet Ward identities.
We refer to Appendix \ref{app:2pt-computation} for more details
on the Carrollian limit of the spin-$s$ two-point function.

For spin $2$, the tracefree tensor structure is explicitly
\begin{equation}
\label{eq:2pt-spin-two-CFT}
    \left\langle
        \mathcal T^\Delta_{ab}(x_1)
        \mathcal T^\Delta_{cd}(x_2)
    \right\rangle
    =
    \frac{C_2(\Delta)}{(x_{12}^2+i\eta)^\Delta}
    \left[
        \frac12\left(I_{ac}I_{bd}+I_{ad}I_{bc}\right)
        -\frac13\eta_{ab}\eta_{cd}
    \right].
\end{equation}
The independent $(u,z,\bar z)$ components are
$\mathcal T^\Delta_{uu}$,
$\mathcal T^\Delta_{uz}$,
$\mathcal T^\Delta_{u\bar z}$,
$\mathcal T^\Delta_{zz}$ and
$\mathcal T^\Delta_{\bar z\bar z}$.
The two-point function of transverse components with opposite
Carrollian spins gives
\begin{equation}
\label{eq:2pt-spin-two-opposite}
    \lim_{c\to0}c^{-2\rho_{\mathcal T}}
    \left\langle
        \mathcal T^\Delta_{zz}(x_1)
        \mathcal T^\Delta_{\bar z\bar z}(x_2)
    \right\rangle
    =
    \begin{cases}
        0,&\rho_{\mathcal T}=0,
        \\[6pt]
        \displaystyle
        \frac{\pi C_2(\Delta)}{2(\Delta+1)}
        \frac{\delta^{(2)}(z_{12})}
        {\left(-u_{12}^2+i\eta\right)^{\Delta-1}},
        &\rho_{\mathcal T}=1-\Delta,
    \end{cases}
\end{equation}
while
the two-point function of components with equal Carrollian spins gives
\begin{equation}
\label{eq:2pt-spin-two-equal}
    \lim_{c\to0}c^{-2\rho_{\mathcal T}}
    \left\langle
        \mathcal T^\Delta_{zz}(x_1)
        \mathcal T^\Delta_{zz}(x_2)
    \right\rangle
    =
    \begin{cases}
        \displaystyle
        \frac{C_2(\Delta)}
        {2^\Delta z_{12}^{\Delta+2}\bar z_{12}^{\Delta-2}},
        &\rho_{\mathcal T}=0,
        \\[8pt]
        0,&\rho_{\mathcal T}=1-\Delta.
    \end{cases}
\end{equation}
The $\bar z\bar z,\bar z\bar z$ result follows by exchanging
$z$ and $\bar z$. Every pairing containing
$\mathcal T^\Delta_{uu}$,
$\mathcal T^\Delta_{uz}$ or
$\mathcal T^\Delta_{u\bar z}$ vanishes in both branches.

Finally, the dependent component $\mathcal T^\Delta_{z\bar z}$
must be reconstructed using
$\mathcal T^\Delta_{uu}=2c^2\mathcal T^\Delta_{z\bar z}$
before taking the limit. In particular,
\begin{equation}
\label{eq:2pt-spin-two-dependent-trace}
    \left\langle
        \mathcal T^\Delta_{z\bar z}(x_1)
        \mathcal T^\Delta_{z\bar z}(x_2)
    \right\rangle
    =
    \frac{1}{4c^4}
    \left\langle
        \mathcal T^\Delta_{uu}(x_1)
        \mathcal T^\Delta_{uu}(x_2)
    \right\rangle.
\end{equation}
Thus temporal decoupling on the independent basis does not by
itself imply a vanishing limit for the dependent component.

\paragraph{Upper multiplet}
For the upper multiplet, we take
$\mathcal T^\Delta_{m,l,n}
=c^{\rho_{\mathcal T}+2l}\widehat{\mathcal T}^\Delta_{m,l,n}
+\mathcal O(c^{\rho_{\mathcal T}+2l+2})$,
with $mn=0$. Only the pairing with $l_1=l_2=s$ can survive, in
agreement with the upper-multiplet Ward identities. For this
all-temporal component, the tracefree projector gives a factor
$s!/(2s-1)!!$, and we obtain
\begin{equation}
\label{eq:2pt-spin-s-upper-temporal}
    \lim_{c\to0}c^{-2(\rho_{\mathcal T}+2s)}
    \left\langle
        \mathcal T^\Delta_{0,s,0}(x_1)
        \mathcal T^\Delta_{0,s,0}(x_2)
    \right\rangle
    =
    \frac{s!\,C_s(\Delta)}{(2s-1)!!}
    \begin{cases}
        \displaystyle
        \frac{(-1)^s}{2^\Delta z_{12}^\Delta\bar z_{12}^\Delta},
        &\rho_{\mathcal T}=-s,
        \\[8pt]
        \displaystyle
        \frac{\pi\,\Gamma(\Delta-1)^2}
             {2\Gamma(\Delta-s-1)\Gamma(\Delta+s)}
        \frac{\delta^{(2)}(z_{12})}
             {(-u_{12}^2+i\eta)^{\Delta-1}},
        &\rho_{\mathcal T}=1-\Delta-s.
    \end{cases}
\end{equation}
All other independent pairings vanish at $z_{12}\ne0$ in the
magnetic branch and as transverse distributions at $u_{12}\ne0$
in the electric branch. For a conserved current, $\Delta=s+1$,
the electric coefficient also vanishes.

\subsection{Three-point function}
\label{sec:Three-point functions}

In this section, we focus on the lower multiplet, which is relevant for the holographic applications discussed in the following sections. We restrict to the leading electric branch, which describes the scattering of finite-energy (or hard) massless particles in the four-dimensional bulk.

When the transverse part of the Carrollian metric is Euclidean, the electric three-point function can have support only when the three operators are inserted on the same null generator, i.e.\ when $z_1=z_2=z_3$ and $\bar z_1=\bar z_2=\bar z_3$. This is the holographic counterpart of the fact that, in Lorentzian signature $(1,3)$, momentum conservation forces three real massless momenta to be collinear.

To allow for non-collinear three-point kinematics, we work in Klein signature $(2,2)$. In the three-dimensional Carrollian CFT, this amounts to taking the transverse part of the metric to be Lorentzian, so that $z$ and $\bar z$ are independent real coordinates. The massless three-point kinematics then admits two branches. In this section, we consider the branch on which $z_1=z_2=z_3$ while the $\bar z_i$ can be distinct. The other branch is obtained by exchanging $z$ and $\bar z$.

\subsubsection{General structure and its electric limit}

To write the three-point function for arbitrary components, we introduce
an auxiliary null polarisation vector $\varepsilon_i$ at each insertion
$x_i$ and write
\[
  \mathcal T_{s_i}^{\Delta_i}(x_i,\varepsilon_i)
  = \varepsilon_i^{a_1}\cdots\varepsilon_i^{a_{s_i}}
    \mathcal T^{\Delta_i}_{a_1\cdots a_{s_i}}(x_i),
  \qquad g_{ab}\varepsilon_i^a\varepsilon_i^b=0.
\]
For example, choosing $\varepsilon_i=\partial_z$ selects
$\mathcal T^{\Delta_i}_{z^{s_i}}=\mathcal T^{\Delta_i}_{s_i,0,0}$,
in the notation of the previous sections. This is a convenient way to encode the symmetric tracelessness condition on $\mathcal T^{\Delta_i}_{a_1\cdots a_{s_i}}(x_i)$. The parity-even part of its three-point function has the form~\cite{Costa:2011mg}
\begin{equation}\label{eq:3pt-general}
  \left\langle\prod_{i=1}^3
  \mathcal T_{s_i}^{\Delta_i}(x_i,\varepsilon_i)\right\rangle
  =
  \frac{Q(V_{1,23},V_{2,31},V_{3,12},H_{12},H_{23},H_{31})}
       {(x_{12}^2)^{\tau_{12}}(x_{23}^2)^{\tau_{23}}
        (x_{31}^2)^{\tau_{31}}},
\end{equation}
where $\tau_{ij}=\Delta_{ij}+(s_i+s_j-s_k)/2$,
$\Delta_{ij}=(\Delta_i+\Delta_j-\Delta_k)/2$ and $k$ is the
remaining point. With $x_{ij}=x_i-x_j$, the building blocks are
\begin{align}
 H_{ij}
 &=x_{ij}^2(\varepsilon_i\cdot\varepsilon_j)
    -2(\varepsilon_i\cdot x_{ij})(\varepsilon_j\cdot x_{ij}),
    \label{eq:Hij}\\
 V_{i,jk}
 &=\frac{x_{ij}^2(\varepsilon_i\cdot x_{ik})
          -x_{ik}^2(\varepsilon_i\cdot x_{ij})}{x_{jk}^2}.
    \label{eq:Vijk}
\end{align}
The polynomial $Q$ contains precisely $s_i$ powers of each
$\varepsilon_i$. Thus each $H_{ij}$ supplies one index at $i$ and one
at $j$, while $V_{i,jk}$ supplies one at $i$. Each independent
structure has its own coefficient. In three dimensions the monomials
can obey algebraic relations. Parity-odd structures require the
Levi-Civita tensor and are outside the sector considered here.

To take the electric Carrollian limit of the three-point correlator \eqref{eq:3pt-general}, we first extend the prescription developed for scalar correlators in \cite{Alday:2024yyj,Kulkarni:2025qcx} to spinning correlators. In our set-up $z$ and $\bar z$ are independent real coordinates.
We consider the branch $z_1=z_2=z_3$ at
distinct $\bar z_i$. Hence, in what follows, we extract the coefficient of \(\delta(z_{12})\delta(z_{31})\) in the leading electric three-point function. For a fixed tensor component, let $F_c(u_i,\bar z_i)$ denote the result
of the transverse integration at finite $c$, as prescribed below. For the lower multiplet with electric scaling $\rho_i=1-\Delta_i$,
the Carrollian three-point function on the
branch of interest is
\begin{equation}\label{eq:carr-3pt-def}
 \left\langle \prod_{i=1}^3
     \widehat{\mathcal T}_{s_i}^{\Delta_i}(x_i)
 \right\rangle_{K,{\rm el}}
 =
 \left[\lim_{c\to0} c^{\Delta_1+\Delta_2+\Delta_3-3}
       F_c(u_i,\bar z_i)\right]
 \delta(z_{12})\delta(z_{31})
\end{equation}
with the chosen component understood on both sides. The subscript $K$ indicates that we analytically continue the correlator to Klein signature before taking the Carrollian limit. Any explicit
$c$-dependence of its tensor numerator or coupling is included in $F_c$.

Since both delta
functions have unit integral, integrating over $z_{12}$ and $z_{31}$
extracts their coefficient. To compute this coefficient from the CFT
correlator \eqref{eq:3pt-general}, we first perform the transverse integration at finite $c$,
keeping the $u_i$ and $\bar z_i$ fixed, and then take the rescaled
limit in Eq.~\eqref{eq:carr-3pt-def}. Denoting the finite-$c$ integral
by $F_c$, we obtain
\begin{equation}\label{eq:3pt-transverse-integral}
 F_c(u_i,\bar z_i)=
 \int_K dz_{12}\,dz_{31}\;
 \frac{\bigl[Q\bigr]_{\text{chosen component}}}
 {(x_{12}^2)^{\tau_{12}}(x_{23}^2)^{\tau_{23}}(x_{31}^2)^{\tau_{31}}}.
\end{equation}
Here the subscript $K$ indicates that the transverse integration
is performed in Klein signature, following the prescription
of~\cite{Alday:2024yyj}. The corresponding scalar integral,
which will serve as the building block for all spinning correlators,
is given in Eq.~\eqref{eq:master-integral} below. During the integration $z_{12}$ and $z_{31}$ are variables.
The delta functions in Eq.~\eqref{eq:carr-3pt-def} specify the support
of the correlator after taking the Carrollian limit.

Consider first the integral with unit numerator. We denote its value by
\[
 K_c(p_{12},p_{23},p_{31})
 =\int_K \frac{dz_{12}\,dz_{31}}
 {(x_{12}^2)^{p_{12}}(x_{23}^2)^{p_{23}}(x_{31}^2)^{p_{31}}}.
\]
Its three arguments are simply the powers of $x_{12}^2$, $x_{23}^2$
and $x_{31}^2$ in the denominator. A spinning numerator can be reduced
to a sum of integrals of this same form. To see how this works, insert a single factor of $z_{12}$ in the
numerator. Since $x_{12}^2=2z_{12}\bar z_{12}-c^2u_{12}^2$ and
$\bar z_{12}\ne0$ on the branch under consideration, we can write $
 z_{12}=\frac{x_{12}^2+c^2u_{12}^2}{2\bar z_{12}}$. The first term cancels one power of $x_{12}^2$ in the denominator. In
the second term, $c^2u_{12}^2$ is constant under the integral. Thus
\begin{align}
 &\int_K \frac{z_{12}\,dz_{12}\,dz_{31}}
 {(x_{12}^2)^{p_{12}}(x_{23}^2)^{p_{23}}(x_{31}^2)^{p_{31}}} =
 \frac{K_c(p_{12}-1,p_{23},p_{31})
       +c^2u_{12}^2 K_c(p_{12},p_{23},p_{31})}{2\bar z_{12}} .
\end{align}
For $m$ powers of $z_{ij}$ the same argument gives
\begin{equation}\label{eq:3pt-numerator-reduction}
 \frac{z_{ij}^{m}}{(x_{ij}^2)^p}
 =
 \frac{1}{(2\bar z_{ij})^{m}}
 \sum_{r=0}^{m}\binom{m}{r}
 (c^2u_{ij}^2)^{m-r}\frac{1}{(x_{ij}^2)^{p-r}} .
\end{equation}
Applying this identity to each term of $Q$ leaves only scalar
integrals, multiplied by factors depending on $c,u_i,\bar z_i$.
Their sum, with the coefficients from $Q$, gives $F_c$.

The scalar integral can now be used for all tensor components. With
$A=p_{12}+p_{23}+p_{31}-2$ and
$U=u_1\bar z_{23}+u_2\bar z_{31}+u_3\bar z_{12}$, its value in our
conventions is
\begin{equation}\label{eq:master-integral}
 K_c(p_{12},p_{23},p_{31})=
 \frac{\pi^2\Gamma(A)}
      {c^{2A}\Gamma(p_{12})\Gamma(p_{23})\Gamma(p_{31})}
 \frac{\Theta(\bar z_{12}\bar z_{31})\,
       (\bar z_{12})^{A-p_{12}}(\bar z_{23})^{A-p_{23}}
       (\bar z_{31})^{A-p_{31}}}
      {\bigl(U+i\eta\,\operatorname{sgn}(\bar z_{23})\bigr)^{2A}} .
\end{equation}
The step function selects the orderings in which $\bar z_1$ lies
between $\bar z_2$ and $\bar z_3$. The time prescription is
$\eta\to0^+$. For generic powers the result is understood by analytic
continuation, with $(\bar z_{ij})^\nu=(\bar z_{ij}+i\eta)^\nu$ on the
principal branch.

For the spin-one example below, choosing $\varepsilon_1=\partial_z$ gives
\[
 V_{1,23}\big|_{\varepsilon_1=\partial_z}
 =-\bar z_{31}\frac{x_{12}^2}{x_{23}^2}
  -\bar z_{12}\frac{x_{31}^2}{x_{23}^2}.
\]
Both terms raise the denominator power on pair $23$ by one. The first
lowers the power on pair $12$ by one, and the second lowers the power
on pair $31$ by one. Their contribution to $F_c$, up to the overall
three-point coefficient, is therefore
\begin{equation}\label{eq:3pt-kernel-vector-example}
 -\bar z_{31}K_c(\tau_{12}-1,\tau_{23}+1,\tau_{31})
 -\bar z_{12}K_c(\tau_{12},\tau_{23}+1,\tau_{31}-1).
\end{equation}

 In the following, we apply this general procedure to explicit examples of interactions involving spin-one fields that are relevant for holographic description of $4d$ bulk theories. This amounts to choosing particular polynomials $Q$ in the general structure \eqref{eq:3pt-general}. Further details are provided in Appendix \ref{app:3pt-computation}.

\subsubsection{Spin-$1$--scalar--scalar interaction}
\label{sec:spin1scalar}

We consider a complex scalar $\phi$ minimally coupled to a gauge field $A_\mu$ in the AdS$_4$ bulk,
\begin{equation}\label{eq:JOO-action}
 S=-\int d^4x\,\sqrt{-g}\,
 \left[g^{\mu\nu}(D_\mu\phi)^*D_\nu\phi+m^2|\phi|^2\right],
 \qquad D_\mu\phi=(\partial_\mu-ieA_\mu)\phi .
\end{equation}
To first order in $A_\mu$, this gives
\begin{equation}\label{eq:JOO-interaction}
 S_{\mathrm{int}}=\kappa_{\mathcal{J}\mathcal O\mathcal O}
 \int d^4x\,\sqrt{-g}\,A^\mu\mathcal{J}_\mu,
 \qquad
 \mathcal{J}_\mu=i(\phi^*\partial_\mu\phi-\phi\partial_\mu\phi^*),
 \qquad \kappa_{\mathcal{J}\mathcal O\mathcal O}=-e .
\end{equation}
The coupling is dimensionless and carries no additional power of $c$.
For a conserved boundary current, $\Delta_1=2$. The scalar and its
conjugate have the same dimension, $\Delta_2=\Delta_3$. We keep the dimensions general in the formulas
below by analytic continuation.

Throughout the scalar--photon calculation, $\mathcal JOO$ denotes
$\langle\mathcal J(x_1)\mathcal O(x_2)\mathcal O^\dagger(x_3)\rangle$,
with the opposite charges of the scalar insertions understood.\footnote{Following the conventions of
Section~\ref{sec:flat-witten}, we include an overall factor
$\beta_3=-4\epsilon_1\epsilon_2\epsilon_3/\pi$ in the normalisation
of the cubic diagrams, where the $\epsilon_i$ label incoming and
outgoing legs. For $\Delta_1=2$ and $\Delta_2=\Delta_3$, dividing
the $\mathcal JOO$ coefficient by $\beta_3$ restores the
normalisation fixed by the local current Ward
identity~\eqref{quantum conservation}.} The conformal three-point function contains a single tensor structure,
\begin{equation}\label{eq:JOO-conformal}
 \left\langle
 \mathcal{J}^{\Delta_1}(x_1,\varepsilon_1)
 \mathcal O^{\Delta_2}(x_2)\mathcal O^{\Delta_3}(x_3)
 \right\rangle
 =
 -i\kappa_{\mathcal{J}\mathcal O\mathcal O}
 \mathcal N_{\Delta_1,\Delta_2,\Delta_3}^{(1,0,0)}
 \frac{V_{1,23}}
 {(x_{12}^2)^{\tau_{12}}(x_{23}^2)^{\tau_{23}}(x_{31}^2)^{\tau_{31}}},
\end{equation}
where $\tau_{12}=\Delta_{12}+\tfrac12$,
$\tau_{23}=\Delta_{23}-\tfrac12$ and $\tau_{31}=\Delta_{31}+\tfrac12$.
The cubic vertex fixes the coefficient to be
\begin{equation}\label{eq:JOO-normalisation}
 \mathcal N_{\Delta_1,\Delta_2,\Delta_3}^{(1,0,0)}
 =
 \frac{2\beta_3\pi^{3/2}
 \Gamma(\tfrac12\sum_i\Delta_i-1)
 \Gamma(\Delta_{12}+\tfrac12)\Gamma(\Delta_{23}+\tfrac12)
 \Gamma(\Delta_{31}+\tfrac12)}
 {\Gamma(\Delta_1+1)\Gamma(\Delta_2)\Gamma(\Delta_3)}
 C(\Delta_1)C_0(\Delta_2)C_0(\Delta_3).
\end{equation}
Here $C$ and $C_0$ are fixed by the normalisations of the spin-one and scalar two-point functions, respectively.\footnote{
In the vacuum normalisation of Eq.~\eqref{eq:2pt-J}, also used in
Eq.~\eqref{eq:YM-normalisation}, the conserved current has
$C(2)=2/\pi^2$. The Maxwell boundary Green function in
Eq.~\eqref{eq:JJAdS-to-section2} thus has coefficient
$iC(2)=2i/\pi^2$. For a scalar of integer dimension $\Delta>1$, we take
$C_0(\Delta)=\Gamma(\Delta)/[2\pi^{3/2}\Gamma(\Delta-\tfrac12)]$.
The corresponding scalar boundary Green function has coefficient
$-iC_0(\Delta)$ in the conventions of
Ref.~\cite{Alday:2024yyj}, Eqs.~(3.23) and~(3.31).}

To extract $\mathcal{J}^{\Delta_1}_z$, we choose
$\varepsilon_1=\partial_z$. The two terms of $V_{1,23}$ give the
shifted scalar integrals in Eq.~\eqref{eq:3pt-kernel-vector-example}.
They have the same dependence on $u_i$ and $\bar z_i$. Using
$\Gamma(x+1)=x\Gamma(x)$, their relative weights add to
$(\Delta_{12}-\tfrac12)+(\Delta_{31}-\tfrac12)=\Delta_1-1$.
The transverse integral scales as $c^{3-\sum_i\Delta_i}$, which is
cancelled by the electric rescaling in Eq.~\eqref{eq:carr-3pt-def}.
Substituting Eq.~\eqref{eq:JOO-normalisation} gives
\begin{align}
 \left\langle
 \widehat{\mathcal{J}}^{\Delta_1}_z(x_1)
 \widehat{\mathcal O}^{\Delta_2}(x_2)\widehat{\mathcal O}^{\Delta_3}(x_3)
 \right\rangle_{K,\mathrm{el}}
 &=
 \frac{i(2\pi)^4\beta_3\kappa_{\mathcal{J}\mathcal O\mathcal O}
        (\Delta_1-1)\Gamma(\sum_i\Delta_i-3)
        C(\Delta_1)C_0(\Delta_2)C_0(\Delta_3)}
       {2^{\sum_i\Delta_i-1}\Gamma(\Delta_1+1)\Gamma(\Delta_2)\Gamma(\Delta_3)}
 \nonumber\\
 &\qquad\times
 \frac{\bar z_{12}^{\Delta_3-1}\bar z_{23}^{\Delta_1-2}
       \bar z_{31}^{\Delta_2-1}}
      {\bigl(U+i\eta\,\operatorname{sgn}(\bar z_{23})\bigr)^{\sum_i\Delta_i-3}}
 \,\Theta(\bar z_{12}\bar z_{31})\,\delta(z_{12})\delta(z_{31}).
 \label{eq:JOO-general-result}
\end{align}

\subsubsection{Yang--Mills interaction}
\label{sec:Yang--Mills interaction}

The four-dimensional Yang--Mills action is
\begin{equation}\label{eq:YM-action}
 S_{\mathrm{YM}}=-\frac14\int d^4x\,\sqrt{-g}\,
 F_{\mu\nu}^a F^{a\,\mu\nu},
 \qquad
 F_{\mu\nu}^a=\partial_\mu A_\nu^a-\partial_\nu A_\mu^a
 +\kappa_{\mathrm{YM}}f^{abc}A_\mu^b A_\nu^c .
\end{equation}
Its cubic vertex is
\begin{equation}\label{eq:YM-cubic-action}
 S_{\mathrm{YM}}^{(3)}
 =-\kappa_{\mathrm{YM}}f^{abc}\int d^4x\,\sqrt{-g}\,
 (\partial_\mu A_\nu^a)A^{b\,\mu}A^{c\,\nu}.
\end{equation}
The coupling is dimensionless and carries no additional power of $c$.

Suppressing $f^{abc}$, the three-current correlator takes the form
\begin{equation}\label{eq:YM-conformal-three-point}
 \left\langle\prod_{i=1}^3\mathcal{J}^{\Delta_i}(x_i,\varepsilon_i)
 \right\rangle
 =
 \frac{3}{2}\kappa_{\mathrm{YM}}\mathcal N_{\Delta_1,\Delta_2,\Delta_3}^{(1,1,1)}
 \frac{V_1V_2V_3+V_1H_{23}+V_2H_{31}+V_3H_{12}}
 {(x_{12}^2)^{\tau_{12}}(x_{23}^2)^{\tau_{23}}(x_{31}^2)^{\tau_{31}}},
\end{equation}
where $V_1=V_{1,23}$, $V_2=V_{2,31}$, $V_3=V_{3,12}$ and
$\tau_{ij}=\Delta_{ij}+\tfrac12$. The conserved currents have
$\Delta_i=2$. We first keep the dimensions general as a formal
continuation of this tensor structure.\footnote{We extract the same factor
$\mathcal N_{\Delta_1,\Delta_2,\Delta_3}^{(1,1,1)}$
from the Yang--Mills and $F^3$ correlators. At $\Delta_i=2$,
the cubic vertices give the coefficients
$\tfrac32\kappa_{\mathrm{YM}}\mathcal N_{2,2,2}^{(1,1,1)}$
and $3c^2\kappa_{F^3}\mathcal N_{2,2,2}^{(1,1,1)}$
multiplying the tensor structures in
Eqs.~\eqref{eq:YM-conformal-three-point} and~\eqref{eq:3pt-F3},
respectively.} The global factor is
\begin{equation}\label{eq:YM-normalisation}
 \mathcal N_{\Delta_1,\Delta_2,\Delta_3}^{(1,1,1)}
 =
 \beta_3\pi^{3/2}\Gamma\!\left(\tfrac12\sum_i\Delta_i\right)
 \Gamma(\tau_{12})\Gamma(\tau_{23})\Gamma(\tau_{31})
 \prod_{i=1}^3\frac{C(\Delta_i)}{\Gamma(\Delta_i+1)} .
\end{equation}

Choosing $(\varepsilon_1,\varepsilon_2,\varepsilon_3)
=(\partial_{\bar z},\partial_z,\partial_z)$ selects the
$(-1,+1,+1)$ component. Applying the scalar kernel
\eqref{eq:master-integral} and rescaling by $c^{\sum_i\Delta_i-3}$
gives
\begin{align}
 \left\langle
 \widehat{\mathcal{J}}^{\Delta_1}_{\bar z}(x_1)
 \widehat{\mathcal{J}}^{\Delta_2}_z(x_2)
 \widehat{\mathcal{J}}^{\Delta_3}_z(x_3)
 \right\rangle_{K,\mathrm{el}}
 &=
 \frac{3\pi^2\kappa_{\mathrm{YM}}
       \mathcal N_{\Delta_1,\Delta_2,\Delta_3}^{(1,1,1)}\Gamma(A)}
      {2\Gamma(\tau_{12})\Gamma(\tau_{23})\Gamma(\tau_{31})}
 \,\Theta(\bar z_{12}\bar z_{31})\,\delta(z_{12})\delta(z_{31})
 \nonumber\\
 &\qquad\times
 \frac{\bar z_{12}^{\Delta_3-2}\bar z_{23}^{\Delta_1}
       \bar z_{31}^{\Delta_2-2}}{U^{2A}}
 \left[X+\frac{Z\,u_{31}^2\bar z_{12}^2
                  +H\,u_{12}^2\bar z_{31}^2}{2U^2}\right],
 \label{eq:YM-general-Carrollian-limit}
\end{align}
where $A=(\sum_i\Delta_i-3)/2$ and all inverse powers of $U$ carry
the prescription $U+i\eta\,\operatorname{sgn}(\bar z_{23})$ of
Eq.~\eqref{eq:master-integral}. 
The coefficients are
\begin{align}
 X&=\frac12\left[A-
       \frac{(\tau_{12}-1)(\tau_{31}-1)}{\tau_{23}}\right],
 \quad
 Z&=A\left[-1+\frac{\tau_{12}-1}{\tau_{23}}
             +\frac{\tau_{12}+\tau_{23}-2}{\tau_{31}}\right],
 \quad H=Z\big|_{\tau_{12}\leftrightarrow\tau_{31}} .
 \label{eq:YM-general-coefficients}
\end{align}

For the conserved currents, $A=\tau_{12}=\tau_{23}=\tau_{31}=\tfrac32$.
Here $X=2/3$ and $Z=H=0$, so the terms proportional to $u_{31}^2$
and $u_{12}^2$ drop out. The electric correlator therefore reduces to
\begin{align}
 &\left\langle
 \widehat{\mathcal{J}}^2_{\bar z}(x_1)
 \widehat{\mathcal{J}}^2_z(x_2)
 \widehat{\mathcal{J}}^2_z(x_3)
 \right\rangle_{K,\mathrm{el}}
  =
 4\pi\,\kappa_{\mathrm{YM}}\mathcal N_{2,2,2}^{(1,1,1)}
 \frac{\bar z_{23}^{\,2}}
      {\bigl(U+i\eta\,\operatorname{sgn}(\bar z_{23})\bigr)^3}
 \,\Theta(\bar z_{12}\bar z_{31})\,\delta(z_{12})\delta(z_{31}).
 \label{eq:YM-Delta2-Carrollian-limit}
\end{align}
The parity-conjugate $(+1,-1,-1)$ component follows by exchanging
$z$ and $\bar z$. Both equal Carrollian spin components vanish in the
leading electric limit at $\Delta_i=2$ (see explicit computation in Appendix~\eqref{app:ym-all-plus-direct}). These are the three-gluon
Yang--Mills helicity selection rules. At generic weights the all-$z$
component scales as $c^{-2}$ after the same rescaling, so the finite
mixed component in Eq.~\eqref{eq:YM-general-Carrollian-limit} does
not extend to the full correlator. Time descendants of the conserved
currents are obtained by differentiating
Eq.~\eqref{eq:YM-Delta2-Carrollian-limit} with respect to the $u_i$.

\subsubsection{Higher-derivative Yang--Mills interaction}
\label{sec:Higher-derivative Yang--Mills interaction}

We add the parity-even interaction
\begin{equation}\label{eq:F3-action}
 S_{F^3}=\kappa_{F^3} f^{abc}\int d^4x\,\sqrt{-g}\,
 F^a{}_\mu{}^\nu F^b{}_\nu{}^\rho F^c{}_\rho{}^\mu .
\end{equation}
In four bulk dimensions $[F_{\mu\nu}]=2$ and $[\kappa_{F^3}]=-2$,
so we rescale $\kappa_{F^3}\mapsto c^2\kappa_{F^3}$.
For three conserved currents ($\Delta_i=2$), the $F^3$ vertex gives
the tensor structure obtained in Eq.~(A.10) of~\cite{Caron-Huot:2021kjy}
and Eq.~(3.38) of~\cite{Baumann:2024ttn}.
Suppressing $f^{abc}$ and using the normalization
\eqref{eq:YM-normalisation}, we write its continuation to general
dimensions as
\begin{equation}\label{eq:3pt-F3}
 \left\langle\prod_{i=1}^3
 \mathcal{J}^{\Delta_i}(x_i,\varepsilon_i)\right\rangle
 =3
 c^2\kappa_{F^3}\mathcal N_{\Delta_1,\Delta_2,\Delta_3}^{(1,1,1)}
 \frac{5V_1V_2V_3+V_1H_{23}+V_2H_{31}+V_3H_{12}}
 {(x_{12}^2)^{\tau_{12}}(x_{23}^2)^{\tau_{23}}(x_{31}^2)^{\tau_{31}}}.
\end{equation}

Choosing all three polarizations along $z$ selects the $(+1,+1,+1)$
component. Since $(x_{ij})_z=\bar z_{ij}$, its numerator contains
only barred differences and ratios of $x_{ij}^2$. Each term therefore
shifts the individual powers in the scalar kernel
\eqref{eq:master-integral} while preserving their sum. The terms
combine into a single function of the times,
\begin{align}
 \left\langle\prod_{i=1}^3
 \widehat{\mathcal{J}}^{\Delta_i}_z(x_i)\right\rangle_{K,\mathrm{el}}
 &=
 \frac{3\pi^2\kappa_{F^3}\mathcal N_{\Delta_1,\Delta_2,\Delta_3}^{(1,1,1)}
       \Gamma\!\left(\tfrac12(\sum_i\Delta_i-1)\right)X_{F^3}}
      {\Gamma(\tau_{12})\Gamma(\tau_{23})\Gamma(\tau_{31})}
 \frac{\bar z_{12}^{\Delta_3}\bar z_{23}^{\Delta_1}
       \bar z_{31}^{\Delta_2}}
      {\bigl(U+i\eta\,\operatorname{sgn}(\bar z_{23})\bigr)^{\sum_i\Delta_i-1}}
 \nonumber\\
 &\qquad\times
 \Theta(\bar z_{12}\bar z_{31})\,\delta(z_{12})\delta(z_{31}),
 \label{eq:F3-general-Carrollian-limit}
\end{align}
where $U=u_1\bar z_{23}+u_2\bar z_{31}+u_3\bar z_{12}$ and
\begin{equation}\label{eq:F3-general-coefficient}
 X_{F^3}=-10-3\left(
 \frac{\Delta_1-1}{\tau_{23}}+
 \frac{\Delta_2-1}{\tau_{31}}+
 \frac{\Delta_3-1}{\tau_{12}}\right).
\end{equation}
The projection is explicitly worked out in Appendix~\ref{app:F3-tensor-structure}. At $\Delta_i=2$, we have $\tau_{ij}=3/2$ and $X_{F^3}=-16$. Hence
\begin{equation}\label{eq:Fzzz}
 \left\langle\prod_{i=1}^3
 \widehat{\mathcal{J}}^2_z(x_i)\right\rangle_{K,\mathrm{el}}
 =
 -288\pi\,\kappa_{F^3}\mathcal N_{2,2,2}^{(1,1,1)}
 \frac{(\bar z_{12}\bar z_{23}\bar z_{31})^2}
      {\bigl(U+i\eta\,\operatorname{sgn}(\bar z_{23})\bigr)^5}
 \,\Theta(\bar z_{12}\bar z_{31})\,\delta(z_{12})\delta(z_{31}).
\end{equation}
To see why only the all-plus component survives on this branch, set
$z_{ij}=c^2w_{ij}$ in the transverse integral at fixed $u_i,\bar z_i$.
Then $x_{ij}^2=c^2(2w_{ij}\bar z_{ij}-u_{ij}^2)$ and the two
integrations supply $c^4$. With three $z$ indices the numerator is of
order $c^0$. The factor $c^2$ from the coupling and the electric
rescaling $c^{\sum_i\Delta_i-3}$ then give a finite limit. Each
replacement of $z$ by $\bar z$ in the polarization supplies another
factor of $c^2$, so both mixed-Carrollian spin projections vanish in the
leading electric limit, also at generic weights (see Appendix ~\ref{app:f3-mixed-direct}).
Exchanging $z$ and $\bar z$ gives the all-minus correlator on the
parity-conjugate branch.

\subsubsection{Decoupling of the $u$-component in the electric limit}
\label{sec:u-decoupling}

Let us now consider three-point functions with a temporal current insertion. In the integral \eqref{eq:3pt-transverse-integral}, setting $z_{ij}=c^2w_{ij}$ at fixed $u_i$ and $\bar z_i$, we have
$(x_{ij})_z=\bar z_{ij}=O(1)$, whereas
$(x_{ij})_{\bar z}=z_{ij}$ and $(x_{ij})_u=-c^2u_{ij}$ are both
of order $c^2$.

For the current--scalar--scalar vertex, the temporal projection gives
\begin{equation}
 \left.V_{1,23}\right|_{\varepsilon_1=\partial_u}
 =c^2\,\frac{u_{12}x_{31}^2+u_{31}x_{12}^2}{x_{23}^2}.
 \label{eq:Fuoo-tuple}
\end{equation}
The ratios of intervals are of order one. Hence
$\langle\mathcal J_u\mathcal O\mathcal O\rangle$ is suppressed
by $c^2$ relative to $\langle\mathcal J_z\mathcal O\mathcal O\rangle$,
the transverse component that survives on this branch. On the conjugate
branch, the surviving component is instead
$\langle\mathcal J_{\bar z}\mathcal O\mathcal O\rangle$.

For the Yang--Mills vertex, the $(z,\bar z,u)$ numerator is of order
$c^4$, whereas the $(\bar z,z,z)$ numerator is of order $c^2$.
Together with the scalar--photon result, this gives
\begin{equation}
 c^{\sum_i\Delta_i-3}F_{uoo}=O(c^2),
 \qquad
 c^{\sum_i\Delta_i-3}F_{z\bar z u}=O(c^2).
 \label{eq:Fzzu}
\end{equation}
Neither component contributes to the leading electric correlator.

The Yang--Mills component $(z,z,u)$ requires a separate check. Its
numerator is of order $c^2$, so the electric rescaling allows a finite
contribution. At equal dimensions $\Delta_i=\Delta$, the scalar kernel
gives
\begin{align}
 F_{zzu}
 ={}&-3c^2\kappa_{\mathrm{YM}}\,
 \mathcal N_{\Delta,\Delta,\Delta}^{(1,1,1)}
 K_c(\tau_{12},\tau_{23},\tau_{31})\,
 \frac{\Delta-2}{\Delta+1}\,
 \bar z_{12}\bigl(\bar z_{23}u_{31}+\bar z_{31}u_{23}\bigr).
\end{align}
The factor $\Delta-2$ shows that the integrated $V_1V_2V_3$ and
$\sum_{\mathrm{cyc}}V_iH_{jk}$ terms cancel at the conserved-current
point. Up to permutations, every other Yang--Mills component containing
a $u$ index is already suppressed by at least $c^2$ after the electric
rescaling.

For the $F^3$ vertex, the extra factor of $c^2$ in the coupling makes
the all-$z$ component finite after the electric rescaling. Replacing
any $z$ index by a $u$ index costs a further factor of $c^2$ in the
tensor numerator. Hence every $F^3$ component with a temporal insertion
is suppressed by at least $c^2$, already at general weights for which
the scalar kernel is nonsingular.

Thus, as in the two-point function, the temporal current decouples from
the leading electric three-point functions of the currents
considered here.

\section{Spinning Carrollian amplitudes}
\label{sec:Spinning Carrollian amplitudes}

In Sections~\ref{secc:Conformal Carrollian primary multiplets}
and~\ref{sec:spinning-correlators}, we studied spinning Carrollian
primaries and their correlators from a three-dimensional field-theory
perspective. In Section~\ref{sec:Three-point functions}, we specialised
to three-point structures relevant for holography. We now turn to their
bulk interpretation. Following~\cite{Donnay:2022wvx,Mason:2023mti,Ruzziconi:2026bix},
we review how scattering amplitudes for massless spinning particles in
four-dimensional flat space can be written as electric Carrollian
correlators at null infinity~$\mathscr I$, with each external helicity
selecting a transverse component of the corresponding boundary field.

We then describe how to compute these correlators using position-space
Feynman diagrams built from flat-space bulk-to-bulk and bulk-to-boundary
propagators. These diagrams are the flat-space analogues of Witten diagrams in
AdS/CFT~\cite{Alday:2024yyj}. We also explain how the
Kirchhoff--d'Adh\'emar formula reconstructs a free massless field of
spin~$s$ in the bulk from its radiative data at~$\mathscr I$ through
the boundary-to-bulk kernel~\cite{Penrose:1980yx,Penrose:1985bww,Donnay:2022wvx,Mason:2023mti}.
Together, these ingredients provide flat-space analogues of the HKLL bulk
reconstruction formula~\cite{Hamilton:2006az,Kabat:2012hp} for
perturbative massless scattering.
In the next section, we investigate how this dictionary emerges from
the flat-space limit of AdS/CFT.

\subsection{Carrollian amplitudes}
\label{sec:carrollian-def}

\subsubsection{Definition}

We use the planar Bondi parametrisation $(u,r,z,\bar z)$ of Minkowski space,
\begin{equation}\label{eq:planar-bondi-param}
 X^\mu=u\,\partial_z\partial_{\bar z}q^\mu+r\,q^\mu,
 \qquad
 q^\mu(z,\bar z)=\frac{1}{\sqrt{2}}
 \bigl(1+z\bar z,\,z+\bar z,\,-i(z-\bar z),\,1-z\bar z\bigr),
\end{equation}
where $X^\mu$ are Cartesian coordinates. In Lorentzian signature $u,r\in\mathbb R$
and $\bar z=z^*$. The line element is
\begin{equation*}
 ds^2=-2\,du\,dr+2r^2\,dz\,d\bar z .
\end{equation*}
Future and past null infinity, $\mathscr I^+$ and $\mathscr I^-$, are
reached at $r\to+\infty$ and $r\to-\infty$, respectively, with
$x^a=(u,z,\bar z)$ fixed. Conformal compactification induces a
conformal Carrollian geometry on $\mathscr I$
\cite{1977asst.conf....1G,Ashtekar:2014zsa}. In the planar frame,
its degenerate metric is $2\,dz\,d\bar z$, as in
Eq.~\eqref{degenerate metric}, and its null generator is $\partial_u$.
In Klein signature $(-,+,-,+)$, $z$ and $\bar z$ are real and independent, and the third entry
of $q^\mu$ in \eqref{eq:planar-bondi-param} becomes $(z-\bar z)/\sqrt{2}$.

In the all-outgoing convention, the momentum of a massless particle is
\begin{equation}\label{eq:momentum-param}
 p^\mu=\epsilon\,\omega\,q^\mu(z,\bar z),\qquad \omega>0,
 \qquad \epsilon=\pm1 .
\end{equation}
Here $\omega$ is the light-cone energy, and in Lorentzian signature
$\epsilon=+1$ denotes an outgoing particle and $\epsilon=-1$ an
incoming particle. Given an $n$-point momentum-space amplitude
$\mathcal A_n$ with physical helicities $J_i$, its half-Fourier
transform in the energies defines the Carrollian amplitude
\cite{Donnay:2022wvx,Mason:2023mti,Ruzziconi:2026bix},
\begin{equation}\label{eq:carrollian-amplitude-def}
 \mathcal C_n\bigl(\{u_i,z_i,\bar z_i\}^{\epsilon_i}_{J_i}\bigr)
 =
 \left[\prod_{i=1}^n\int_0^\infty\frac{d\omega_i}{2\pi}\,
 e^{-i\epsilon_i\omega_i u_i}\right]
 \mathcal A_n\bigl(\{\omega_i,z_i,\bar z_i\}^{\epsilon_i}_{J_i}\bigr).
\end{equation}
Under global conformal Carrollian transformations at $\mathscr I$, induced by bulk Poincaré transformations, this amplitude in position space at $\mathscr I$
transforms as a correlator of primary singlets with boundary Carrollian spin
$h_i=\epsilon_i J_i$. We thus write
\begin{equation}\label{holographic carrollian amplitudes}
 \mathcal C_n\bigl(\{u_i,z_i,\bar z_i\}^{\epsilon_i}_{J_i}\bigr)
 =
 \left\langle\Phi^{\epsilon_1}_{J_1}(x_1)\cdots
              \Phi^{\epsilon_n}_{J_n}(x_n)\right\rangle .
\end{equation}
%{\color{blue}The brackets are understood with the in/out frequency projections
%discussed below \eqref{eq:Kirchhoff-Maxwell-boundary-potential}.}\\
The operator $\Phi^\epsilon_J$ is inserted at $\mathscr I^\epsilon$
and has weights
\begin{equation*}
 (k,\bar k)=\left(\frac{1+\epsilon J}{2},
                  \frac{1-\epsilon J}{2}\right).
\end{equation*}
Its dimension is therefore $\Delta=k+\bar k=1$ and its signed
boundary spin is $h=k-\bar k=\epsilon J$. Here singlet
means that the transformation law closes on this single component.

Two features of this identification call for an explanation when
compared with the standard AdS$_4$/CFT$_3$ dictionary for a massless
bosonic field of integer spin $s=|J|\geq1$.
\begin{itemize}
 \item The AdS boundary operator is a symmetric traceless primary
 multiplet $\mathcal T^\Delta_{a_1\ldots a_s}$. In the flat-space amplitude, each external particle is represented by a single helicity component, corresponding to a conformal Carrollian primary singlet.
 \item The AdS boundary operator obeys
 $\partial^{a_1}\mathcal T^\Delta_{a_1\ldots a_s}=0$, which fixes
 $\Delta=1+s$. The radiative operators $\Phi^\epsilon_J$ at null
 infinity all have $\Delta=1$.
\end{itemize}

The apparent mismatch in conformal dimensions discussed above is resolved by taking time derivatives. Each $\partial_u$
raises both Carrollian weights $(k, \bar k)$ by $1/2$ and preserves the primary singlet
transformation law. For positive integer $\Delta$, we define \cite{Donnay:2022wvx,Mason:2023mti,Ruzziconi:2026bix}
\begin{equation*}
 \Phi^\epsilon_{\Delta,J}(x):=\partial_u^{\Delta-1}\Phi^\epsilon_J(x),
 \qquad
 (k,\bar k)=\left(\frac{\Delta+\epsilon J}{2},
                  \frac{\Delta-\epsilon J}{2}\right).
\end{equation*}
Since the $c\to 0$ Carrollian contraction preserves the dilatation generator,
the contracted current retains its dimension $1+s$. This selects the
$s$th time derivative of $\Phi^\epsilon_J$.

To identify which component of the spin-$s$ conformal Carrollian
primary multiplet encodes a particle of helicity $J$ at
$\mathscr I^\epsilon$, recall that $\Phi_J^\epsilon$ is the
radiative boundary value of the bulk field. With the normalisation
of~\cite{Ruzziconi:2026bix},
\begin{align}
 &\Phi^\epsilon_{\epsilon s}(x)\,(dz)^{\otimes s}
 +\Phi^\epsilon_{-\epsilon s}(x)\,(d\bar z)^{\otimes s}
 =
 \lim_{R\to\epsilon\infty}R^{1-s}
 \left.
 \left(\phi^{(s)}_{\mu_1\ldots\mu_s}(X)\,
 dX^{\mu_1}\otimes\cdots\otimes dX^{\mu_s}\right)
 \right|_{r=R}.
 \label{eq:radiative-helicity-data}
\end{align}
The bulk tensor is first pulled back to $r=R$. The $z^s$ component
has boundary spin $+s$ and the $\bar z^s$ component has boundary
spin $-s$. Thus a particle of physical helicity $J=+s$ selects
$z^s$ at $\mathscr I^+$ and $\bar z^s$ at $\mathscr I^-$.

We propose that, in Carrollian amplitudes, the
$s$th time derivatives of these radiative fields correspond to the
two components of the lower multiplet with maximal absolute boundary
Carrollian spin, $h=\pm s$. In the notation
of Section~\ref{sec:Spins}, the
identification at $\mathscr I^\epsilon$ is, up to operator normalisation,
\begin{align}
 \widehat{\mathcal T}^{1+s}_{s,0,0}(x)
 &\ \longleftrightarrow\
 \partial_u^s\Phi^\epsilon_{\epsilon s}(x),
 \qquad
 \widehat{\mathcal T}^{1+s}_{0,0,s}(x)
 \ \longleftrightarrow\
 \partial_u^s\Phi^\epsilon_{-\epsilon s}(x).
 \label{eq:radiative-lower-multiplet}
\end{align}
In the lower multiplet, a Carrollian boost mixes
$\widehat{\mathcal T}_{s,0,0}^{1+s}$ with
$\widehat{\mathcal T}_{s-1,1,0}^{1+s}$, and
$\widehat{\mathcal T}_{0,0,s}^{1+s}$ with
$\widehat{\mathcal T}_{0,1,s-1}^{1+s}$; see Eq.~\eqref{eq:spin-s}. The latter component in
each pair carries a $u$ index. When these temporal insertions decouple,
each transverse component transforms as a singlet inside the correlator.
The spin-$s$ two-point functions and the conserved spin-one three-point
examples above exhibit this decoupling. Our proposal extends this
interpretation to each radiative external leg.

With the same derivative normalisation, the amplitude for insertions
of dimensions $\Delta_i$ is
\begin{align}
 \mathcal C_n^{\Delta_1,\ldots,\Delta_n}
 \bigl(\{u_i,z_i,\bar z_i\}^{\epsilon_i}_{J_i}\bigr)
 &=
 \left\langle\Phi^{\epsilon_1}_{\Delta_1,J_1}(x_1)\cdots
              \Phi^{\epsilon_n}_{\Delta_n,J_n}(x_n)\right\rangle
 \nonumber\\
 &=
 \left(\prod_{i=1}^n\partial_{u_i}^{\Delta_i-1}\right)
 \mathcal C_n\bigl(\{u_i,z_i,\bar z_i\}^{\epsilon_i}_{J_i}\bigr)
 \nonumber\\
 &=
 \left[\prod_{i=1}^n\int_0^\infty\frac{d\omega_i}{2\pi}\,
 (-i\epsilon_i\omega_i)^{\Delta_i-1}
 e^{-i\epsilon_i\omega_i u_i}\right]
 \mathcal A_n\bigl(\{\omega_i,z_i,\bar z_i\}^{\epsilon_i}_{J_i}\bigr).
 \label{eq:carrollian-descendant-def}
\end{align}
For a leg associated with a conserved spin-$s_i$ current, we set
$\Delta_i=1+s_i$. Equation~\eqref{eq:carrollian-descendant-def} is
the modified Mellin transform~\cite{Banerjee:2018gce,Banerjee:2019prz}
with the phase $\prod_i(-i\epsilon_i)^{\Delta_i-1}$ inherited from
the time derivatives.

\subsubsection{Examples}

We collect the two- and three-point tree-level Carrollian amplitudes
for spinning particles, following~\cite{Mason:2023mti,Ruzziconi:2026bix}
and using the derivative normalisation of
Eq.~\eqref{eq:carrollian-descendant-def}.

Take particle~1 to be incoming and particle~2 to be outgoing. The two-point amplitude for a particle
of spin $s$ is
\begin{equation}\label{eq:carr-2pt-master}
 \mathcal C_2^{\Delta_1,\Delta_2}
 =
 \frac{K_{(s)}^2}{4\pi}\,
 \delta_{J_1,J_2}\,\delta^{(2)}(z_{12})\,
 \frac{(-1)^{\Delta_1-1}\Gamma(\Delta_1+\Delta_2-2)}
      {(u_{12}+i\eta)^{\Delta_1+\Delta_2-2}},
 \qquad \Delta_1+\Delta_2>2 .
\end{equation}
Here $K_{(s)}$ fixes the external-state normalisation.
The Kronecker delta pairs equal physical helicities $J_1=J_2$.
Since $\epsilon_1=-1$ and $\epsilon_2=+1$, their boundary spins
$h_i=\epsilon_iJ_i$ are opposite, as required by the electric
two-point function of the lower multiplet \eqref{eq:Non-van-2pt}. At $\Delta_1=\Delta_2=1+s$
the time dependence is $(u_{12}+i\eta)^{-2s}$ for $s\geq1$.

For $\Delta_1=\Delta_2=1$, the remaining energy integral is
logarithmically divergent at $\omega=0$~\cite{Donnay:2022wvx,Mason:2023mti,Fredenhagen:2026pia}. With an infrared cutoff
$\lambda$ and $\eta>0$, it reads
\begin{equation*}
 \int_\lambda^\infty\frac{d\omega}{\omega}\,
 e^{i\omega u_{12}-\eta\omega}
 =-\log\!\bigl[\lambda(\eta-i u_{12})\bigr]-\gamma_{\rm E}+o(1),
 \qquad \lambda\to0^+ .
\end{equation*}
The divergent part is independent of $u_{12}$, while the finite
time dependence is logarithmic. This occurs for the undifferentiated
radiative field of any spin. With the choice $\Delta=1+s$, it is the
massless scalar case.

As recalled in Section~\ref{sec:Three-point functions}, momentum
conservation forces three real, nonzero massless momenta to be
collinear in Lorentzian signature. In Klein signature $(2,2)$, null
infinity is connected and has topology $\mathbb R\times\mathcal{LT}^2$,
where $\mathcal{LT}^2=(S^1\times S^1)/\mathbb Z_2$ is the celestial
torus~\cite{Atanasov:2021oyu,Crawley:2021auj}. The coordinates $z_i$
and $\bar z_i$ are real and independent, and $\epsilon_i=\pm1$
labels the two planar patches. For the spinning vertices considered here, we have $h_i=\epsilon_iJ_i$ with $\sum_i h_i>0$. Setting
$U=\bar z_{23}u_1+\bar z_{31}u_2+\bar z_{12}u_3$ and
$\nu=\sum_i(\Delta_i+h_i)-4$, the spinning Carrollian three-point function reads as
\begin{align}
 \left.\mathcal C_3^{\Delta_1,\Delta_2,\Delta_3}
 \right|_{\overline{\mathrm{MHV}}}
 &=
 \frac{\kappa_{h_1h_2h_3}}{(2\pi)^3}\,
 (-1)^{\sum_i(\Delta_i-1)}(-i)^{\sum_i h_i-1}
 \left(\prod_{i=1}^3\epsilon_i^{h_i+1}\right)
 \delta(z_{12})\delta(z_{31})
 \nonumber\\
 &\quad\times
 \Theta\!\left(\epsilon_1\epsilon_2\frac{\bar z_{31}}{\bar z_{23}}\right)
 \Theta\!\left(\epsilon_1\epsilon_3\frac{\bar z_{12}}{\bar z_{23}}\right)
 \nonumber\\
 &\quad\times
 \frac{\Gamma(\nu)\,
 \bar z_{12}^{h_1+h_2+\Delta_3-2}
 \bar z_{23}^{h_2+h_3+\Delta_1-2}
 \bar z_{31}^{h_3+h_1+\Delta_2-2}}
 {\bigl(U-i\eta\,\epsilon_1\operatorname{sgn}(\bar z_{23})\bigr)^\nu}.
 \label{eq:carr-3pt-master}
\end{align}
The remaining energy integral converges at \(\omega=0\) for \(\operatorname{Re}\nu>0\), which we assume here. For $(\epsilon_1,\epsilon_2,\epsilon_3)=(-,+,+)$, the two step
functions reduce to $\Theta(\bar z_{12}\bar z_{31})$ at distinct barred
coordinates, and the time prescription is
$U+i \eta\,\operatorname{sgn}(\bar z_{23})$. At $\Delta_i=2$, the
Yang--Mills helicities $(h_1,h_2,h_3)=(-1,+1,+1)$ give the numerator
$\bar z_{23}^2$ and the time power $\nu=3$. For the $F^3$ vertex,
$(h_1,h_2,h_3)=(+1,+1,+1)$ gives
$(\bar z_{12}\bar z_{23}\bar z_{31})^2$ and $\nu=5$. These reproduce
the support, helicity dependence and time dependence of the electric
lower-multiplet correlators in Eqs.~\eqref{eq:YM-Delta2-Carrollian-limit}
and~\eqref{eq:Fzzz}. We next express these amplitudes as bulk
position-space Feynman diagrams and compare them with the flat-space
limit of spinning Witten diagrams in
Section~\ref{sec:Flat-space limit in the bulk}.

\subsection{Flat-space propagators}
\label{sec:flat-propagators}

We focus on a canonically normalised massless spin-one field. Its
bulk-to-bulk and bulk-to-boundary propagators provide the internal and
external lines, respectively, of the position-space diagrams in
Section~\ref{sec:feynman-rules}.

\subsubsection{Bulk-to-bulk propagator}

We write the flat-space field equations in Cartesian coordinates $X^\mu$,
with indices raised and lowered by the Minkowski metric $\eta_{\mu\nu}$.
Bondi coordinates will be used to parametrise the bulk points and to
pull back the propagator when taking a boundary limit.

We fix the gauge by adding to the Maxwell action the term
\begin{equation*}
 S_{\mathrm{gf}}
 =-\frac{1}{2\lambda}\int d^4X\,(\partial_\mu A^\mu)^2 .
\end{equation*}
Under a gauge transformation $A_\mu\to A_\mu+\partial_\mu\alpha$,
the divergence changes by $\hat\square\alpha$, where
$\hat\square=\eta^{\mu\nu}\partial_\mu\partial_\nu$.
The parameter $\lambda$ controls the weight assigned to the divergence
in the path integral. In Feynman gauge ($\lambda=1$), the kinetic
operator reduces to the wave operator acting on each Cartesian
component. In Landau gauge, taking $\lambda\to0$ after inverting the
kinetic operator imposes the Lorenz condition $\partial_\mu A^\mu=0$.

We denote by $G^{\rm flat}_{\mu\nu'}(X_1,X_2)$ the Green function with
Feynman boundary conditions and use the convention
$G^{\rm flat}_{\mu\nu'}=i\langle0|{\rm T}A_\mu(X_1)A_{\nu'}(X_2)|0\rangle$.
Unprimed and primed indices refer to $X_1$ and $X_2$, respectively.
In Cartesian coordinates the Green function satisfies
\begin{equation}
\left[ \eta^{\mu\rho}\hat\square
 -\left(1-\frac{1}{\lambda}\right)\partial^\mu\partial^\rho \right]_{X_1} 
 G^{\rm flat}_{\rho\nu'}(X_1,X_2)
 =-\delta^\mu{}_{\nu'}\,\delta^{(4)}(X_1-X_2) .
 \label{eq:bulk-bulk-eom}
\end{equation}
The Faddeev--Popov operator is $\hat\square$. Its inverse with Feynman
boundary conditions defines the ghost Green function,
\begin{equation}
 \hat\square_{X_1}G^{\rm flat}_{\rm ghost}(X_1,X_2)
 =\delta^{(4)}(X_1-X_2).
 \label{eq:ghost-eom}
\end{equation}
With these conventions, the BRST Ward identity reads
\begin{equation}
 \partial^\mu_{X_1}G^{\rm flat}_{\mu\nu'}(X_1,X_2)
 =\lambda\,\partial_{\nu',X_2}G^{\rm flat}_{\rm ghost}(X_1,X_2).
 \label{eq:gauge-condition}
\end{equation}

The propagators can be written in terms of the spacetime squared interval, whose
expression in planar Bondi coordinates is
\begin{equation}
 \xi^{\rm flat}_{12}\equiv(X_1-X_2)^2
 =-2r_{12}u_{12}+2r_1r_2z_{12}\bar z_{12}.
 \label{eq:chordal-flat}
\end{equation}
The Euclidean photon propagator in a general covariant gauge is given
in Eq.~(4.3) of~\cite{Moga:2025gdy}. With our Lorentzian Feynman
prescription and Green-function normalisation, the propagators read
\begin{align}
 G^{\rm flat}_{\mu\nu'}(X_1,X_2)
 &=-\frac{i}{16\pi^2}
 \left[
 (1+\lambda)
 \frac{\partial_\mu\partial_{\nu'}\xi^{\rm flat}_{12}}
      {\xi^{\rm flat}_{12}+i\eta}
 +(1-\lambda)
 \frac{\partial_\mu\xi^{\rm flat}_{12}\,
       \partial_{\nu'}\xi^{\rm flat}_{12}}
      {(\xi^{\rm flat}_{12}+i\eta)^2}
 \right],
 \label{eq:flat-propagator}\\
 G^{\rm flat}_{\rm ghost}(X_1,X_2)
 &=-\frac{i}{4\pi^2}\frac{1}{\xi^{\rm flat}_{12}+i\eta},
 \qquad \eta\to0^+ .
 \label{eq:flat-ghost}
\end{align}
Equation~\eqref{eq:flat-propagator} can also be evaluated directly in
Bondi coordinates. The interval is a scalar at each point, and the
two derivatives in $\partial_\mu\partial_{\nu'}\xi^{\rm flat}_{12}$
act at different points. Its components therefore transform with one
Jacobian at each endpoint. This is precisely the form obtained below
by taking the flat-space limit of the AdS propagator in Bondi coordinates.

Taking $\lambda\to0$ in Eq.~\eqref{eq:gauge-condition} gives
Landau-gauge transversality, written here in Cartesian components,
\begin{equation}
 \left.\partial^\mu_{X_1}G^{\rm flat}_{\mu\nu'}(X_1,X_2)
 \right|_{\lambda=0}=0 .
 \label{eq:Landau-transversality}
\end{equation}
The gauge dependence of the propagator is explicit:
\begin{equation*}
 \frac{\partial G^{\rm flat}_{\mu\nu'}}{\partial\lambda}
 =-\frac{i}{16\pi^2}\,
 \partial_\mu\left(
 \frac{\partial_{\nu'}\xi^{\rm flat}_{12}}
      {\xi^{\rm flat}_{12}+i\eta}
 \right).
\end{equation*}
This is a pure gradient in either argument. It can survive a boundary
limit of the gauge potential, but drops out of the field strength and
of physical on-shell helicity amplitudes.

\subsubsection{Bulk-to-boundary propagator}
\label{sec:Bulk-to-boundary propagator}

We obtain the spin-one bulk-to-boundary propagator by pulling back
the first index of the bulk propagator to a hypersurface of constant $r_1$
and then sending $r_1\to\epsilon\infty$ at fixed $x_1=(u_1,z_1,\bar z_1)$,
\begin{equation} \label{def Bb prop}
    K^{\rm flat}_{a\nu,\epsilon}(x_1;X_2)
    \equiv \lim_{r_1\to\epsilon\infty}
    e^\mu_a(r_1,x_1)\,G^{\rm flat}_{\mu\nu}(X_1,X_2),
    \qquad
    e^\mu_a=\left.\frac{\partial X_1^\mu}{\partial x_1^a}\right|_{r_1}.
\end{equation}
Here $\epsilon=+1$ denotes an outgoing insertion at $\mathscr I^+$
and $\epsilon=-1$ an incoming insertion at $\mathscr I^-$. In planar
Bondi coordinates $e^\mu_a=r_1\partial_a q_1^\mu$ for $a=z,\bar z$,
whereas $e^\mu_u=\partial_z\partial_{\bar z}q_1^\mu$. This follows the same procedure as in the scalar case presented in \cite{Alday:2024yyj}. 

Since
\begin{equation}
    q_1\cdot X_2=-u_2-r_2 z_{12}\bar z_{12},
    \label{eq:null-bulk-contraction}
\end{equation}
the squared interval is
$\xi^{\rm flat}_{12}=2r_1(-u_1-q_1\cdot X_2)+O(1)$.
Factoring out $2r_1$ from $\xi^{\rm flat}_{12}+i\eta$ gives the boundary
prescription $-u_1-q_1\cdot X_2+i\epsilon\eta$.
Writing $x=x_1$ and $X=X_2$, we define
\begin{equation}
    \varepsilon_{\nu,a}(x)=\partial_a(q_x)_\nu ,
    \label{eq:boundary-polarization}
\end{equation}
where $\nu$ is a Cartesian index at the bulk point $X$. In Landau gauge, Eqs.~\eqref{eq:flat-propagator}
and~\eqref{def Bb prop} then give
\begin{equation}
    K^{\rm flat}_{a\nu,\epsilon}(x;X)
    =\frac{i}{16\pi^2}
     \left[
       \frac{\varepsilon_{\nu,a}(x)}{-u_x-q_x\cdot X+i\epsilon \eta}
       +\frac{(q_x)_\nu\,\partial_a(-u_x-q_x\cdot X)}
             {(-u_x-q_x\cdot X+i\epsilon\eta)^2}
     \right].
    \label{eq:bulk-boundary-derivation}
\end{equation}
Like the massless scalar propagator, the ghost propagator falls off
as $1/r_1$. However, since ghosts do not correspond to physical
asymptotic states, we need not introduce a ghost bulk-to-boundary
propagator to compute Carrollian amplitudes.

To isolate the radiative part in \eqref{eq:bulk-boundary-derivation}, use
$\partial_{X^\nu}(-u_x-q_x\cdot X)=-(q_x)_\nu$ to write
\begin{equation*}
    \frac{(q_x)_\nu\,\partial_a(-u_x-q_x\cdot X)}
         {(-u_x-q_x\cdot X+i\epsilon\eta)^2}
    =\frac{\varepsilon_{\nu,a}(x)}{-u_x-q_x\cdot X+i\epsilon\eta}
     +\partial_{X^\nu}\left(
        \frac{\partial_a(-u_x-q_x\cdot X)}{-u_x-q_x\cdot X+i\epsilon\eta}
      \right).
\end{equation*}
The two terms in Eq.~\eqref{eq:bulk-boundary-derivation} thus give
equal contributions to the radiative kernel. The remaining bulk
gradient drops out of the field strength and, by the Ward identity,
of physical on-shell amplitudes. Removing it gives
\begin{align}
    K^{\rm flat,phys}_{a\nu,+}(x;X)
    &=\frac{i}{8\pi^2}
      \frac{\varepsilon_{\nu,a}(x)}{-u_x-q_x\cdot X+i\eta},
    \qquad
    K^{\rm flat,phys}_{a\nu,-}(x;X)
    =\frac{i}{8\pi^2}
      \frac{\varepsilon_{\nu,a}(x)}{-u_x-q_x\cdot X-i\eta}.
    \label{eq:bulk-boundary-incoming}
\end{align}
The same representative follows directly from Feynman gauge
($\lambda=1$) in Eq.~\eqref{eq:flat-propagator}.
For $i=z,\bar z$, the polarisations are transverse since
$q_x\cdot\partial_i q_x=\tfrac12\partial_i(q_x^2)=0$. Their bulk
field strengths are proportional to
$(q_x)_\mu\varepsilon_{\nu,i}-(q_x)_\nu\varepsilon_{\mu,i}$.
For $a=u$, $\partial_u q_x=0$ and $\partial_u(-u_x-q_x\cdot X)=-1$.
The Landau-gauge
kernel is then entirely a bulk gradient,
\begin{equation*}
    K^{\rm flat}_{u\nu,\epsilon}
    =-\frac{i}{16\pi^2}\frac{(q_x)_\nu}{(-u_x-q_x\cdot X+i\epsilon\eta)^2},
    \qquad K^{\rm flat,phys}_{u\nu,\epsilon}=0 .
\end{equation*} The vanishing of the boundary $u$-component of the physical bulk-to-boundary propagator explains why external $u$-components decouple from the position-space diagrams. Finally, the two prescriptions have the common Fourier representation
\begin{equation}
    K^{\rm flat,phys}_{a\nu,\epsilon}(x;X)
    =\frac{\epsilon}{8\pi^2}
      \int_0^\infty d\omega\,\varepsilon_{\nu,a}(x)\,
      e^{-\eta\omega}
      e^{-i\epsilon\omega u_x}
      e^{-i\epsilon\omega q_x\cdot X}.
    \label{eq:bulk-boundary-fourier}
\end{equation}

We now extend the radiative kernel in Eq.~\eqref{eq:bulk-boundary-fourier}
to boundary dimension $\Delta$ by inserting $(-i\epsilon\omega)^{\Delta-1}$
in the Fourier integral,
\begin{align}
 K^{\rm flat,\Delta}_{a\nu,\epsilon}(x;X)
 &=\frac{\epsilon}{8\pi^2}\lim_{\eta\to0^+}
   \int_0^\infty d\omega\,
   \varepsilon_{\nu,a}(x)(-i\epsilon\omega)^{\Delta-1}
   e^{-\eta\omega}
   e^{-i\epsilon\omega u_x}e^{-i\epsilon\omega q_x\cdot X}
   \nonumber\\
 &=\frac{i\,\Gamma(\Delta)}{8\pi^2}
   \frac{\varepsilon_{\nu,a}(x)}
        {(-u_x-q_x\cdot X+i\epsilon\eta)^\Delta}.
 \label{eq:bulk-boundary-descendant}
\end{align}
We use the principal branch, so for $\omega>0$ we have $
 (-i\epsilon\omega)^{\Delta-1}
 =e^{-i\epsilon\pi(\Delta-1)/2}\,\omega^{\Delta-1}$. At fixed $\eta>0$ the integral converges for $\operatorname{Re}\Delta>0$. At $\Delta=1$ we recover $K^{\rm flat,phys}_{a\nu,\epsilon}$.
For positive integer $\Delta$, the spectral factor acts on the plane
wave as $\partial_{u_x}^{\Delta-1}$, so
\begin{equation*}
 K^{\rm flat,\Delta}_{a\nu,\epsilon}(x;X)
 =\partial_{u_x}^{\Delta-1}K^{\rm flat,phys}_{a\nu,\epsilon}(x;X).
\end{equation*}
In particular, the dimension $\Delta=2$ of the spin-one
primary corresponds to one time derivative of the radiative field.
Denote by $A_a^{0,\epsilon}$ the leading component of the
gauge potential at $\mathscr I^\epsilon$. In Feynman gauge, where
the boundary limit gives the radiative representative directly, the
mixed correlators at these integer dimensions are
\begin{align}
 K^{\rm flat,\Delta}_{a\nu,+}(x;X)
 &=i\bigl\langle
   \partial_{u_x}^{\Delta-1}A_a^{0,+}(x)\,A_\nu(X)
   \bigr\rangle, \qquad
 K^{\rm flat,\Delta}_{a\nu,-}(x;X)
 =i\bigl\langle
   A_\nu(X)\,\partial_{u_x}^{\Delta-1}A_a^{0,-}(x)
   \bigr\rangle .
 \label{eq:propagator-correlator-descendant}
\end{align}
The ordering follows from taking the boundary point to future or past
null infinity in the time-ordered bulk propagator. Since $\varepsilon_{\nu,u}=\partial_u(q_x)_\nu=0$, the boundary
$u$-component vanishes for every $\Delta$. Thus any radiative diagram
with an external $u$-component vanishes.

\subsubsection{Boundary current}

We now specialise Eqs.~\eqref{eq:radiative-helicity-data}
and~\eqref{eq:radiative-lower-multiplet} to spin one. We use the
radiative boundary conditions under which the angular components of
the potential have a finite limit and $A_u=O(|r|^{-1})$.
For the finite-energy modes, the pullback to $\mathscr I^\epsilon$
gives~\cite{Donnay:2022wvx}
\begin{equation}
 A_a^{0,\epsilon}(x)
 \equiv \lim_{r\to\epsilon\infty}e^\mu_a(r,x)A_\mu(X)
 =
 \begin{cases}
   \Phi^\epsilon_{J = \epsilon}(x),  & a=z,\\[3pt]
   \Phi^\epsilon_{J = -\epsilon}(x), & a=\bar z,\\[3pt]
   0,                            & a=u .
 \end{cases}
 \label{eq:holographic-map}
\end{equation}
Since the boundary spin is $\epsilon J$, the $z$ and $\bar z$
components have weights $(1,0)$ and $(0,1)$, respectively, at both
future and past null infinity. In particular, $\partial_u^{\Delta-1}A_i^{0,\epsilon}$ for $i=z,\bar z$ is still a primary but with dimension $\Delta$, as inserted in \eqref{eq:propagator-correlator-descendant}. 

A conserved spin-one current in CFT$_3$ has dimension $\Delta=2$,
which is preserved by the Carrollian contraction. Its radiative
components therefore correspond to one time derivative of the
boundary potential. Up to the overall current normalisation,
Eq.~\eqref{eq:radiative-lower-multiplet} gives, at $\mathscr I^\epsilon$,
\begin{align}
 \widehat{\mathcal J}^{\Delta = 2}_{z}(x)
 &\longleftrightarrow
 \partial_u A_z^{0,\epsilon}(x)=F_{uz}^{0,\epsilon}(x), \qquad
 \widehat{\mathcal J}^{\Delta = 2}_{\bar z}(x)
 \longleftrightarrow
 \partial_u A_{\bar z}^{0,\epsilon}(x)=F_{u\bar z}^{0,\epsilon}(x).
 \label{eq:boundary-current-radiative}
\end{align}
Here $F_{ui}^{0,\epsilon}$ is the leading boundary value of the field strength. The equality follows from $A_u^{0,\epsilon}=0$.
The two current insertions have weights $(3/2,1/2)$ and $(1/2,3/2)$,
respectively. In the lower multiplet, their boost transformations involve
$\widehat{\mathcal J}^{\Delta=2}_u$. This component vanishes in
the radiative sector and therefore decouples from leading electric
correlators. As already noted below Eq.~\eqref{eq:J-weights},
the angular components then transform as conformal Carrollian
primary singlets, with boundary spin $h=+1$ for
$\widehat{\mathcal J}_z^{\Delta=2}$ and $h=-1$ for
$\widehat{\mathcal J}_{\bar z}^{\Delta=2}$.

The identification above concerns the leading radiative components
of the lower multiplet. We now relate its first subleading temporal
component to the Coulombic electric field. The radiative boundary conditions also give $A_r=O(r^{-2})$. Near
$\mathscr I^\epsilon$, the field strength therefore behaves as
\begin{equation}
 F_{ui}=F_{ui}^{0,\epsilon}+O(|r|^{-1}),\qquad
 F_{ru}=O(r^{-2}),\qquad
 F_{z\bar z}=F_{z\bar z}^{0,\epsilon}+O(|r|^{-1}),
 \qquad i=z,\bar z .
\end{equation}
With vanishing bulk matter current, the leading Maxwell constraint in
our Bondi coordinates reads
\begin{equation} \label{Maxwell constraint}
\partial_u\!\left(\lim_{r\to\epsilon\infty}r^2 F_{ru}\right)
 +\partial_z F_{u\bar z}^{0,\epsilon}
 +\partial_{\bar z}F_{uz}^{0,\epsilon}=0 .
\end{equation}
Thus the angular divergence of the two radiative current components
in~\eqref{eq:boundary-current-radiative} determines the time evolution
of the Coulombic electric field, leaving its value on one cut as
integration data. Comparing the order-$c^0$ conservation law
in~\eqref{2 conservations} with the Maxwell constraint
\eqref{Maxwell constraint}, and using the identification
\eqref{eq:boundary-current-radiative}, we find, at $\Delta=2$,
\begin{equation} \label{connection current AdS Fru}
 \widehat{\mathcal J}_u^{(2)}
 \longleftrightarrow
 -\!\lim_{r\to\epsilon\infty}r^2 F_{ru}.
\end{equation}
Hence, with the same overall current normalisation as
in~\eqref{eq:boundary-current-radiative}, the order-$c^2$ term
in the electric expansion~\eqref{subexpJu} of the lower-multiplet
component $\mathcal J_u$ corresponds to the Coulombic Maxwell datum
$-\lim_{r\to\epsilon\infty}r^2 F_{ru}$ (up to a $u$-independent
function of $(z,\bar z)$ fixed by matching on one cut).

\subsubsection{Kirchhoff--d'Adh\'emar bulk reconstruction}

The Kirchhoff--d'Adh\'emar formula reconstructs a free radiative massless
field in Minkowski space from its data at $\mathscr I$
\cite{Donnay:2022wvx,Ruzziconi:2026bix}. We now explicitly express its integral
kernel in terms of the bulk-to-boundary propagators constructed above, giving a flat-space bulk reconstruction formula.

The relative sign in Eq.~\eqref{eq:bulk-boundary-fourier} means that
subtracting the two kernels adds their Fourier exponentials. The
principal-value terms cancel, leaving
\begin{equation}
 \lim_{\eta\to0^+}\int_0^\infty d\omega\,e^{-\eta\omega}
 \left[e^{-i\omega(u+q\cdot X)}+e^{i\omega(u+q\cdot X)}\right]
 =2\pi\,\delta(u+q\cdot X).
 \label{eq:half-line-identities}
\end{equation}
The future light cone of $X$ cuts $\mathscr I^+$ and its past light cone
cuts $\mathscr I^-$. On either component the kernel is supported on the
corresponding cut.
In our planar Bondi coordinates, both cuts obey
\begin{equation}
 u=-q(z,\bar z)\cdot X .
 \label{eq:Kirchhoff-null-support}
\end{equation}
For positive integer $\Delta$, Eq.~\eqref{eq:bulk-boundary-descendant}
therefore gives
\begin{align}
 K^{\rm flat,\Delta}_{a\mu,+}(x;X)-K^{\rm flat,\Delta}_{a\mu,-}(x;X)
 &=\partial_u^{\Delta-1}
   \left[K^{\rm flat,phys}_{a\mu,+}(x;X)
        -K^{\rm flat,phys}_{a\mu,-}(x;X)\right]
 \label{eq:descendant-level}\\
 &=\frac{1}{4\pi}\,\varepsilon_{\mu,a}(z,\bar z)\,
   \partial_u^{\Delta-1}\delta(u+q\cdot X).
 \label{eq:kirchhoff-symplectic-kernel}
\end{align}
Smearing against the boundary potential transfers the derivatives to
the data,
\begin{equation}
 \int du\,A_a^{0,\epsilon}(u,z,\bar z)\,
       \partial_u^{\Delta-1}\delta(u+q\cdot X)
 =(-1)^{\Delta-1}
   \left.\partial_u^{\Delta-1}A_a^{0,\epsilon}(u,z,\bar z)
   \right|_{u=-q\cdot X}.
 \label{eq:kirchhoff-descendant-family}
\end{equation}

The radiative data entering Maxwell reconstruction have boundary
dimension $\Delta=2$. The
Kirchhoff--d'Adh\'emar formula reconstructs the bulk potential in the
transverse representative used above as~\cite{Donnay:2022wvx,Ruzziconi:2026bix}
\begin{align}
 A_\mu(X)
 &=-\frac{1}{\pi}\int d^2z\,\varepsilon_\mu^{\,a}(z,\bar z)
   \left.\partial_u A_a^{0,\epsilon}(u,z,\bar z)\right|_{u=-q\cdot X}
 \nonumber\\
 &=-\frac{1}{\pi}\int d^2z\,\varepsilon_\mu^{\,a}(z,\bar z)
   \left.F_{ua}^{0,\epsilon}(u,z,\bar z)\right|_{u=-q\cdot X}.
 \label{eq:Kirchhoff-Maxwell}
\end{align}
Here $\epsilon$ selects either $\mathscr I^+$ or $\mathscr I^-$.
The index $a$ is summed over $z,\bar z$ and raised with the angular
metric $2\,dz\,d\bar z$ (the $u$-component being zero). By Eq.~\eqref{eq:boundary-current-radiative},
this field strength is identified, up to the current normalisation,
with the spatial components of the boundary conformal Carrollian primary $\widehat{\mathcal J}^{\Delta = 2}_a$.

To express the cut integral in terms of the bulk-to-boundary propagators,
set $\Delta=1$ in Eq.~\eqref{eq:kirchhoff-symplectic-kernel}. The difference
$K^{\rm flat,1}_{a\mu,+}-K^{\rm flat,1}_{a\mu,-}$ gives
$\varepsilon_{\mu,a}\,\delta(u+q\cdot X)/(4\pi)$. Hence
\begin{align}
 A_\mu(X)
 &=-4\int_{\mathscr I^\epsilon}du\,d^2z\,
 \bigl[K^{\rm flat,1}_{a\mu,+}(x;X)-K^{\rm flat,1}_{a\mu,-}(x;X)\bigr]
 F^{0,\epsilon}_{u}{}^{a}(x)
 \nonumber\\
 &=4\int_{\mathscr I^\epsilon}du\,d^2z\,
 \bigl[K^{\rm flat,2}_{a\mu,+}(x;X)-K^{\rm flat,2}_{a\mu,-}(x;X)\bigr]
 A^{0,\epsilon\,a}(x).
 \label{eq:Kirchhoff-Maxwell-propagators}
\end{align}
The second line follows by integrating by parts in $u$, since
$\partial_u K^{\rm flat,1}_{a\mu,\pm}=K^{\rm flat,2}_{a\mu,\pm}$.

For a free Maxwell field, the incoming and outgoing radiation have the
same plane-wave coefficients~\cite{Ruzziconi:2026bix}. In our planar
Bondi coordinates this gives $A_{a}^{0,+}(x)=A_{a}^{0,-}(x)$ at
matched $(u,z,\bar z)$. We can therefore write
\begin{align}
 A_\mu(X)
 &=  - 4\int_{\mathscr I^+}du\,d^2z\,
 K^{\rm flat,1}_{a\mu,+}(x;X)\,F_u^{0,+\,a}(x)
+4\int_{\mathscr I^-}du\,d^2z\,
 K^{\rm flat,1}_{a\mu,-}(x;X)\,F_u^{0,-\,a}(x)      \nonumber   \\
&= 
 4\int_{\mathscr I^+}du\,d^2z\,
 K^{\rm flat,2}_{a\mu,+}(x;X)\,A^{0,+\,a}(x)
-4\int_{\mathscr I^-}du\,d^2z\,
 K^{\rm flat,2}_{a\mu,-}(x;X)\,A^{0,-\,a}(x).
 \label{eq:Kirchhoff-Maxwell-boundary-potential}
\end{align}

Equation~\eqref{eq:Kirchhoff-Maxwell-boundary-potential} shows which
parts of the potential play the role of sources. The kernel on
$\mathscr I^+$ contains $e^{-i\omega u}$, so the $u$ integral selects
the negative-frequency part of $A_a^{0,+}$. On $\mathscr I^-$ the
kernel contains $e^{+i\omega u}$ and selects the positive-frequency
part of $A_a^{0,-}$. These are precisely the data prescribed in the
scattering generating functional~\cite{Kraus:2025wgi}. Varying either
source inserts the complementary frequency component of
$F_{ua}^{0,\epsilon}$ on the same boundary, up to the current
normalisation. Its expectation value gives the one-point function of
the $\Delta=2$ radiative current $\widehat{\mathcal J}^{2}_a$.

Hence this works in complete analogy with the bulk reconstruction in AdS/CFT \cite{Gubser:1998bc,Witten:1998qj}, see also \cite{Kabat:2012hp}. Section~\ref{sec:Kirchhoff-AdS} will further compare Eq.~\eqref{eq:Kirchhoff-Maxwell}
with the flat limit of the AdS reconstruction formula.

\subsection{Feynman rules for spinning Carrollian amplitudes}
\label{sec:feynman-rules}

The flat-space bulk-to-boundary propagators derived in
Section~\ref{sec:flat-propagators} provide the external legs of the
position-space diagrams used to construct Carrollian
amplitudes, while the bulk-to-bulk propagator provides the internal lines~\cite{Ruzziconi:2026bix,Alday:2024yyj,Liu:2024nfc,Long:2026cpq,Long:2026xsf}. These diagrams are the flat-space analogues of
AdS Witten diagrams. As shown in Section~\ref{sec:flat-witten}, they are
obtained directly by taking the flat-space limit inside the corresponding
AdS bulk integrals.

We will first discuss the two-point function from the extrapolation of the bulk-to-boundary propagator. We will then discuss the interacting three-point functions. We treat the gauge--scalar--scalar,
Yang--Mills and higher-derivative \(F^3\) interactions in turn.

\subsubsection{Two-point Carrollian amplitude}

The spin-one two-point function follows by taking the second point of
the bulk-to-boundary propagator to null infinity. Take $x_1\in\mathscr I^-$
and send $X_2$ to $\mathscr I^+$. The weight-two kernel already inserts
one time derivative at $x_1$. Pulling its bulk index back along $z_2$
and taking one time derivative at $x_2$ gives
\begin{align}
 \big\langle F_{uz}^{0,+}(x_2)\,F_{u\bar z}^{0,-}(x_1)\big\rangle
 &=\frac{1}{i}\lim_{r_2\to+\infty}\partial_{u_2}
 \left[r_2\,\partial_{z_2}q_2^\nu\,
 K^{\mathrm{flat},2}_{\bar z\nu,-}(x_1;X_2)\right]
 \nonumber\\
 &=-\frac{1}{8\pi}\,
 \frac{\delta^{(2)}(z_{12})}{(u_{12}+i\eta)^2}.
\end{align}
The angular delta function follows from
$r_2 e^{-i\omega r_2|z_{12}|^2}\to\pi\delta^{(2)}(z_{12})/(i\omega)$
for $\omega>0$. Components of equal boundary spin vanish. The two legs in a nonzero in/out correlator therefore have equal physical helicity. So the result has
precisely the electric two-point structure of Eq.~\eqref{eq:2pt-transverse}
at $\Delta=2$, with the in/out prescription.

\subsubsection{Spin-$1$--scalar--scalar interaction}

The Fourier representations of the vector and scalar bulk-to-boundary propagators are
\begin{align}
K_{a\mu,\epsilon}^{\mathrm{flat},\Delta}(x;X)
&=
\frac{\epsilon}{8\pi^2}
\int_0^\infty d\omega\,
\varepsilon_{\mu,a}
(-i\epsilon\omega)^{\Delta-1}
e^{-\eta\omega}
e^{-i\epsilon\omega u_x}
e^{-i\epsilon\omega q_x\cdot X},
\nonumber\\
K_{\epsilon}^{\mathrm{flat},\Delta}(x;X)
&=
-\frac{\epsilon}{8\pi^2}
\int_0^\infty d\omega\,
(-i\epsilon\omega)^{\Delta-1}
e^{-\eta\omega}
e^{-i\epsilon\omega u_x}
e^{-i\epsilon\omega q_x\cdot X}.
\label{eq:fourier-kernels}
\end{align}
The cubic interaction
considered in Section \ref{sec:spin1scalar} gives a single contact diagram. Suppressing
the opposite charges of the two scalar legs, we have
\begin{align}
 \mathcal C_{\mathcal J_a\mathcal O\mathcal O}^{\Delta_1,\Delta_2,\Delta_3}
 &=
 i\kappa_{\mathcal{JOO}}\beta_3
 \int d^4X\,\sqrt{|\det g_{\mu\nu}|}\,g^{\mu\nu}\,
 K_{a\mu,\epsilon_1}^{\mathrm{flat},\Delta_1}(x_1;X)
 \nonumber\\[-2pt]
 &\quad\times
 \left[
 K_{\epsilon_2}^{\mathrm{flat},\Delta_2}(x_2;X)
 \partial_\nu K_{\epsilon_3}^{\mathrm{flat},\Delta_3}(x_3;X)
 -(2\leftrightarrow3)
 \right],
 \label{eq:CarrJOO}
\end{align}
where $\kappa_{\mathcal{JOO}}=-e$ and
$\beta_3=-4\epsilon_1\epsilon_2\epsilon_3/\pi$.

In the Fourier representation of the propagators, the antisymmetrised
derivative gives $i(p_2-p_3)_\nu$, with $p_i=\epsilon_i\omega_i q_i$.
Integrating over the vertex gives
$(2\pi)^4\delta^{(4)}(p_1+p_2+p_3)$. The diagram becomes
\begin{align}
 \mathcal C_{\mathcal J_a\mathcal O\mathcal O}^{\Delta_1,\Delta_2,\Delta_3}
 &=\kappa_{\mathcal{JOO}}\lim_{\eta\to0^+}
 \int_0^\infty
 \prod_{i=1}^3\left[
 \frac{d\omega_i}{2\pi}\,
 (-i\epsilon_i\omega_i)^{\Delta_i-1}
 e^{-i\epsilon_i\omega_i u_i-\eta\omega_i}\right]
 \nonumber\\
 &\qquad\times
 \varepsilon_{1,a}\cdot(p_2-p_3)\,
 \delta^{(4)}(p_1+p_2+p_3).
 \label{eq:JOO-normalized-fourier}
\end{align}
This is precisely the Carrollian transform
\eqref{eq:carrollian-descendant-def} of the scalar--photon
three-point amplitude. 

On the $\overline{\mathrm{MHV}}$ branch, momentum conservation
sets $z_1=z_2=z_3$. Since $\varepsilon_{1,a}=\partial_a q_1$, only
the $z$ polarisation contributes, with
\[
 \varepsilon_{1,z}\cdot(p_2-p_3)
 =-2\epsilon_1\omega_1\frac{\bar z_{12}\bar z_{31}}{\bar z_{23}} .
\]
For $(\epsilon_1,\epsilon_2,\epsilon_3)=(-,+,+)$, take
$\Delta_1=2$ and $\Delta_2=\Delta_3=\Delta$ with $\Delta$ a positive
integer. The momentum delta function fixes $\omega_2$ and $\omega_3$.
Their positivity requires $\bar z_{12}\bar z_{31}>0$, and the
remaining $\omega_1$ integral gives
\begin{align}
 \left.\mathcal C_{\mathcal J_z\mathcal O\mathcal O}^{2,\Delta,\Delta}
 \right|_{(-,+,+)}
 &=
 -\frac{2\kappa_{\mathcal{JOO}}}{(2\pi)^3}\,
 \Gamma(2\Delta-1)\,
 \delta(z_{12})\delta(z_{23})\,\Theta(\bar z_{12}\bar z_{31})
 \nonumber\\
 &\quad\times
 \frac{(\bar z_{12}\bar z_{31})^{\Delta-1}}
 {\bigl(u_1\bar z_{23}+u_2\bar z_{31}+u_3\bar z_{12}
       +i\eta\,\operatorname{sgn}(\bar z_{23})\bigr)^{2\Delta-1}} .
 \label{eq:JOO-flat-closed}
\end{align}
The contact diagram thus reproduces the $(+1,0,0)$ helicity
structure of Eq.~\eqref{eq:carr-3pt-master}, with the same support
and time dependence as the electric correlator
\eqref{eq:JOO-general-result}.

\subsubsection{Yang--Mills}

Suppressing the colour factor, the cubic Yang--Mills interaction considered in Section \ref{sec:Yang--Mills interaction} gives
the contact diagram
\begin{align}
 \mathcal C_{\mathcal J_{a_1}\mathcal J_{a_2}\mathcal J_{a_3}}
 ^{\mathrm{YM}(\Delta_1,\Delta_2,\Delta_3)}
&={-}\kappa_{\mathrm{YM}}\beta_3
 \int d^4X\,\sqrt{|\det g_{\mu\nu}|}\,g^{\mu\nu}
 \Big\{
 K_{a_3\rho,\epsilon_3}^{\mathrm{flat},\Delta_3}(x_3;X)
 \nonumber\\
 &\qquad\times\Big[
 K_{a_1\mu,\epsilon_1}^{\mathrm{flat},\Delta_1}(x_1;X)
 \partial^\rho K_{a_2\nu,\epsilon_2}^{\mathrm{flat},\Delta_2}(x_2;X)
 -(1\leftrightarrow2)
 \Big]
 +\mathrm{cyclic}
 \Big\}.
 \label{eq:CarrYM}
\end{align}
As in the scalar--gluon diagram, a derivative on leg $i$ supplies
$-ip_i$, and integration over $X$ imposes momentum conservation.
With $p_i=\epsilon_i\omega_i q_i$ and
$\varepsilon_i=\partial_{a_i}q_i$, this gives
\begin{align}
 \mathcal C_{\mathcal J_{a_1}\mathcal J_{a_2}\mathcal J_{a_3}}
 ^{\mathrm{YM}(\Delta_1,\Delta_2,\Delta_3)}
 &=i\kappa_{\mathrm{YM}}\lim_{\eta\to0^+}
 \int_0^\infty\prod_{i=1}^3\left[
 \frac{d\omega_i}{2\pi}\,
 (-i\epsilon_i\omega_i)^{\Delta_i-1}
 e^{-i\epsilon_i\omega_i u_i-\eta\omega_i}
 \right]
 \nonumber\\
 &\qquad\times
 \Big[(\varepsilon_1\cdot\varepsilon_2)\,
       \varepsilon_3\cdot(p_1-p_2)+\mathrm{cyclic}\Big]\,
 \delta^{(4)}(p_1+p_2+p_3).
 \label{eq:FeynYM}
\end{align}
This is the Carrollian transform of the colour-stripped three-gluon
amplitude~\cite{Mason:2023mti}. Both equal-helicity projections vanish,
since $\partial_{z_i}q_i\cdot\partial_{z_j}q_j=0$ and likewise for
$\bar z$.

For $(a_1,a_2,a_3)=(\bar z,z,z)$, the bracket in Eq.~\eqref{eq:FeynYM}
reduces to $2\epsilon_1\omega_1\bar z_{23}$ on the
$\overline{\mathrm{MHV}}$ branch. At $\Delta_i=2$ and
$(\epsilon_1,\epsilon_2,\epsilon_3)=(-,+,+)$, the same energy
integration as in the scalar--photon diagram gives
\begin{align}
 \left.\mathcal C_{\mathcal J_{\bar z}\mathcal J_z\mathcal J_z}
 ^{\mathrm{YM}(2,2,2)}\right|_{(-,+,+)}
 &=\frac{4i\kappa_{\mathrm{YM}}}{(2\pi)^3}\,
 \delta(z_{12})\delta(z_{23})\,\Theta(\bar z_{12}\bar z_{31})
 \frac{\bar z_{23}^{\,2}}
 {\bigl(u_1\bar z_{23}+u_2\bar z_{31}+u_3\bar z_{12}
       +i \eta\,\operatorname{sgn}(\bar z_{23})\bigr)^3}.
 \label{eq:YM-mixed-helicity}
\end{align}
The diagram thus reproduces the helicity dependence, support and time
dependence of the electric three-current correlator
\eqref{eq:YM-Delta2-Carrollian-limit}. The parity-conjugate amplitude
follows by exchanging $z$ and $\bar z$. 

\subsubsection{Higher-derivative $F^3$ interaction}
Consider the $F^3$ interaction of
Section~\ref{sec:Higher-derivative Yang--Mills interaction}, with coupling
$\kappa_{F^3}$. Both the colour factor and the contraction of the three
field strengths change sign under an odd permutation, so all six assignments
of the external legs give the same contribution. We suppress the common
colour factor $f^{a_1a_2a_3}$. Each external kernel enters through
its field strength $(dK_i)_{\mu\nu}=\partial_\mu K_{i\nu}-\partial_\nu K_{i\mu}$,
where $K_{i\mu}=K^{\mathrm{flat},\Delta_i}_{a_i\mu,\epsilon_i}(x_i;X)$.
The contact diagram is
\begin{equation}
  \mathcal C_{\mathcal J_{a_1}\mathcal J_{a_2}\mathcal J_{a_3}}
  ^{F^3(\Delta_1,\Delta_2,\Delta_3)}
  =6\kappa_{F^3}\beta_3\int d^4X\,\sqrt{|\det g_{\mu\nu}|}\,
  (dK_1)_\mu{}^\nu(dK_2)_\nu{}^\rho(dK_3)_\rho{}^\mu .
  \label{eq:CarrF3}
\end{equation}
In Fourier space each curl supplies
$-i(p_{i\mu}\varepsilon_{i\nu}-p_{i\nu}\varepsilon_{i\mu})$.
Using $p_1+p_2+p_3=0$ and $p_i^2=p_i\cdot\varepsilon_i=0$,
the diagram gives the Carrollian transform of
\begin{equation}
  \mathcal A_3^{F^3}
  =-12i\kappa_{F^3}\,
  (\varepsilon_1\cdot p_2)(\varepsilon_2\cdot p_3)
  (\varepsilon_3\cdot p_1)\,
  \delta^{(4)}(p_1+p_2+p_3).
  \label{eq:FeynF3}
\end{equation}

On the $\overline{\mathrm{MHV}}$ branch, $z_1=z_2=z_3$, so that
$\partial_{\bar z_i}q_i\cdot p_j=0$. Only the all-$z$ projection
survives. For $\Delta_i=2$ and $(\epsilon_1,\epsilon_2,\epsilon_3)=(-,+,+)$,
the energy integrals give
\begin{align}
  \left.\mathcal C_{\mathcal J_z\mathcal J_z\mathcal J_z}^{F^3(2,2,2)}
  \right|_{(-,+,+)}
  &=-\frac{288i\kappa_{F^3}}{(2\pi)^3}\,
  \delta(z_{12})\delta(z_{23})\,\Theta(\bar z_{12}\bar z_{31})
  \frac{(\bar z_{12}\bar z_{23}\bar z_{31})^2}
  {\bigl(u_1\bar z_{23}+u_2\bar z_{31}+u_3\bar z_{12}
        +i\eta\,\operatorname{sgn}(\bar z_{23})\bigr)^5}.
  \label{eq:F3-helicity-selection}
\end{align}
This reproduces the kinematic dependence of the electric correlator
\eqref{eq:Fzzz}. Exchanging $z$ and $\bar z$ gives the all-minus
amplitude on the conjugate branch. Mixed helicities vanish for all
spectral weights.
We fix the relative phase between the helicity amplitudes in ~\eqref{eq:carr-3pt-master} and the tensor polarizations \(\varepsilon_i=\partial_{a_i}q_i\) by matching in the \((-,+,+)\) patch. Each Maxwell leg contributes a factor of \(\epsilon_i\) in converting between the two polarization conventions. Relative to the reference patch, the factor multiplying ~\eqref{eq:carr-3pt-master} is therefore \(-\epsilon_1\) for \(JOO\), with the current on leg 1, and \(-\epsilon_1\epsilon_2\epsilon_3\) for Yang–Mills and \(F^3\). All three factors equal one in the patch used in ~\eqref{eq:JOO-flat-closed}, ~\eqref{eq:YM-mixed-helicity} and ~\eqref{eq:F3-helicity-selection}. 
These examples illustrate the correspondence between spinning Carrollian correlators at null infinity and position-space diagrams constructed from vertices and flat-space bulk-to-bulk and bulk-to-boundary propagators. This correspondence will be particularly useful in the next section, where we study the flat-space limit of Witten diagrams.

\section{Flat-space limit in the bulk}
\label{sec:Flat-space limit in the bulk}

In Section~\ref{sec:spinning-correlators}, we obtained spinning Carrollian
correlators by taking the Carrollian limit of spinning CFT$_3$ correlators
directly in the boundary theory. In the previous section, we identified
the leading electric correlators of the lower multiplet with massless
scattering amplitudes written in position space at null infinity.

In this section, we start from the same spinning CFT$_3$ correlators and
use their representation in terms of AdS Witten diagrams to take the flat
space limit in the bulk. We show that the AdS bulk-to-bulk and
bulk-to-boundary propagators reduce in this limit to the corresponding
flat space propagators introduced in the previous section. Each Witten
diagram thus reduces to the corresponding position-space Feynman diagram
in flat space, implementing the limit diagram by diagram. 

This will illustrate, at the level of spinning correlators, the more general correspondence between the flat-space limit in the bulk of AdS and the Carrollian limit in the dual boundary theory.

\subsection{Bondi coordinates in AdS}

Bondi coordinates provide a natural framework for comparing asymptotically
AdS and asymptotically flat geometries and implementing the flat-space limit \cite{Alday:2024yyj, Kulkarni:2025qcx, Ruzziconi:2026bix}. In these coordinates, the
AdS$_4$ metric is
\begin{align}
ds_{\mathrm{AdS}}^2
=
-\frac{r^2}{\ell^2}du^2
-2\,du\,dr
+2r^2dz\,d\bar z .
\label{eq:AdS-Bondi-metric}
\end{align}
The conformal boundary is obtained by restricting to a constant-\(r\)
hypersurface, rescaling the induced metric by \(r^{-2}\), and taking
\(r\rightarrow\pm\infty\). This gives
\begin{align}
ds_{\partial\mathrm{AdS}}^2
=
\lim_{r\rightarrow\pm\infty}
\left.
\frac{1}{r^2}ds_{\mathrm{AdS}}^2
\right|_{dr=0} =
-\frac{1}{\ell^2}du^2
+2dz\,d\bar z .
\label{eq:AdS-boundary-metric}
\end{align}
Thus the AdS radius controls the relative scale of the temporal direction
on the boundary.

The same coordinate system also makes the flat-space limit manifest.
Keeping \((u,r,z,\bar z)\) fixed and sending \(\ell\rightarrow\infty\)
in Eq.~\eqref{eq:AdS-Bondi-metric}, one obtains
\begin{align}
ds_{\mathrm{flat}}^2
=
\lim_{\ell\rightarrow\infty}
ds_{\mathrm{AdS}}^2
=
-2\,du\,dr
+2r^2dz\,d\bar z .
\label{eq:AdS-Bondi-flat-limit}
\end{align}
At the boundary, the formal identification
\begin{equation}
c_{\text{boundary}} \equiv \frac{1}{\ell_{\text{bulk}}}
\label{eq:AdS-boundary-contraction-parameter}
\end{equation}
rewrites Eq.~\eqref{eq:AdS-boundary-metric} as
\begin{equation}
ds_{\partial\mathrm{AdS}}^2
=
-c^2du^2+2dz\,d\bar z .
\label{eq:AdS-boundary-Carrollian-metric}
\end{equation}
Consequently, the bulk flat-space limit
\(\ell\rightarrow\infty\) simultaneously implements the Carrollian
contraction \(c\rightarrow0\) of the boundary geometry, as described around Eq. \eqref{degenerate metric}.

This correspondence is also visible in the AdS-invariant chordal distance.
For two bulk points \(X_1\) and \(X_2\), its expression in Bondi
coordinates is
\begin{align}
\xi_{12}^{\mathrm{AdS}}
&=
-\frac{r_1r_2}{\ell^2}u_{12}^2
-2r_{12}u_{12}
+2r_1r_2|z_{12}|^2
=
\xi_{12}^{\mathrm{flat}}
-\frac{r_1r_2}{\ell^2}u_{12}^2 .
\label{eq:chordal-AdS-Bondi}
\end{align}
It follows directly that
\begin{equation}
\lim_{\ell\rightarrow\infty}
\xi_{12}^{\mathrm{AdS}}
=
\xi_{12}^{\mathrm{flat}} .
\label{eq:chordal-AdS-flat-limit}
\end{equation}
Metric and invariant separation thus have compatible flat-space limits, which
is what will let us reduce the AdS propagators to their flat-space counterparts
without ever leaving Bondi coordinates.

\subsection{Flat-space limit of AdS propagators}

\subsubsection{Bulk-to-bulk propagator}
\label{Bulk-to-bulk propagatortoflat}

We take the flat space limit of the Maxwell propagator in AdS$_4$ with
Dirichlet boundary conditions. These propagators have been discussed in detail in \cite{Moga:2025gdy}, which will be our starting point. In Landau gauge ($\lambda\to0$), $\nabla^\mu A_\mu = 0$, the
propagator is transverse. Writing $\xi=\xi_{12}^{\mathrm{AdS}}$ and
$\cosh s=1+\xi/(2\ell^2)$, where $s$ is the geodesic distance in units
of $\ell$, the Euclidean propagators take the form
\begin{align}
 G_{\mu\nu'}^{\mathrm{AdS},E}
 &=A(s)\,\nabla_\mu\nabla_{\nu'}s
   +B(s)\,\nabla_\mu s\,\nabla_{\nu'}s ,
 \label{eq:AdS-Maxwell-bitensor}\\
 G_{\mathrm{ghost}}^{\mathrm{AdS},E}
 &=\frac{1}{4\pi^2\ell^2}
   \left[\log\coth\frac{s}{2}-\frac{\cosh s}{\sinh^2 s}\right].
 \label{eq:AdS-ghost-propagator}
\end{align}
The exact profiles $A$ and $B$ are given in
Appendix~D.1 of~\cite{Moga:2025gdy}.

At fixed separated bulk points, $\xi\to\xi_{12}^{\mathrm{flat}}$ and
$s\sim\sqrt{\xi}/\ell$ as $\ell\to\infty$. The leading terms are
\begin{equation}
 A(s)\sim-\frac{1}{8\pi^2s},
 \qquad B(s)\sim-\frac{3}{8\pi^2s^2},
 \qquad G_{\mathrm{ghost}}^{\mathrm{AdS},E}
        \sim-\frac{1}{4\pi^2\xi}.
 \label{eq:AdS-Maxwell-profiles}
\end{equation}
Using $\mathrm{d}s/\mathrm{d}\xi=(2\ell^2\sinh s)^{-1}$ and restoring
the factor of $i$ and the Feynman prescription of our Lorentzian
inverse Green functions, we obtain
\begin{align}
 \lim_{\ell\to\infty}G_{\mu\nu'}^{\mathrm{AdS}}
 &=-\frac{i}{16\pi^2}
 \left[
 \frac{\partial_\mu\partial_{\nu'}\xi_{12}^{\mathrm{flat}}}
      {\xi_{12}^{\mathrm{flat}}+i\eta}
 +\frac{\partial_\mu\xi_{12}^{\mathrm{flat}}\,
        \partial_{\nu'}\xi_{12}^{\mathrm{flat}}}
       {(\xi_{12}^{\mathrm{flat}}+i\eta)^2}
 \right],
 \label{eq:AdS-Maxwell-flat-limit}\\
 \lim_{\ell\to\infty}G_{\mathrm{ghost}}^{\mathrm{AdS}}
 &=-\frac{i}{4\pi^2}\frac{1}{\xi_{12}^{\mathrm{flat}}+i\eta}.
 \label{eq:AdS-ghost-flat-limit}
\end{align}
These are the flat space propagators in Eqs.~\eqref{eq:flat-propagator}
and~\eqref{eq:flat-ghost} at $\lambda=0$.

\subsubsection{Bulk-to-boundary propagator}
\label{sec:bulk-boundary-ads}

We obtain the AdS$_4$ Maxwell bulk-to-boundary propagator by taking one
point of the bulk-to-bulk propagator to the boundary at fixed $\ell$.
In Dirichlet quantisation, the leading tangential potential is the
source of dimension one. The coefficient of the $1/r$ term gives the
response of the conserved current of dimension two. Its propagator is
\begin{equation}
 K_{a\nu,\epsilon}^{\mathrm{AdS},2}(x;X)
 =\lim_{r_1\to\epsilon\infty}\frac{r_1}{\ell}\,
 e^\mu{}_a(X_1)G_{\mu\nu}^{\mathrm{AdS}}(X_1,X).
 \label{eq:Maxwell-boundary-falloffs}
\end{equation}
Here $\epsilon=+1$ and $-1$ label the outgoing and incoming patches \cite{Ruzziconi:2026bix}. The ghost has its own scalar bulk-to-boundary propagator of weight
$\Delta=3$. Its $r_1^{-3}$ fall-off gives zero under the Maxwell
rescaling in Eq.~\eqref{eq:Maxwell-boundary-falloffs}.

Writing $\xi=\xi_{1X}^{\mathrm{AdS}}$, the leading term of the Lorentzian
Dirichlet propagator~\eqref{eq:AdS-Maxwell-bitensor} is
\begin{equation}
 G_{\mu\nu}^{\mathrm{AdS}}(X_1,X)
 \sim -\frac{i\ell^2}{\pi^2(\xi+i\eta)}\,
 \nabla_\mu\!\left(\frac{\nabla_\nu\xi}{\xi+i\eta}\right).
 \label{eq:AdS-vector-asymptotic}
\end{equation}
Taking the boundary limit in Bondi coordinates~\cite{Alday:2024yyj}
then gives the kernel
\begin{equation}
 K_{a\nu,\epsilon}^{\mathrm{AdS},2}(x;X)
 =-\frac{i\ell}{2\pi^2}\,
 \frac{\displaystyle\partial_a\partial_\nu\log\!\left[
  \frac{-u_x-q_x\cdot X-\frac{r_X}{2\ell^2}(u_x-u_X)^2+i\epsilon\eta}
       {\ell}\right]}
 {\displaystyle -u_x-q_x\cdot X-\frac{r_X}{2\ell^2}(u_x-u_X)^2
       +i\epsilon\eta}.
 \label{eq:AdS-Maxwell-boundary-kernel}
\end{equation}
Here $q_x\cdot X=-u_X-r_X z_{xX}\bar z_{xX}$ and $\partial_\nu$
acts at $X$. Factoring $2r_1$ out of $\xi+i\eta$ gives the outgoing
and incoming prescriptions $+i\eta$ and $-i\eta$, respectively.

In the flat space limit the curvature term proportional to
$\ell^{-2}$ vanishes. Expanding the derivatives gives
\begin{equation}
 \lim_{\ell\to\infty}\frac{K_{a\nu,\epsilon}^{\mathrm{AdS},2}}{\ell}
 =\frac{i}{4\pi^2}\left[
   \frac{\varepsilon_{\nu,a}(x)}{(-u_x-q_x\cdot X+i\epsilon\eta)^2}
   -\partial_\nu\!\left(
    \frac{\partial_a(-u_x-q_x\cdot X)}
         {(-u_x-q_x\cdot X+i\epsilon\eta)^2}\right)\right].
 \label{eq:KAdSflat}
\end{equation}
The bulk gradient drops out of radiative diagrams by the Ward identity.
Comparing the first term with Eq.~\eqref{eq:bulk-boundary-descendant}
fixes the external-leg factor $\beta(2)=2\ell$ and gives
\begin{equation}
 \lim_{\ell\to\infty}
 \frac{\bigl[K_{a\nu,\epsilon}^{\mathrm{AdS},2}\bigr]_{\rm phys}}{2\ell}
 =K_{a\nu,\epsilon}^{\mathrm{flat},2}
 =\partial_{u_x}K_{a\nu,\epsilon}^{\mathrm{flat},1}.
 \label{eq:Delta2-Maxwell-kernel}
\end{equation}
Since $\varepsilon_{\nu,u}=\partial_u(q_x)_\nu=0$, only the angular
components survive the radiative projection. With the radiative boundary
condition $A_u^{0,\epsilon}=0$, we recover
Eq.~\eqref{eq:boundary-current-radiative},
\begin{equation}
 \widehat{\mathcal J}^{2}_i(x)
 \longleftrightarrow \partial_u A_i^{0,\epsilon}(x)
 =F_{ui}^{0,\epsilon}(x),\qquad i=z,\bar z .
 \label{eq:AdS-Phi-dictionary}
\end{equation}

\subsubsection{The second boundary limit and the conformal two-point function}
\label{sec:second-boundary-limit}

For the in/out two-point function, we take the outgoing Maxwell kernel
in Eq.~\eqref{eq:AdS-Maxwell-boundary-kernel} and send its second point
to the opposite patch of the AdS boundary, $r_2\to-\infty$. With
$c=1/\ell$ and $x_{12}^2=-c^2u_{12}^2+2z_{12}\bar z_{12}$, the
denominator is $\tfrac12 r_2 x_{12}^2-u_{12}+i\eta$. Factoring out
$r_2/2<0$ gives the boundary value $x_{12}^2-i\eta$, as in the scalar
case~\cite{Alday:2024yyj}. Pulling back the second index gives
\begin{align}
 G_{ab}^{2}(x_1,x_2)
 &\equiv\lim_{r_2\to-\infty}\frac{r_2}{\ell}\,
 K_{a\nu,+}^{\mathrm{AdS},2}(x_1;X_2)e^\nu{}_b(X_2)
 \label{eq:JJAdS-general}\\
 &=\frac{2i}{\pi^2(x_{12}^2-i\eta)^2}
 \left(g_{ab}-\frac{2x_{12,a}x_{12,b}}{x_{12}^2-i\eta}\right).
 \label{eq:JJAdS-to-section2}
\end{align}
This reproduces the conserved-current tensor structure of
Section~\ref{sec:spinning-correlators} with the crossed prescription.
The vacuum normalisation is obtained by multiplying $G_{ab}^{2}$ by
$-i$. At separated points, current conservation gives
\begin{equation}
 \partial_1^aG_{ab}^{2}(x_1,x_2)=0 .
 \label{eq:JJ-divergence}
\end{equation}

We now take the flat space limit $\ell\to\infty$.
By Eq.~\eqref{eq:Delta2-Maxwell-kernel}, each radiative current
insertion carries a factor $1/(2\ell)$. With this normalisation,
only opposite boundary spins contribute, and we recover the electric
two-point function of the lower multiplet,
\begin{equation}
 \lim_{\ell\to\infty}\frac{-iG_{\bar z z}^{2}}{(2\ell)^2}
 =-\frac{1}{8\pi}\frac{\delta^{(2)}(z_{12})}{u_{12}^2},
 \qquad u_{12}\ne0 .
 \label{eq:Delta2-electric-from-AdS}
\end{equation}
The limit is taken in the sense of distributions in $z_{12}$ at fixed
$u_{12}\ne0$. For $x_1$ outgoing and $x_2$ incoming, the flat space
frequency integral gives the boundary value $(u_{12}-i\eta)^{-2}$.
Components with a $u$ index decouple from this radiative limit.

Keeping the original current normalisation gives the magnetic branch
at separated angles,
\begin{equation}
 \lim_{\ell\to\infty}(-i)G_{zz}^{2}
 =-\frac{1}{2\pi^2z_{12}^3\bar z_{12}},\qquad z_{12}\ne0 .
 \label{eq:general-magnetic-from-AdS}
\end{equation}
The $\bar z\bar z$ component follows by exchanging $z$ and $\bar z$. These results are all consistent with the Carrollian limit of the two-point function discussed in Section \ref{sec:climitspin1} for the lower multiplet. 

\subsubsection{Bulk reconstruction formula}
\label{sec:Kirchhoff-AdS}

In AdS$_4$, the boundary gauge potential $A_a^{(0)}$ is the Dirichlet
source for the conserved current of dimension two,
\begin{equation}
 S_{\mathrm{int}}
 =\int_{\partial\mathrm{AdS}} d^3x\,\sqrt{-g_{\partial\mathrm{AdS}}}\,
 A_a^{(0)}\,\mathcal J^{2\,a}.
 \label{eq:source-coupling-AdS}
\end{equation}
 We consider a boundary gauge potential \(A_a^{(0)}\) on the outgoing Bondi patch \(\partial\mathrm{AdS}_{+}\), corresponding to the region where $r>0$. The free Maxwell equations are linear. The classical bulk field sourced by $A_a^{(0)}$ is therefore
\begin{align}
\bigl[A_\mu^{\mathrm{cl}}(X)\bigr]_{+}
=
\int_{\partial\mathrm{AdS}_{+}}
d^3x\,\sqrt{-g_{\partial\mathrm{AdS}}}\,
K_{a\mu,+}^{\mathrm{AdS},2}(x;X)\,
g_{\partial\mathrm{AdS}}^{ab}\,A_b^{(0)}(x),
\qquad a,b\in\{u,z,\bar z\}.
\label{eq:AdS-Maxwell-reconstruction}
\end{align}
The subscript \(+\) denotes the contribution from this patch. 

This is the on-shell Dirichlet solution entering the GKPW prescription
\cite{Gubser:1998bc,Witten:1998qj}. The Maxwell kernel solves
$\nabla_\nu F^{\nu\mu}=0$ in the interior and reproduces the prescribed
tangential potential at the boundary, up to gauge
\cite[eqs.~(47)--(49)]{Freedman:1998tz}. The vacuum prescription fixes
the freedom to add a normalisable homogeneous solution. The two Bondi
patches describe regions of the same timelike AdS boundary
\cite{Alday:2024yyj}. For a source supported in both regions, the full response is the
sum of the two patch contributions.

Consider the contribution from the outgoing patch. We take
$\ell\to\infty$ at fixed $X$ and fixed covariant source profile
$A_a^{(0)}(u,z,\bar z)$, allowing all three components to vary.
The bulk field requires no rescaling. In Bondi coordinates,
\begin{equation*}
 d^3x\,\sqrt{-g_{\partial\mathrm{AdS}}}
 =\frac{2}{\ell}\,du\,d^2z,\qquad
 g_{\partial\mathrm{AdS}}^{ij}=g_\perp^{ij},\qquad
 g_{\partial\mathrm{AdS}}^{uu}=-\ell^2,
 \qquad i,j=z,\bar z .
\end{equation*}
Here $g_\perp^{ij}$ is the inverse of the angular metric
$2\,dz\,d\bar z$. Modulo gradients in the bulk index, expanding
Eq.~\eqref{eq:AdS-Maxwell-boundary-kernel} gives
\begin{equation*}
 [K_{i\mu,+}^{\mathrm{AdS},2}]_{\mathrm{phys}}
 =2\ell K_{i\mu,+}^{\mathrm{flat},2}+O(\ell^{-1}),\qquad
 [K_{u\mu,+}^{\mathrm{AdS},2}]_{\mathrm{phys}}=O(\ell^{-1}).
\end{equation*}
The angular term carries the factor $(2/\ell)(2\ell)=4$.
Since $\partial_u q=0$, the first physical term in the lower $u$
component comes from the $\ell^{-2}$ correction to the Bondi
denominator. Raising this index supplies $-\ell^2$, so the temporal
source also contributes at order one.

The boundary Ward identity fixes how $A_u^{(0)}$ enters, since a
pure-gauge source $A_a^{(0)}=\partial_a\Lambda$ gives a pure bulk
gradient. Using
$K_{i\mu,+}^{\mathrm{flat},2}=\partial_u K_{i\mu,+}^{\mathrm{flat},1}$
in the radiative sector gives
\begin{align}
 \lim_{\ell\to\infty}
 \bigl[A_\mu^{\mathrm{cl}}(X)\bigr]_{+,\mathrm{phys}}
 &=4\int du\,d^2z\,
 \left[
 K_{i\mu,+}^{\mathrm{flat},2} A^{(0)i}
 -(\partial^i K_{i\mu,+}^{\mathrm{flat},1}) A_u^{(0)}
 \right] \nonumber\\
 &=-4\int du\,d^2z\,K_{i\mu,+}^{\mathrm{flat},1}(x;X)\,
 F_u^{(0)i}(x),
 \qquad
 F_{ui}^{(0)}=\partial_u A_i^{(0)}-\partial_i A_u^{(0)} .
 \label{eq:AdS-Maxwell-reconstruction-flat}
\end{align}
In the second line we integrated by parts in $u$ and in the angular
coordinates, assuming the endpoint terms vanish. Thus a general AdS
source enters the leading radiative response through its two angular
electric fields.

Equation~\eqref{eq:AdS-Maxwell-reconstruction-flat} gives the outgoing
kernel and its normalisation in the flat space reconstruction.
For a real free Maxwell field, the Kirchhoff--d'Adh\'emar formula uses
both frequency prescriptions. Complete radiative data on either
$\mathscr I^+$ or $\mathscr I^-$ suffice~\cite{Ruzziconi:2026bix}.
Since $F_{ui}^{0,+}=F_{ui}^{0,-}$ at matched $(u,z,\bar z)$, we can
place each frequency kernel on its own component, as in
Eq.~\eqref{eq:Kirchhoff-Maxwell-boundary-potential},
\begin{align}
 A_\mu(X)
 &=-4\int_{\mathscr I^+}du\,d^2z\,
 K_{i\mu,+}^{\mathrm{flat},1}(x;X)F_u^{0,+\,i}(x)
 +4\int_{\mathscr I^-}du\,d^2z\,
 K_{i\mu,-}^{\mathrm{flat},1}(x;X)F_u^{0,-\,i}(x).
 \label{eq:AdS-flat-radiative-reconstruction}
\end{align}
Here $F_{ui}^{0,\pm}$ are the radiation data of the same flat space
solution. With the radiative falloff $A_u^{0,\pm}=0$, integration by
parts gives the equivalent smearing function of $A_i^{0,\pm}$ in
Eq.~\eqref{eq:Kirchhoff-Maxwell-boundary-potential}.
The difference of the kernels localises the integral on
$u=-q\cdot X$ by Eq.~\eqref{eq:kirchhoff-symplectic-kernel}, yielding
\begin{equation}
 A_\mu(X)=-\frac{1}{\pi}\int d^2z\,\varepsilon_\mu{}^i\,
 \left.F_{ui}^{0,\epsilon}(u,z,\bar z)\right|_{u=-q\cdot X},
 \qquad \epsilon=\pm1 ,
 \label{eq:Kirchhoff-Maxwell-Delta2}
\end{equation}
in agreement with Eq.~\eqref{eq:Kirchhoff-Maxwell}. 

We also refer to the recent work~\cite{Navarro:2026rna} for a
complementary discussion of bulk reconstruction in Lorentzian
AdS$_4$ and its flat-space limit for scalar fields, in the context
of both Carrollian and celestial holography.

\subsection{Flat-space limit of spinning Witten diagrams}
\label{sec:flat-witten}

In Sections~\ref{Bulk-to-bulk propagatortoflat} and~\ref{sec:bulk-boundary-ads},
we showed that the spin-$1$ bulk-to-bulk and bulk-to-boundary propagators
reduce to their flat space analogues. Since these propagators are the
building blocks of Witten diagrams, we can now take the flat space limit
of the diagrams themselves. Here we focus on the three cubic Witten
diagrams and recover the diagrammatic representation of the Carrollian
amplitudes given in Section~\ref{sec:feynman-rules}.

The normalisation of each external leg is fixed by its bulk-to-boundary
propagator. For the conserved current, $\Delta=2$, and
Eq.~\eqref{eq:Delta2-Maxwell-kernel} gives
\begin{equation}
 \lim_{\ell\to\infty}
 \frac{[K_{i\mu,\epsilon}^{\mathrm{AdS},2}]_{\mathrm{phys}}}{2\ell}
 =K_{i\mu,\epsilon}^{\mathrm{flat},2}
 =\partial_u K_{i\mu,\epsilon}^{\mathrm{flat},1},
 \qquad i=z,\bar z .
 \label{eq:vector-kernel-flat-limit}
\end{equation}
For a scalar of fixed dimension $\Delta$, the corresponding limit
is~\cite[eqs.~(3.29)--(3.30)]{Alday:2024yyj}
\begin{equation}
 \lim_{\ell\to\infty}
 \frac{K_{\epsilon}^{\mathrm{AdS},\Delta}}{\alpha(\Delta)}
 =K_{\epsilon}^{\mathrm{flat},\Delta},
 \qquad
 \alpha(\Delta)=
 \begin{cases}
 \displaystyle\frac{2^{2-\Delta}\sqrt{\pi}\,\ell^{\Delta-1}}
 {\Gamma(\Delta-\tfrac12)}, & \Delta>1,\\[5pt]
 1, & \Delta=1 .
 \end{cases}
 \label{eq:scalar-kernel-flat-limit}
\end{equation} The undifferentiated flat radiative scalar has weight \(\Delta=1\). We keep the AdS dimension \(\Delta\) fixed as \(\ell\to\infty\).

In the following, as in the scalar case~\cite{Alday:2024yyj}, we take the flat-space
limit of the Witten diagrams at the level of the integrands.
More precisely, we introduce a smooth infrared cutoff $\Lambda$
on the bulk integrals and take $\ell\to\infty$ at fixed $\Lambda$
and frequency regulator $\eta>0$. In particular, since
$|r|<\Lambda$, we have $|r|/\ell\to0$ uniformly. We then remove
the infrared cutoff to recover the integral over Minkowski space,
before taking $\eta\to0^+$.

\subsubsection{Gauge--scalar--scalar interaction}

The scalar and its conjugate have the same dimension $\Delta$ and obey
the same boundary condition. We suppress their charge labels. Their
common bulk mass satisfies $m^2=\Delta(\Delta-3)/\ell^2$ and hence
vanishes in the flat space limit. As in Section~\ref{sec:feynman-rules},
we suppress the arguments $(x_i;X)$ when the leg is clear and write
$K_{i\mu}=K_{a_i\mu,\epsilon_i}^{\mathrm{AdS},2}(x_i;X)$ for a Maxwell
leg. Bulk indices in the Witten diagrams are raised with the AdS metric.
The minimally coupled vertex gives
\begin{align}
 &\bigl\langle
 \mathcal J_{a_1}^{\epsilon_1,2}
 \mathcal O^{\epsilon_2,\Delta}
 \mathcal O^{\epsilon_3,\Delta}\bigr\rangle_{\mathrm{AdS}}
 =+i\kappa_{\mathcal{JOO}}\beta_3
 \int_{\mathrm{AdS}}d^4X\,\sqrt{-g_{\mathrm{AdS}}}\,K_1{}^\mu
 \left[
 K_{\epsilon_2}^{\mathrm{AdS},\Delta}
 \partial_\mu K_{\epsilon_3}^{\mathrm{AdS},\Delta}
 -(2\leftrightarrow3)\right].
 \label{eq:spin1Witten}
\end{align}
The scalar equations of motion and the equality of the two masses give
a conserved bulk current. In the flat diagram this is the Ward identity
$p_1\cdot(p_2-p_3)=p_3^2-p_2^2=0$. Removing one Maxwell and two
scalar leg factors therefore yields the diagram~\eqref{eq:CarrJOO},
\begin{equation}
 \frac{\bigl\langle
 \mathcal J_{a_1}^{\epsilon_1,2}
 \mathcal O^{\epsilon_2,\Delta}
 \mathcal O^{\epsilon_3,\Delta}\bigr\rangle_{\mathrm{AdS}}}
 {(2\ell)\,\alpha(\Delta)^2}
 \ \longrightarrow\
 \mathcal C_{\mathcal J_{a_1}\mathcal O\mathcal O}^{2,\Delta,\Delta}
 (x_1^{\epsilon_1},x_2^{\epsilon_2},x_3^{\epsilon_3}).
 \label{eq:spin1Witten-flat}
\end{equation}
On the Kleinian branch $z_1=z_2=z_3$, only $a_1=z$ contributes.
For $(\epsilon_1,\epsilon_2,\epsilon_3)=(-,+,+)$ and integer
$\Delta\geq2$, one can also compare the overall coefficient.
The electric correlator~\eqref{eq:JOO-general-result} already includes
the rescaling $\ell^{-(2\Delta-1)}$. Multiplying Eq.~\eqref{eq:JOO-general-result} by
\(\ell^{2\Delta-1}/[(2\ell)\alpha(\Delta)^2]\) reproduces the kinematic
dependence of Eq.~\eqref{eq:JOO-flat-closed}. The flat-space coefficient
is \(i\) times the resulting boundary coefficient.

\subsubsection{Yang--Mills interaction}

All three legs now have $\Delta_i=2$. Suppressing the colour factor,
we write the cubic Yang--Mills diagram in terms of the curl
$(dK_i)_{\mu\nu}=\nabla_\mu K_{i\nu}-\nabla_\nu K_{i\mu}$.
The connection cancels in this combination. The Witten diagram is
\begin{align}
 &\bigl\langle
 \mathcal J_{a_1}^{\epsilon_1,2}
 \mathcal J_{a_2}^{\epsilon_2,2}
 \mathcal J_{a_3}^{\epsilon_3,2}\bigr\rangle_{\mathrm{YM},\mathrm{AdS}}
=-\kappa_{\mathrm{YM}}\beta_3
 \int_{\mathrm{AdS}}d^4X\,\sqrt{-g_{\mathrm{AdS}}}\,
 \bigl[(dK_1)_{\mu\nu}K_2{}^\mu K_3{}^\nu+\mathrm{cyclic}\bigr].
 \label{eq:AdSYM}
\end{align}
Dividing by the three Maxwell leg factors gives the flat
diagram~\eqref{eq:CarrYM},
\begin{equation}
 \frac{\bigl\langle
 \mathcal J_{a_1}^{\epsilon_1,2}
 \mathcal J_{a_2}^{\epsilon_2,2}
 \mathcal J_{a_3}^{\epsilon_3,2}\bigr\rangle_{\mathrm{YM},\mathrm{AdS}}}
 {(2\ell)^3}
 \ \longrightarrow\
 \mathcal C_{\mathcal J_{a_1}\mathcal J_{a_2}\mathcal J_{a_3}}^{\mathrm{YM}(2,2,2)} .
 \label{eq:AdSYM-flat}
\end{equation}
On the Kleinian branch, the surviving projections are $(\bar z,z,z)$ and
its permutations. Exchanging $z$ and $\bar z$ gives the conjugate branch.
Both equal-helicity amplitudes vanish. The mixed-helicity result
\eqref{eq:YM-mixed-helicity} has the support and time dependence of
the electric three-current correlator~\eqref{eq:YM-Delta2-Carrollian-limit}.

\subsubsection{Higher-derivative Yang--Mills interaction}
For the $F^3$ interaction, we keep the dimensionful coupling
$\kappa_{F^3}$ fixed as $\ell\to\infty$. Since $\kappa_{F^3}$ has mass
dimension $-2$, its dimensionless value in AdS units is
\begin{equation}
  \widetilde\kappa_{F^3}=\frac{\kappa_{F^3}}{\ell^2}.
  \label{eq:F3-coupling-map}
\end{equation}
With the same colour ordering as in Eq.~\eqref{eq:CarrF3}, the six
assignments of the external legs give
\begin{align}
  \bigl\langle
  \mathcal J_{a_1}^{\epsilon_1,2}
  \mathcal J_{a_2}^{\epsilon_2,2}
  \mathcal J_{a_3}^{\epsilon_3,2}
  \bigr\rangle_{F^3,\mathrm{AdS}}
  &=6\ell^2\widetilde\kappa_{F^3}\beta_3
  \int_{\mathrm{AdS}} d^4X\,\sqrt{-g_{\mathrm{AdS}}}\,
  (dK_1)_\mu{}^\nu(dK_2)_\nu{}^\rho(dK_3)_\rho{}^\mu .
  \label{eq:AdSF3}
\end{align}
Each curl annihilates the bulk gradient term in the corresponding kernel.
Using $\ell^2\widetilde\kappa_{F^3}=\kappa_{F^3}$, we obtain
\begin{equation}
  \frac{\bigl\langle
  \mathcal J_{a_1}^{\epsilon_1,2}
  \mathcal J_{a_2}^{\epsilon_2,2}
  \mathcal J_{a_3}^{\epsilon_3,2}
  \bigr\rangle_{F^3,\mathrm{AdS}}}{(2\ell)^3}
  \xrightarrow{\ell\to\infty}
  \mathcal C_{\mathcal J_{a_1}\mathcal J_{a_2}\mathcal J_{a_3}}
  ^{F^3(2,2,2)} .
  \label{eq:AdSF3-flat}
\end{equation}
Only the $(z,z,z)$ projection survives on the Kleinian branch
$z_1=z_2=z_3$, and only the $(\bar z,\bar z,\bar z)$ projection survives
on the conjugate branch. The all-plus amplitude~\eqref{eq:F3-helicity-selection}
reproduces the support and time dependence of Eq.~\eqref{eq:Fzzz}.

After converting the electric correlators to the external-leg
normalisations of Eqs.~\eqref{eq:vector-kernel-flat-limit}
and~\eqref{eq:scalar-kernel-flat-limit}, we find a common relative
phase in all three examples. In the scattering-state convention of
Eq.~\eqref{holographic carrollian amplitudes}, we assign a factor
$i\epsilon_j$ to each frequency-projected boundary leg. For
$(\epsilon_1,\epsilon_2,\epsilon_3)=(-,+,+)$, their product is $i$.
Multiplying the normalised electric correlators
\eqref{eq:JOO-general-result}, \eqref{eq:YM-Delta2-Carrollian-limit}
and~\eqref{eq:Fzzz} by this phase gives the flat-space amplitudes
\eqref{eq:JOO-flat-closed}, \eqref{eq:YM-mixed-helicity}
and~\eqref{eq:F3-helicity-selection}, respectively.

At the level of the diagrams, each of the three AdS contact diagrams
reduces directly to its flat-space counterpart after removing one
external-leg factor per insertion. Acting with
$\partial_{u_i}^{\Delta_i-2}$ on a weight-two Maxwell leg of the
resulting flat amplitude then gives the amplitude with integer
weight $\Delta_i\geq2$ on that leg.

\section{Conclusion}
\label{sec:Conclusion}

\subsection{Summary}

Let us summarise the main results
we have obtained.

First, in Section~\ref{secc:Conformal Carrollian primary multiplets}, we
systematically studied the Carrollian limit of spinning conformal
primaries. We examined the possible relative scalings of the components
of a conformal multiplet and showed how different choices lead to
different conformal Carrollian multiplets. We focused on the lower and
upper multiplets, in both of which the two transverse components of
Carrollian spin $\pm s$ scale in the same way. Using global conformal
Carrollian invariance, we constrained the general form of the two-point
functions of these spinning multiplets, extending the analysis of
conformal Carrollian primary singlets in~\cite{Chen:2023pqf,Donnay:2022wvx}.
We found both electric and magnetic branches. An interesting feature of
the resulting two-point functions is that components carrying at least
one $u$ index decouple from the two transverse helicity components.
Finally, we examined how current conservation laws behave in the
Carrollian limit.

 Building on these results, we studied the Carrollian limit of spinning
CFT$_3$ correlators in Section~\ref{sec:spinning-correlators}, extending
the analysis of scalar correlators in~\cite{Alday:2024yyj,Kulkarni:2025qcx}.
Different choices of scaling for the multiplet components gave rise to
different electric and magnetic branches, all compatible with the
general form of the two-point functions obtained from the global
conformal Carrollian Ward identities. Focusing on the electric scaling
of the lower multiplet, we then derived a general expression for the
leading electric three-point function on the Kleinian branch
$z_1=z_2=z_3$. We specialised this analysis to three-point correlators
of particular relevance for holography, namely those generated by the
scalar--photon, Yang--Mills and $F^3$ cubic interactions at tree level
in the four-dimensional bulk. In the examples studied, we again found
that components carrying a $u$ index decouple from the leading
transverse correlators.

In Section~\ref{sec:Spinning Carrollian amplitudes}, we revisited some
of the key ingredients of Carrollian holography in flat space,
extending several of the previous discussions to spinning fields. In
particular, we gave a precise identification between a massless
spinning field in the bulk and a conformal Carrollian primary
multiplet at the boundary. This identification makes clear that the
relevant multiplet is the lower multiplet with electric scaling. The
decoupling of the $u$-components from the transverse ones also allowed
us to identify the bulk helicity states within the $3d$ conformal
Carrollian multiplet. They correspond to the transverse components
with all indices along $z$ or all indices along $\bar z$. We also gave
explicit expressions for the spinning bulk-to-boundary propagators in
flat space and a diagrammatic representation of the Carrollian
amplitudes. Finally, we made explicit the connection between the
Kirchhoff--d'Adh\'emar formula and the flat space bulk-to-boundary
propagator, thereby clarifying its interpretation as a formula for
holographic bulk reconstruction.

In Section~\ref{sec:Flat-space limit in the bulk}, we studied the flat
space limit of spinning correlators entirely in position space,
extending the analysis of scalar correlators in~\cite{Alday:2024yyj}.
More precisely, we showed that the spin-$1$ bulk-to-bulk and
bulk-to-boundary propagators in AdS reduce to their flat space
analogues. With the order of limits specified there, each of the
three cubic Witten diagrams considered thus reduces to the
corresponding flat space diagram. We also showed that the flat space
limit of the Maxwell kernel entering the AdS Dirichlet solution in the
GKPW prescription reproduces the outgoing contribution to the
Kirchhoff--d'Adh\'emar formula. Combining the two frequency
prescriptions then gives the full radiative reconstruction formula.
Together with the results of Section~\ref{sec:spinning-correlators},
these results establish the correspondence between the flat space
limit in the bulk and the Carrollian limit in the dual CFT for the
spinning correlators considered here. They also complement, at the
level of correlators, the classical analyses of the flat space limit
in gravity~\cite{Compere:2019bua,Compere:2020lrt,Geiller:2022vto,Campoleoni:2023fug,Arenas-Henriquez:2025rpt}
and for higher-spin fields~\cite{Bekaert:2026cib}.

\subsection{Discussion}

Of course, several questions remain. Consider first the spin-$2$ case.
Gravitons in AdS$_4$ are encoded in the conserved boundary stress
tensor $\mathcal T^3_{ab}$ of dimension $\Delta=3$. In the electric
scaling of the lower multiplet, this dimension is preserved, and
\begin{equation}
 \widehat{\mathcal T}^{3}_{ab}
 =\lim_{c\to0}c^2\mathcal T^{3}_{ab},
 \qquad ab=zz,\bar z\bar z,uz,u\bar z,uu .
\end{equation}
Here we have listed the independent components. In the leading
radiative correlators, the components with a $u$ index decouple.
For the two transverse components, the identification proposed in
Eq.~\eqref{eq:radiative-lower-multiplet} gives, up to normalisation,
\begin{equation}
 \widehat{\mathcal T}^{3}_{zz}
 \longleftrightarrow \partial_u^2 C_{zz},
 \qquad
 \widehat{\mathcal T}^{3}_{\bar z\bar z}
 \longleftrightarrow \partial_u^2 C_{\bar z\bar z}.
\end{equation}
Here $C_{zz}$ and $C_{\bar z\bar z}$ are the two components of the
asymptotic shear, the coefficient of $r$ in the angular Bondi metric.
At $\mathscr I$, these second derivatives give the two helicity
components of the leading radiative Weyl curvature \cite{Newman:1962cia, Barnich:2011ty, Barnich:2019vzx}: $\partial_u^2 C_{zz}$ is
proportional to $\Psi_4^0$ and $\partial_u^2 C_{\bar z\bar z}$
to $\bar\Psi_4^0$. In flat space, this operator is not the Carrollian stress tensor. In fact, the tensor, vector and scalar components of the Carrollian
Cotton tensor at $\mathscr I^+$ encode $\Psi_4^0$, $\Psi_3^0$ and
$\operatorname{Im}\Psi_2^0$, respectively~\cite{Fiorucci:2026nyg,Hartong:2026bvh}.
In the planar Bondi frame, these quantities can be expressed in terms
of the asymptotic shear and its derivatives. They appear as the leading
coefficients of the corresponding Weyl scalars in the peeling expansion.
The Carrollian stress tensor, on the other hand, is captured in the
non-radiative sector by $\operatorname{Re}\Psi_2^0$ and $\Psi_1^0$,
which appear at subleading orders in the peeling expansion
\cite{Barnich:2021dta, Barnich:2022bni,Donnay:2022aba,Donnay:2022wvx,Fiorucci:2025twa,Hartong:2025jpp,Hartong:2026rbr,Melton:2026tdw,Ecker:2026lel}.\footnote{Note, however, that a Carrollian stress tensor can also be
built from the radiative data~\cite{Donnay:2021wrk,Bagchi:2024gnn,Ruzziconi:2024kzo}.
Its components are related to the leading and subleading soft graviton
operators, and their expressions in terms of the asymptotic shear
involve integrals over the null time at $\mathscr I$. By contrast, the Carrollian stress tensor
discussed here is local in the asymptotic metric data.}
Hence, the role of the AdS stress tensor in graviton scattering is
very different from that played by the Carrollian stress tensor. Only
recently has the latter found an interpretation in massive scattering. In fact, in~\cite{Melton:2026tdw}, its late-time energy density at future null
infinity was identified as a detector for massive particles reaching
future timelike infinity. It would be interesting to understand how these
radiative and Coulombic data arise from the same AdS stress-tensor
multiplet in the flat space limit. 

An analogous question arises for spin~$1$. The transverse components
of the dimension-two current entering the scattering dictionary are
identified with the radiative field $F_{ui}^{0}$, with
$i=z,\bar z$. The Maxwell field also has a Coulombic component:
the coefficient of $r^{-2}$ in $F_{ru}$ gives the electric charge
aspect at $\mathscr I$~\cite{Adamo:2021dfg}. Maxwell's equations
relate its time evolution to the angular divergence of the radiative
field and to any charged matter flux, while its value on one cut
provides additional data; see \eqref{Maxwell constraint}. It would be interesting to extend the relation between this charge
aspect and the conserved AdS current found in \eqref{connection current AdS Fru} to the Carrollian stress tensor components in the spin-$2$ case.

Another well-known fact is that, in the standard realisations of AdS/CFT,
the flat space limit of AdS also leads to the decompactification of the
internal space, since there is no scale separation between the AdS radius
and the compactification radius. This problem was recently addressed
in~\cite{Eden:2026ulx}, where the flat space limit of master correlators
in $\mathrm{AdS}_5\times S^5$ was studied explicitly in position space.
Keeping the external insertions in the bulk provides a procedure for
recovering the ten-dimensional supergravity four-point amplitude without
kinematic restrictions. It would be interesting to see whether these
master correlators can also be extended to spinning fields and whether,
in that case, we can consistently keep track of the decompactification
of the internal sphere.

While our discussion clarifies how massless spinning fields in flat
space are organised into conformal Carrollian primary multiplets at
null infinity, the important question of defining a quantum Carrollian
field theory dual to flat space scattering remains open. For recent
work on the quantisation of Carrollian field theories,
see~\cite{deBoer:2023fnj,Chen:2024voz,Cotler:2024xhb,Cotler:2025dau}.
An important step towards this holographic description was taken
in~\cite{Opreij:2026bdx}, where an effective Carrollian boundary
action was constructed that reproduces all tree-level MHV and NMHV
Yang--Mills amplitudes. This action lives on a single copy of
partially complexified future null infinity $\mathscr I^+$, and its
interactions are non-local on the celestial sphere, in line with the
arguments for boundary non-locality in flat space
holography~\cite{Cotler:2025npu}. This framework was subsequently used to reproduce the bulk integrand for a null polygonal Wilson loop~\cite{Drummond:2026ogd}. Recently, a similar Carrollian action was subsequently constructed for gravity in~\cite{deBoer:2026zlb}, where a connection to soft graviton theorems was established.

Finally, flat space holography is better understood in the self-dual
sector, where top-down realisations exist and the underlying symmetries
are particularly well understood~\cite{Costello:2022jpg,Costello:2023hmi,Bittleston:2024efo}.
Self-dual theories in AdS and their holographic duals are less well
understood. A definition of quantum self-dual Yang--Mills
theory in Euclidean AdS$_4$ was only
recently given in~\cite{Heuveline:2026knw}, and its flat space limit was shown to reproduce the flat space self-dual theory at tree level. See also~\cite{Chowdhury:2024dcy,Skvortsov:2026gtq,Skvortsov:2026dru,Chowdhury:2026jpt,Gomez:2026wqt,Adamo:2026dkh}
for related work on self-dual Yang--Mills in AdS$_4$,
and~\cite{Aharony:2024nqs,Skvortsov:2026ofl} for related higher-spin
constructions. Identifying a microscopic CFT$_3$ dual of self-dual theories in AdS remains an open question. This is an interesting setting in which flat space holography could
help us better understand aspects of AdS/CFT, including its underlying
symmetries and their realisation through algebras of light-ray
operators~\cite{Sheta:2025oep,Strominger:2026ota,Himwich:2025ekg,Himwich:2026exq,DiGiacomo:2026oku,Goodenbour:2026wkp,Krishna:2026xxo}.
In particular, it would be interesting to use the flat space/Carrollian
limit correspondence to relate the light-ray operators built from
conserved spinning primaries in CFT$_3$ directly to soft operators at
$\mathscr I$. A step in this direction was taken
in~\cite{deGioia:2025mwt}, where the celestial $S$ and $w_{1+\infty}$
algebras were recovered from the Carrollian limit of current and
stress-tensor OPE blocks in CFT$_3$. We hope to return to these questions
in future work.

\section*{Acknowledgments}

We thank Akshay Yelleshpur Srikant for discussions and collaboration during the early stages of this project. We are also grateful to Arthur Lipstein and Walker Melton for useful discussions.

The work of RR is supported by the European Union’s Horizon Europe research and innovation programme under the Marie Skłodowska-Curie grant agreement No. 101104845 (UniFlatHolo), hosted at Harvard University and École Polytechnique.

OpenAI and Anthropic LLMs were used to assist with computations and writing. All ideas are those of the authors, and all results were human-verified.

\appendix

\section{Supplementary material for Section \ref{secc:Conformal Carrollian primary multiplets}}

\subsection{Ward-identity constraints on the two-point functions}
\label{sec:Ward identities constraints on the two-point functions}

We derive the leading two-point functions of the lower and upper spin-$s$
multiplets and explain how they enter the Ward identities at order $c^2$.
As in the scalar case, we expand the Ward identity of the parent
CFT$_3$ before taking the Carrollian limit.

We use the independent components $\mathcal T^\Delta_{m,l,n}$, with
$m+l+n=s$ and $mn=0$, where $m,l,n$ count $z,u,\bar z$ indices,
respectively. At finite $c$, tracelessness gives
$\mathcal T^\Delta_{m,l+2,n}=2c^2\mathcal T^\Delta_{m+1,l,n+1}$.
After using this relation, we expand each independent component as
\begin{align}
 \mathcal T^\Delta_{m,l,n}
 &=c^{\rho_{\mathcal T}}
   \bigl(\widehat{\mathcal T}^\Delta_{m,l,n}
   +c^2\widehat{\mathcal T}^{\Delta\,(2)}_{m,l,n}
   +O(c^4)\bigr),
 &&\text{lower multiplet},\nonumber\\
 \mathcal T^\Delta_{m,l,n}
 &=c^{\rho_{\mathcal T}+2l}
   \bigl(\widehat{\mathcal T}^\Delta_{m,l,n}
   +c^2\widehat{\mathcal T}^{\Delta\,(2)}_{m,l,n}
   +O(c^4)\bigr),
 &&\text{upper multiplet}.
 \label{app:mp-expansion}
\end{align}
A superscript $(2q)$ denotes the coefficient of $c^{2q}$ relative to
the leading scaling. We suppress $(0)$ on the leading fields.

\paragraph{Expanding the Ward identity.}
For each component pair, let $G^{(2q)}$ denote the coefficient at total
order $c^{2q}$ after removing the two leading powers in
\eqref{app:mp-expansion}. Suppressing the component indices, and writing
the insertions at $x_1$ and $x_2$ in that order, the field expansion
in a fixed vacuum gives
\begin{align}
 G^{(0)}
 &=\big\langle\widehat{\mathcal T}_1\widehat{\mathcal T}_2\big\rangle,
 \nonumber\\
 G^{(2)}
 &=\big\langle\widehat{\mathcal T}_1^{(2)}
               \widehat{\mathcal T}_2\big\rangle
  +\big\langle\widehat{\mathcal T}_1
               \widehat{\mathcal T}_2^{(2)}\big\rangle .
 \label{app:mp-total-pairing}
\end{align}
More generally, the two field orders $2p$ and $2(q-p)$ contribute to
the same $G^{(2q)}$ for every $0\leq p\leq q$.

For the global generators in Eq.~\eqref{eq:general-CKV}, the Ward
operator acting on the rescaled component pairs takes the form
$\mathcal W_\xi(c)=\mathcal W_\xi^{(0)}+c^2\mathcal W_\xi^{(2)}$.
Both operators are summed over the two insertions and act on the
collection of tensor components. The parent identity therefore reads
$\bigl(\mathcal W_\xi^{(0)}+c^2\mathcal W_\xi^{(2)}\bigr)
 (G^{(0)}+c^2G^{(2)}+\cdots)=0$. Matching powers of $c$ gives
\begin{align}
 \mathcal W_\xi^{(0)}G^{(0)}&=0,\nonumber\\
 \mathcal W_\xi^{(0)}G^{(2q)}
 &=-\mathcal W_\xi^{(2)}G^{(2q-2)},\qquad q\geq1 .
 \label{app:mp-ward-hierarchy}
\end{align}
In particular, there is just one order-$c^2$ equation per generator
and component pair. Its left-hand side contains the sum
in~\eqref{app:mp-total-pairing}. Imposing an identity on each summand
separately would place extra conditions on $G^{(0)}$.

For clarity, the spin terms entering $\mathcal W_\xi^{(0)}$ and
$\mathcal W_\xi^{(2)}$ can be read directly from the two leading
transformation laws, Eqs.~\eqref{eq:spin-s} and~\eqref{eq:spin-s-upper}.
For the boost $T=z$, the following table gives the component replacing
$\widehat{\mathcal T}_{m,l,n}$ at each insertion, with the order of the field
itself suppressed.
\begin{equation}
\renewcommand{\arraystretch}{1.4}
\begin{array}{c|cc}
 & \text{spin term in }\mathcal W^{(0)}
 & \text{spin term in }\mathcal W^{(2)} \\ \hline
 \text{lower} &
 (m+\tfrac l2)\,\widehat{\mathcal T}_{m-1,l+1,n} &
 l\,\widehat{\mathcal T}_{m,l-1,n+1} \\
 \text{upper} &
 l\,\widehat{\mathcal T}_{m,l-1,n+1} &
 (m+\tfrac l2)\,\widehat{\mathcal T}_{m-1,l+1,n}
\end{array}
\label{app:mp-boost}
\end{equation}
In the transformation of $\widehat{\mathcal T}^{\Delta\,(2q)}$,
the first column acts on fields of order $2q$ and the second on fields
of order $2q-2$. The second contribution is absent for $q=0$.
Only shifts on the independent basis are retained. The factor $l/2$
already includes the contribution from eliminating trace components.
The coordinate parts of this boost on a two-point function are
$z_{12}\partial_{u_{12}}$ at order $c^0$ and
$u_{12}\partial_{\bar z_{12}}$ at order $c^2$. For $T=\bar z$,
exchange $z\leftrightarrow\bar z$ and $m\leftrightarrow n$.
For a general global generator the unbarred and barred spin terms
carry the factors
$\partial T+\tfrac{u}{2}\partial^2Y$ and
$\bar\partial T+\tfrac{u}{2}\bar\partial^2\bar Y$, respectively.
The diagonal part at order $c^2$ is the second operator in
Eq.~\eqref{eq:scalar-subleading-transf}, with the dimension of the
insertion on which it acts. Thus the two multiplets obey the same
hierarchy~\eqref{app:mp-ward-hierarchy}, with different spin terms
already at leading order.

\subsubsection{Leading two-point functions}

Translation invariance leaves only the separation, which we write as
$(u,z,\bar z)=(u_{12},z_{12},\bar z_{12})$ below.
With $h_i=m_i-n_i$, dilatations and rotations give
\begin{align}
 (u\partial_u+z\partial+\bar z\bar\partial+\Delta_1+\Delta_2)
 G^{(0)}&=0,\nonumber\\
 (z\partial-\bar z\bar\partial+h_1+h_2)G^{(0)}&=0 .
 \label{app:mp-DR}
\end{align}
We consider the two branches of the main text. The magnetic two-point
function is independent of $u$ at $z\neq0$. The leading radiative
electric structure is proportional to $\delta^{(2)}(z)$ at $u\neq0$.
We do not classify additional contact terms at exceptional dimensions
or specify an extension through full spacetime coincidence.

\paragraph{Lower multiplet.}
To see which components can contribute, place the second insertion
at the origin and take $Y=z^2$. For $l>0$, apply the Ward identity
to a first insertion with indices $(m+1,l-1,0)$. Suppressing the
unchanged indices of the second insertion gives
\begin{align}
 0={}&\bigl[uz\partial_u+z^2\partial+(\Delta_1+m+1)z\bigr]
       G^{(0)}_{(m+1,l-1,0);\,\cdots}
   +\left(m+\frac{l+1}{2}\right)u\,
       G^{(0)}_{(m,l,0);\,\cdots}.
 \label{app:mp-lower-predecessor}
\end{align}
In the magnetic branch, differentiating in $u$ leaves only the last
correlator. In the leading electric branch the square bracket
annihilates $f(u)\delta^{(2)}(z)$, since
$z\delta^{(2)}(z)=z^2\partial\delta^{(2)}(z)=0$. The mixing
coefficient is nonzero, so in either case
$G^{(0)}_{(m,l,0);\,\cdots}=0$ for $l>0$.
The barred identity and exchange of the insertions give the same
conclusion whenever $l_1+l_2>0$.

The surviving components have $h_i=\pm s$. At $z\neq0$, the two spatial
special conformal identities impose equality of the holomorphic
weights and of the antiholomorphic weights at the two insertions,
so $\Delta_1=\Delta_2$ and $h_1=h_2$. On the electric branch,
$\delta^{(2)}(z)$ has zero angular spin and scaling dimension two.
Rotation therefore gives $h_1=-h_2$, and dilatation fixes the power of
$u$. The result is
\begin{equation}
 G^{(0)}=
 \begin{cases}
 \displaystyle
 \frac{C^{\mathrm M}_{12}\,\delta_{\Delta_1,\Delta_2}
                         \delta_{h_1,h_2}}
      {z^{\Delta_1+h_1}\bar z^{\Delta_1-h_1}},
 & \mathrm M,\quad l_1=l_2=0,\\[7pt]
 \displaystyle
 \frac{C^{\mathrm E}_{12}\,\delta_{h_1,-h_2}}{u^{\Delta_1+\Delta_2-2}}
       \,\delta^{(2)}(z),
 & \mathrm E,\quad l_1=l_2=0,\\[5pt]
 0,&l_1+l_2>0 .
 \end{cases}
 \label{app:mp-lower-leading}
\end{equation}
This reproduces Eq.~\eqref{eq:Non-van-2pt}. 

At generic weights one can also check that transverse derivatives of
the delta function give no additional leading electric terms for the
lower multiplet. For this check take $\Delta_i>1$ and
$\Delta_1+\Delta_2-2\notin\{0,1,2,\ldots\}$. Rotation allows a
nonzero zeroth transverse moment only for opposite helicities. To
test a pair $(h,-h)$ with $0\leq h<s$, apply $Y=z^2$ to the pair
$(h+1,-h)$ and integrate over the transverse plane. With $x_1=0$
there is no spin term on the second insertion. Its first moment
$M(u)=\int d^2z\,zG^{(0)}$ therefore satisfies
\begin{equation*}
 (u\partial_u+\Delta_2-h-2)M=0,\qquad
 (u\partial_u+\Delta_1+\Delta_2-3)M=0 ,
\end{equation*}
where the second equation follows from dilatation. Thus
$(\Delta_1+h-1)M=0$. With $x_2=0$ the same special conformal
identity then sets the zeroth moment of the $(h,-h)$ pair to zero.
The barred identity covers $h<0$. Only the two saturated
opposite-helicity pairs can have a nonzero zeroth moment.

Finally, integrate each boost identity against a monomial in
$z,\bar z$. The $u$-derivative of a moment of degree $j+1$ is
determined by moments of degree $j$ from the spin terms.
The surviving zeroth moments cannot enter any such term, since a
lower-multiplet boost replaces a spatial index by a temporal one.
The first moments are therefore $u$-independent. Dilatation rules
out a constant moment of degree $j>0$ unless
$\Delta_1+\Delta_2=2+j$. Induction gives the vanishing of all
positive-degree moments at the generic weights just specified.
This additional check concerns the leading equation only.

\paragraph{Upper multiplet.}
Here the spin term at leading order lowers $l$. To test a first
insertion $(m,l,0)$ with $m>0$, act with $\bar Y=\bar z^2$ on
$(m-1,l+1,0)$, again with $x_2=0$. We obtain
\begin{align}
 0={}&\bigl[u\bar z\partial_u+\bar z^2\bar\partial
                +(\Delta_1-m+1)\bar z\bigr]
       G^{(0)}_{(m-1,l+1,0);\,\cdots}
   +(l+1)u\,G^{(0)}_{(m,l,0);\,\cdots}.
 \label{app:mp-upper-predecessor}
\end{align}
The same argument now sets to zero every leading correlator with a
spatial index on either insertion. The all-temporal component has
$h_1=h_2=0$, so its two branches take the scalar form
\begin{equation}
 G^{(0)}_{(0,s,0);(0,s,0)}=
 \begin{cases}
 \displaystyle
 \frac{C^{\mathrm M}_{\mathrm{upper}}\,\delta_{\Delta_1,\Delta_2}}
      {(z\bar z)^{\Delta_1}}, &\mathrm M,\\[7pt]
 \displaystyle
 \frac{C^{\mathrm E}_{\mathrm{upper}}}{u^{\Delta_1+\Delta_2-2}}
 \,\delta^{(2)}(z),&\mathrm E .
 \end{cases}
 \label{app:mp-upper-leading}
\end{equation}
These are the two structures of Eq.~\eqref{eq:spin-s-upper-two-point}. Conservation or the choice of
a particular parent two-point function can set an allowed coefficient
to zero.

\subsubsection{The first correction}
Consider two primaries admitting a nonzero parent two-point function,
so $\Delta_1=\Delta_2=\Delta$. The order-$c^2$ equation in
\eqref{app:mp-ward-hierarchy} determines a particular correction from
$G^{(0)}$. At this order we may add a solution of the homogeneous
leading identities. A specified parent correlator can fix these
constants. Conversely, some choices allowed by the leading identities
alone need not extend to a parent correlator.

\paragraph{Lower multiplet.}
For example, the $T=\bar z$ boost on two all-$z$ insertions has no
spin term at either order. It gives
\begin{equation*}
 \bar z\partial_u G^{(2)}_{(s,0,0);(s,0,0)}
 =-u\partial G^{(0)}_{(s,0,0);(s,0,0)} .
\end{equation*}
For the magnetic solution~\eqref{app:mp-lower-leading}, integration
in $u$ gives
\begin{equation}
 G^{(2)}_{(s,0,0);(s,0,0),\,\mathrm M}
 =
 \frac{1}{z^{\Delta+s}\bar z^{\Delta-s}}
 \left(C^{\mathrm M}_{12,(2)}
       +\frac{(\Delta+s)C^{\mathrm M}_{12}}{2}
        \frac{u^2}{z\bar z}\right).
 \label{app:mp-lower-M2}
\end{equation}
The term proportional to $u^2$ is fixed by the leading correlator.
The integration constant multiplies the leading magnetic structure.

A second useful example is obtained by replacing one $z$ index at
the first insertion by $u$. At $x_2=0$, take $\bar Y=\bar z^2$ on
$(s-1,1,0)$. Its leading correlator vanishes, but its order-$c^2$
spin term is sourced by the all-$z$ first insertion, giving
\begin{equation}
 \bigl[u\bar z\partial_u+\bar z^2\bar\partial
                    +(\Delta-s+1)\bar z\bigr]
 G^{(2)}_{(s-1,1,0);\,\cdots}
 =-uG^{(0)}_{(s,0,0);\,\cdots}.
 \label{app:mp-lower-mixed-source}
\end{equation}
The magnetic seed pairs this insertion with an all-$z$ second
insertion, and the electric seed pairs it with an all-$\bar z$ insertion. The corresponding sourced terms are
\begin{align}
 G^{(2)}_{(s-1,1,0);(s,0,0),\,\mathrm M}
 &=-\frac{u}{\bar z}\,G^{(0)}_{(s,0,0);(s,0,0),\,\mathrm M},
 \nonumber\\
 G^{(2)}_{(s-1,1,0);(0,0,s),\,\mathrm E}
 &=-\frac{C^{\mathrm E}_{12}}{\Delta+s-2}\,
    u^{3-2\Delta}\bar\partial\delta^{(2)}(z).
 \label{app:mp-lower-mixed-2}
\end{align}
For the first-derivative term sourced by the electric seed, rotation
selects $\bar\partial\delta^{(2)}(z)$ and dilatation fixes the power
of $u$. Its coefficient follows from
$\bar z\bar\partial\delta^{(2)}=-\delta^{(2)}$ and
$\bar z^2\bar\partial^2\delta^{(2)}=2\delta^{(2)}$.

\paragraph{Upper multiplet.}
Here the leading seed has only temporal indices. To see the first
component it sources, apply $Y=z^2$ to $(1,s-1,0)$ at $x_2=0$. The
term shifting this component to $(0,s,0)$ now occurs at order $c^2$, giving
\begin{equation}
 \bigl[uz\partial_u+z^2\partial+(\Delta+1)z\bigr]
 G^{(2)}_{(1,s-1,0);(0,s,0)}
 =-\frac{s+1}{2}\,uG^{(0)}_{(0,s,0);(0,s,0)} .
 \label{app:mp-upper-mixed-source}
\end{equation}
Inserting~\eqref{app:mp-upper-leading} gives the sourced terms
\begin{align}
 G^{(2)}_{(1,s-1,0);(0,s,0),\,\mathrm M}
 &=-\frac{s+1}{2}\,\frac{u}{z}\,
    G^{(0)}_{(0,s,0);(0,s,0),\,\mathrm M},\nonumber\\
 G^{(2)}_{(1,s-1,0);(0,s,0),\,\mathrm E}
 &=-\frac{(s+1)C^{\mathrm E}_{\mathrm{upper}}}{2(\Delta-2)}\,
   u^{3-2\Delta}\partial\delta^{(2)}(z).
 \label{app:mp-upper-mixed-2}
\end{align}
The electric expressions in~\eqref{app:mp-lower-mixed-2}
and~\eqref{app:mp-upper-mixed-2} apply when their respective
denominators are nonzero. At an exceptional weight one must return to
the Ward identity before dividing. Derivatives of the transverse delta
function thus occur already in the first correction, even when the
leading electric two-point function contains only the delta function
itself.

\subsubsection{Spin-one check}
\label{app:ward-spin-one-components}

For spin one, write $G_{ab}^{(2q)}$ for the total coefficient with
indices $a$ at $x_1$ and $b$ at $x_2$. In the lower multiplet
$G_{uz}^{(0)}=0$. The boosts $T=z,\bar z$ on this component give
\begin{align}
 z\partial_u G_{uz}^{(2)}+G_{uu}^{(2)}
   &=-G_{\bar z z}^{(0)},\nonumber\\
 \bar z\partial_u G_{uz}^{(2)}
   &=-G_{zz}^{(0)} .
 \label{app:ward-spin-one-lower-replica}
\end{align}
At the conserved-current weight $\Delta=2$, let
$G_{zz,\mathrm M}^{(0)}=C_{zz}^{\mathrm M}/(z^3\bar z)$ and
$G_{\bar z z,\mathrm E}^{(0)}=C_{\bar z z}^{\mathrm E}
\delta^{(2)}(z)/u^2$. Using~\eqref{app:mp-lower-mixed-2} and its
barred counterpart, the two boost equations are satisfied by
\begin{align}
 G_{uz,\mathrm M}^{(2)}
  &=-\frac{C_{zz}^{\mathrm M}u}{z^3\bar z^2},
 &G_{uu,\mathrm M}^{(2)}
  &=\frac{C_{zz}^{\mathrm M}}{z^2\bar z^2},\nonumber\\
 G_{uz,\mathrm E}^{(2)}
  &=-\frac{C_{\bar z z}^{\mathrm E}}{u}\,\partial\delta^{(2)}(z),
 &G_{uu,\mathrm E}^{(2)}&=0 .
 \label{eq:mixed-spin1-WardIdentity}
\end{align}
These expressions give a direct check of current conservation on each
branch, since
\begin{align}
 \partial_u G_{uz,\mathrm M}^{(2)}
 &=\bar\partial G_{zz,\mathrm M}^{(0)}
 =-\frac{C_{zz}^{\mathrm M}}{z^3\bar z^2},
 &&z\ne0,\nonumber\\
 \partial_u G_{uz,\mathrm E}^{(2)}
 &=\partial G_{\bar z z,\mathrm E}^{(0)}
 =\frac{C_{\bar z z}^{\mathrm E}}{u^2}\,\partial\delta^{(2)}(z),
 &&u\ne0 .
 \label{app:mp-conservation-check}
\end{align}
The angular two-point functions survive. Their divergence is balanced
by the time derivative of the total mixed coefficient $G_{uz}^{(2)}$.
The two magnetic helicity sectors must also give the same
$G_{uu}^{(2)}$. By~\eqref{app:ward-spin-one-lower-replica} and its
barred counterpart, this requires
$(z/\bar z)G_{zz,\mathrm M}^{(0)}
 =(\bar z/z)G_{\bar z\bar z,\mathrm M}^{(0)}$.
This is an example of a relation between leading normalisations
required for a common subleading solution.

In the upper multiplet the same boosts give, on the $zu$ component,
\begin{align}
 z\partial_u G_{zu}^{(2)}+G_{z\bar z}^{(2)}
 &=-G_{uu}^{(0)},\nonumber\\
 \bar z\partial_u G_{zu}^{(2)}+G_{zz}^{(2)}&=0 .
 \label{app:ward-spin-one-upper-replica}
\end{align}
For the magnetic seed, \eqref{app:mp-upper-mixed-2} gives
$G_{zu,\mathrm M}^{(2)}=-uG_{uu,\mathrm M}^{(0)}/z$. Thus
$G_{z\bar z,\mathrm M}^{(2)}=0$ and
$G_{zz,\mathrm M}^{(2)}=(\bar z/z)G_{uu,\mathrm M}^{(0)}$.
For a conserved current the upper continuity equation already gives
$\partial_uG_{uu}^{(0)}=0$ away from insertions, since the leading
angular correlators with a temporal insertion vanish. In particular
$C^{\mathrm E}_{\mathrm{upper}}=0$ for the conserved spin-one
current at $u\ne0$. This conclusion follows directly at $\Delta=2$
and requires no continuation of~\eqref{app:mp-upper-mixed-2}.

All these first corrections concern the sum in~\eqref{app:mp-total-pairing}.
The correlator of two order-$c^2$ replicas first enters $G^{(4)}$,
together with the $(4,0)$ and $(0,4)$ pairings. No equation at
order $c^2$ sets the two mixed pairings equal or fixes the
$(2,2)$ pairing on its own.

\subsection{Mixed multiplets}
\label{sec:Mixed multiplet}

\subsubsection{Spin $1$}

A mixed multiplet is obtained by choosing the upper endpoint of the
first inequality in~\eqref{eq:J-finiteness-conditions} and the lower
endpoint of the second,
\begin{equation}
 \rho_u=\rho_z+2,\qquad \rho_u=\rho_{\bar z}.
 \label{mixed scaling}
\end{equation}
Writing $\rho=\rho_z$, the component scalings are
\begin{align}
 \mathcal J_z^\Delta
 &=c^\rho\widehat{\mathcal J}_z^\Delta
   +\mathcal O(c^{\rho+2}),\nonumber\\
 \mathcal J_u^\Delta
 &=c^{\rho+2}\widehat{\mathcal J}_u^\Delta
   +\mathcal O(c^{\rho+4}),\nonumber\\
 \mathcal J_{\bar z}^\Delta
 &=c^{\rho+2}\widehat{\mathcal J}_{\bar z}^\Delta
   +\mathcal O(c^{\rho+4}).
 \label{eq:J-mixed-scaling}
\end{align}
We assume the same even expansion as in~\eqref{eq:J-general-rescaling},
so the first correction to each rescaled component is of relative
order $c^2$. Exchanging $z\leftrightarrow\bar z$ gives the opposite
mixed choice. For a real Lorentzian current these two choices are
exchanged by complex conjugation.

Keeping the leading coefficient in Eqs.~\eqref{eq:Ju-scaled-transf}--%
\eqref{eq:Jzb-scaled-transf} gives
\begin{align}
 \delta_{\xi_C}\widehat{\mathcal J}_u^\Delta
 &=
 \Bigl[\bigl(T+\tfrac u2(\partial Y+\bar\partial\bar Y)\bigr)\partial_u
 +Y\partial+\bar Y\bar\partial
 +\tfrac{\Delta}{2}(\partial Y+\bar\partial\bar Y)\Bigr]
 \widehat{\mathcal J}_u^\Delta
 +\bigl(\bar\partial T+\tfrac u2\bar\partial^2\bar Y\bigr)
 \widehat{\mathcal J}_z^\Delta ,
 \label{eq:J-mixed-transf-u}\\
 \delta_{\xi_C}\widehat{\mathcal J}_z^\Delta
 &=
 \Bigl[\bigl(T+\tfrac u2(\partial Y+\bar\partial\bar Y)\bigr)\partial_u
 +Y\partial+\bar Y\bar\partial
 +\tfrac{\Delta+1}{2}\partial Y
 +\tfrac{\Delta-1}{2}\bar\partial\bar Y\Bigr]
 \widehat{\mathcal J}_z^\Delta ,
 \label{eq:J-mixed-transf-z}\\
 \delta_{\xi_C}\widehat{\mathcal J}_{\bar z}^\Delta
 &=
 \Bigl[\bigl(T+\tfrac u2(\partial Y+\bar\partial\bar Y)\bigr)\partial_u
 +Y\partial+\bar Y\bar\partial
 +\tfrac{\Delta-1}{2}\partial Y
 +\tfrac{\Delta+1}{2}\bar\partial\bar Y\Bigr]
 \widehat{\mathcal J}_{\bar z}^\Delta
 +\bigl(\bar\partial T+\tfrac u2\bar\partial^2\bar Y\bigr)
 \widehat{\mathcal J}_u^\Delta .
 \label{eq:J-mixed-transf-zbar}
\end{align}
Thus the barred boost gives the chain
$\widehat{\mathcal J}_{\bar z}\to\widehat{\mathcal J}_u
 \to\widehat{\mathcal J}_z$, where each arrow indicates the field
appearing in the variation. The reverse spin mixing under the
unbarred boost enters at relative order $c^2$.

\paragraph{Leading two-point functions.}
Write $G_{ab}^{(0)}=
\langle\widehat{\mathcal J}_a^{\Delta_1}(x_1)
        \widehat{\mathcal J}_b^{\Delta_2}(x_2)\rangle$.
In the time-independent magnetic branch, the barred spatial special
conformal identity at $x_2=0$ contains a term proportional to
$u_{12}$ times the next component in the chain. Differentiating in
$u_{12}$ sets that component's correlator to zero. Applying the
same argument at the other insertion leaves only
\begin{align}
 G_{\bar z\bar z,\mathrm M}^{(0)}
 &=\frac{C_{\mathrm{mix}}^{\mathrm M}\delta_{\Delta_1,\Delta_2}}
        {z_{12}^{\Delta_1-1}\bar z_{12}^{\Delta_1+1}},
        \qquad z_{12}\ne0 ,
 \label{eq:J-mixed-magnetic}\\
 G_{ab,\mathrm M}^{(0)}&=0,\qquad (a,b)\ne(\bar z,\bar z).
 \label{eq:J-mixed-magnetic-zeros}
\end{align}

On the electric branch the barred boost mixes components already at
leading order. Transverse derivatives of the delta function thus occur
in $G^{(0)}$ itself. With $u=u_{12}$, $z=z_{12}$,
$\bar\partial=\partial/\partial\bar z_{12}$ and the time prescription
of the main text, the electric family at $u\ne0$ is
\begin{align}
 G_{uu,\mathrm E}^{(0)}
 &=C_{\mathrm{mix}}^{\mathrm E}(\Delta_1-2)(\Delta_2-2)
   \frac{\delta^{(2)}(z)}{u^{\Delta_1+\Delta_2-2}},
 \label{eq:J-mixed-electric-uu}\\
 G_{z\bar z,\mathrm E}^{(0)}
 &=C_{\mathrm{mix}}^{\mathrm E}(\Delta_2-1)(\Delta_2-2)
   \frac{\delta^{(2)}(z)}{u^{\Delta_1+\Delta_2-2}},
 \label{eq:J-mixed-electric-z-zbar}\\
 G_{\bar z z,\mathrm E}^{(0)}
 &=C_{\mathrm{mix}}^{\mathrm E}(\Delta_1-1)(\Delta_1-2)
   \frac{\delta^{(2)}(z)}{u^{\Delta_1+\Delta_2-2}},
 \label{eq:J-mixed-electric-zbar-z}\\
 G_{u\bar z,\mathrm E}^{(0)}
 &=-C_{\mathrm{mix}}^{\mathrm E}(\Delta_2-2)
   \frac{\bar\partial\delta^{(2)}(z)}{u^{\Delta_1+\Delta_2-3}},
 \label{eq:J-mixed-electric-u-zbar}\\
 G_{\bar z u,\mathrm E}^{(0)}
 &=-C_{\mathrm{mix}}^{\mathrm E}(\Delta_1-2)
   \frac{\bar\partial\delta^{(2)}(z)}{u^{\Delta_1+\Delta_2-3}},
 \label{eq:J-mixed-electric-zbar-u}\\
 G_{\bar z\bar z,\mathrm E}^{(0)}
 &=\frac{C_{\mathrm{mix}}^{\mathrm E}}{2}
   \frac{\bar\partial^2\delta^{(2)}(z)}{u^{\Delta_1+\Delta_2-4}},
 \label{eq:J-mixed-electric-zbar-zbar}\\
 G_{zz,\mathrm E}^{(0)}&=G_{zu,\mathrm E}^{(0)}
                         =G_{uz,\mathrm E}^{(0)}=0 .
 \label{eq:J-mixed-electric-zeros}
\end{align}
These expressions solve the leading Ward identities for independent
$\Delta_1,\Delta_2$. A nonzero two-point function inherited from two
primaries of a given parent CFT also requires $\Delta_1=\Delta_2$.
For a conserved current, the leading continuity equation with the
scaling~\eqref{eq:J-mixed-scaling} is
$-\partial_u\widehat{\mathcal J}_u
 +\bar\partial\widehat{\mathcal J}_z=0$ away from insertions.
The term $\partial\widehat{\mathcal J}_{\bar z}$ enters at relative order
$c^2$, together with the first corrections to the other components.

\subsubsection{Spin $s$}

For a symmetric traceless spin-$s$ primary we use the independent
components $\mathcal T^\Delta_{m,l,n}$, with $m+l+n=s$ and $mn=0$.
A mixed choice of endpoints in~\eqref{eq:spin-s-finiteness} extending
\eqref{eq:J-mixed-scaling} is
\begin{equation}
 \mathcal T^\Delta_{m,l,n}
 =c^{\rho_{\mathcal T}+2(l+n)}\widehat{\mathcal T}^\Delta_{m,l,n}
 +\mathcal O\!\left(c^{\rho_{\mathcal T}+2(l+n)+2}\right).
 \label{eq:spin-s-mixed-scaling}
\end{equation}
Here $\rho_{\mathcal T}$ is the exponent of the all-$z$ component.
For the conjugate choice, replace $l+n$ by $l+m$ in both exponents.
We use the finite-$c$ trace relation
$\mathcal T^\Delta_{m,l+2,n}=2c^2\mathcal T^\Delta_{m+1,l,n+1}$
before extracting the leading coefficients. On the independent basis
their transformation law is
\begin{align}
 \delta_{\xi_C}\widehat{\mathcal T}^\Delta_{m,l,n}
 ={}&
 \Bigl[\bigl(T+\tfrac u2(\partial Y+\bar\partial\bar Y)\bigr)\partial_u
       +Y\partial+\bar Y\bar\partial
       +\tfrac{\Delta+m-n}{2}\partial Y
       +\tfrac{\Delta-m+n}{2}\bar\partial\bar Y\Bigr]
       \widehat{\mathcal T}^\Delta_{m,l,n}
 \nonumber\\
 &+\bigl(\bar\partial T+\tfrac u2\bar\partial^2\bar Y\bigr)
 \Bigl[\bigl(n+\tfrac l2\bigr)
          \widehat{\mathcal T}^\Delta_{m,l+1,n-1}
       +l\,\widehat{\mathcal T}^\Delta_{m+1,l-1,n}\Bigr].
 \label{eq:spin-s-mixed}
\end{align}
Only shifts with nonnegative indices that belong to the independent
basis are retained. The barred spin term raises $h=m-n$ by one and
connects all $2s+1$ components in a single chain.

For example, the spin-two scalings and mixings are listed below.
The last column gives the field multiplying
$\bar\partial T+\tfrac u2\bar\partial^2\bar Y$
in~\eqref{eq:spin-s-mixed}. We suppress the common dimension label.
\begin{equation}
 \renewcommand{\arraystretch}{1.28}
 \begin{array}{c|l|c}
  a & \mathcal T_a & \text{leading spin mixing} \\ \hline
  zz & c^{\rho_{\mathcal T}}\widehat{\mathcal T}_{zz}
             +\mathcal O(c^{\rho_{\mathcal T}+2}) & 0\\
  uz & c^{\rho_{\mathcal T}+2}\widehat{\mathcal T}_{uz}
             +\mathcal O(c^{\rho_{\mathcal T}+4}) & \widehat{\mathcal T}_{zz}\\
  uu & c^{\rho_{\mathcal T}+4}\widehat{\mathcal T}_{uu}
             +\mathcal O(c^{\rho_{\mathcal T}+6}) & 2\widehat{\mathcal T}_{uz}\\
  u\bar z & c^{\rho_{\mathcal T}+4}\widehat{\mathcal T}_{u\bar z}
             +\mathcal O(c^{\rho_{\mathcal T}+6}) & \tfrac32\widehat{\mathcal T}_{uu}\\
  \bar z\bar z & c^{\rho_{\mathcal T}+4}\widehat{\mathcal T}_{\bar z\bar z}
             +\mathcal O(c^{\rho_{\mathcal T}+6}) & 2\widehat{\mathcal T}_{u\bar z}
 \end{array}
 \label{eq:spin-two-mixed}
\end{equation}

\paragraph{Higher orders in $c$.}
In~\eqref{eq:spin-s-mixed-scaling} the coefficient of
$c^{\rho_{\mathcal T}+2(l+n)+2}$ is
$\widehat{\mathcal T}_{m,l,n}^{\Delta\,(2)}$. Its transformation has the
leading action~\eqref{eq:spin-s-mixed} on this coefficient itself.
It also receives the order-$c^2$ coordinate and weight terms of
Eq.~\eqref{eq:scalar-subleading-transf} acting on the leading field,
and the reverse spin mixing
\begin{equation*}
 \bigl(\partial T+\tfrac u2\partial^2Y\bigr)
 \Bigl[\bigl(m+\tfrac l2\bigr)
          \widehat{\mathcal T}^\Delta_{m-1,l+1,n}
       +l\,\widehat{\mathcal T}^\Delta_{m,l-1,n+1}\Bigr] .
\end{equation*}
Accordingly, after removing the leading powers of the two insertions,
the parent Ward identity gives
\begin{equation}
 \mathcal W_\xi^{(0)}G^{(0)}=0,\qquad
 \mathcal W_\xi^{(0)}G^{(2q)}
 =-\mathcal W_\xi^{(2)}G^{(2q-2)},\qquad q\ge1 .
 \label{eq:mixed-replica-ward}
\end{equation}
Both operators act on the two insertions. At order $c^2$ the identity
constrains the sum
$G^{(2)}=\langle\widehat{\mathcal T}_1^{(2)}\widehat{\mathcal T}_2\rangle
        +\langle\widehat{\mathcal T}_1\widehat{\mathcal T}_2^{(2)}\rangle$,
with the component indices suppressed. For example, the spin-one
$T=z$ identity on the magnetic $\bar z\bar z$ component reads
\begin{equation*}
 z\partial_u G_{\bar z\bar z,\mathrm M}^{(2)}
 =-u\bar\partial G_{\bar z\bar z,\mathrm M}^{(0)} .
\end{equation*}
Thus the nonzero leading correlator in~\eqref{eq:J-mixed-magnetic}
sources the time dependence of the first correction.

\paragraph{Leading two-point functions.}
In the magnetic branch, applying the spin-one argument along the
chain~\eqref{eq:spin-s-mixed} leaves only the all-$\bar z$ pair,
\begin{equation}
 \big\langle\widehat{\mathcal T}^{\Delta_1}_{0,0,s}(x_1)
             \widehat{\mathcal T}^{\Delta_2}_{0,0,s}(x_2)\big\rangle_{\mathrm M}
 =\frac{C_{\mathrm{mix}}^{\mathrm M}\delta_{\Delta_1,\Delta_2}}
        {z_{12}^{\Delta_1-s}\bar z_{12}^{\Delta_1+s}},
 \qquad z_{12}\ne0 .
 \label{eq:spin-s-mixed-magnetic}
\end{equation}

For the electric branch the unbarred boost gives
$z\partial_uG^{(0)}=0$. At generic weights, the time-dependent
solution supported at $z=0$ can therefore contain only barred
derivatives of $\delta^{(2)}(z)$. With $h_i=m_i-n_i$, rotation fixes
the derivative order to $-h_1-h_2$, and dilatation fixes the power
of $u$. For $h_1+h_2\le0$ write
\begin{equation*}
 G^{(0)}_{h_1h_2,\mathrm E}
 =C_{h_1h_2}\,
   \frac{\bar\partial^{-h_1-h_2}\delta^{(2)}(z)}
        {u^{\Delta_1+\Delta_2+h_1+h_2-2}} .
\end{equation*}
For $h_1+h_2>0$ this family vanishes. The barred spatial special
conformal identities determine the relative coefficients. For
example, take $\bar Y=\bar z^2$ and $x_2=0$. If $b_h$ is the
coefficient of the shift $h\to h+1$ in~\eqref{eq:spin-s-mixed},
the result is
\begin{equation*}
 b_{h_1}C_{h_1+1,h_2}
 =(h_1+h_2)(\Delta_2+h_1-1)C_{h_1h_2},
 \qquad
 b_h=
 \begin{cases}
 (s-h)/2,&h<0,\\
 s-h,&h\ge0 .
 \end{cases}
\end{equation*}
Placing $x_1$ at the origin gives the same relation with legs $1$
and $2$ exchanged. Iterating from
$C_{-s,-s}=C_{\mathrm{mix}}^{\mathrm E}/(2s)!$ gives
\begin{align}
 G^{(0)}_{h_1h_2,\mathrm E}
 ={}&C_{\mathrm{mix}}^{\mathrm E}\,
 \frac{(-1)^{h_1+h_2}2^{\,2s+\min(h_1,0)+\min(h_2,0)}
       (s-h_1)!(s-h_2)!}
      {[(2s)!]^2(-h_1-h_2)!}
 \nonumber\\
 &\times
 (\Delta_2-s-1)_{s+h_1}(\Delta_1-s-1)_{s+h_2}
 \frac{\bar\partial^{-h_1-h_2}\delta^{(2)}(z)}
      {u^{\Delta_1+\Delta_2+h_1+h_2-2}} ,
 \qquad h_1+h_2\le0 .
 \label{eq:spin-s-mixed-electric}
\end{align}
Here $(a)_j$ is the rising Pochhammer symbol, with $(a)_0=1$.
For $s=1$ this reproduces
Eqs.~\eqref{eq:J-mixed-electric-uu}--\eqref{eq:J-mixed-electric-zeros}.

For $s=2$, the following table gives one ordering of each pair in
\eqref{eq:spin-s-mixed-electric}. The third column is the number of
barred derivatives acting on $\delta^{(2)}(z)$.
\begin{equation}
 \renewcommand{\arraystretch}{1.33}
 \begin{array}{cc|c|l}
 a&b&-h_1-h_2 & C_{h_1h_2}/C_{\mathrm{mix}}^{\mathrm E}\\ \hline
 zz&\bar z\bar z&0 &(\Delta_2-3)_4/6\\
 uz&u\bar z&0 &(\Delta_1-3)(\Delta_2-3)_3/12\\
 uu&uu&0 &(\Delta_1-3)_2(\Delta_2-3)_2/9\\
 uz&\bar z\bar z&1 &-(\Delta_2-3)_3/6\\
 uu&u\bar z&1 &-(\Delta_1-3)(\Delta_2-3)_2/6\\
 uu&\bar z\bar z&2 &(\Delta_2-3)_2/6\\
 u\bar z&u\bar z&2 &(\Delta_1-3)(\Delta_2-3)/8\\
 u\bar z&\bar z\bar z&3 &-(\Delta_2-3)/12\\
 \bar z\bar z&\bar z\bar z&4 &1/24
 \end{array}
 \label{eq:spin-two-mixed-electric}
\end{equation}
For the reversed component pair, exchange $\Delta_1$ and $\Delta_2$
in the coefficient and keep the convention $u=u_{12}$, $z=z_{12}$.

At equal conserved weights $\Delta_1=\Delta_2=s+1$, substituting into
\eqref{eq:spin-s-mixed-electric} with finite $C_{\mathrm{mix}}^{\mathrm E}$
leaves only
\begin{equation*}
 G^{(0)}_{-s,-s,\mathrm E}
 =\frac{C_{\mathrm{mix}}^{\mathrm E}}{(2s)!}
   \,\bar\partial^{2s}\delta^{(2)}(z),\qquad u\ne0 .
\end{equation*}
This term is independent of time and supported at transverse
coincidence. This specialisation of the displayed family does not
classify additional contact terms at exceptional weights or determine
the distributional limit of a specified parent correlator there.

\subsection{Conservation of the two-point function}
\label{sec:Conservation of the two-point function}

In this appendix, we check explicitly that the Carrollian conservation laws derived in Section \ref{sec:sec:current conservation} are satisfied by the two-point function. 

\subsubsection{Lower multiplet}

Let us check conservation in the electric and magnetic branches separately. We write
$u=u_{12}$ and $z=z_{12}$ and suppress the insertion points, with the
first current evaluated at $x_1$ and the second at $x_2$. In both
branches $\langle\widehat{\mathcal J}_u\widehat{\mathcal J}_b\rangle=0$.
By~\eqref{second WI}, at separated spacetime points we must also have
\begin{equation}
 \partial_u\langle\widehat{\mathcal J}_u^{(2)}\widehat{\mathcal J}_b\rangle
 =\partial_z\langle\widehat{\mathcal J}_{\bar z}\widehat{\mathcal J}_b\rangle
 +\partial_{\bar z}\langle\widehat{\mathcal J}_z\widehat{\mathcal J}_b\rangle .
\end{equation}
The parent two-point function fixes the sum of the two pairings
$\langle\widehat{\mathcal J}_u^{(2)}\widehat{\mathcal J}_b\rangle+
 \langle\widehat{\mathcal J}_u\widehat{\mathcal J}_b^{(2)}\rangle$.
At separated points, only the first pairing contributes to its time derivative.

In the magnetic branch, the leading Ward identities give, at $z\neq0$,
\begin{equation}
 \langle\widehat{\mathcal J}_z\widehat{\mathcal J}_z\rangle
 =\frac{C_{\mathrm M}}{z^3\bar z},
 \qquad
 \langle\widehat{\mathcal J}_{\bar z}\widehat{\mathcal J}_z\rangle=0 .
\end{equation}
To obtain the mixed correlator, we use the boost Ward identity with
$T=\bar z$. At order $c^2$, it gives
\begin{equation}
 \bar z\,\partial_u
 \langle\widehat{\mathcal J}_u^{(2)}\widehat{\mathcal J}_z\rangle
 =-\langle\widehat{\mathcal J}_z\widehat{\mathcal J}_z\rangle .
\end{equation}
Here the correction on the second insertion drops out because
$\partial_u\widehat{\mathcal J}_u=0$ at separated points. Thus the
$u$-dependent part of
$\langle\widehat{\mathcal J}_u^{(2)}\widehat{\mathcal J}_z\rangle$
is $-C_{\mathrm M}u/(z^3\bar z^2)$. We can now check conservation
directly:
\begin{equation}
 \partial_u\langle\widehat{\mathcal J}_u^{(2)}
                   \widehat{\mathcal J}_z\rangle
 =-\frac{C_{\mathrm M}}{z^3\bar z^2}
 =\partial_{\bar z}\!\left(\frac{C_{\mathrm M}}{z^3\bar z}\right)
 =\partial_{\bar z}\langle\widehat{\mathcal J}_z
                          \widehat{\mathcal J}_z\rangle .
\end{equation}

In the electric branch, at $u\neq0$, the leading Ward identities give
\begin{equation}
 \langle\widehat{\mathcal J}_{\bar z}\widehat{\mathcal J}_z\rangle
 =\frac{C_{\mathrm E}}{u^2}\delta^{(2)}(z),
 \qquad
 \langle\widehat{\mathcal J}_z\widehat{\mathcal J}_z\rangle=0 .
\end{equation}
To obtain the mixed correlator, we again use the subleading Ward
identities. The boost $T=\bar z$ and rotation invariance imply that
the time-dependent part of the sum of the two order-$c^2$ mixed
pairings has the form $f(u)\partial_z\delta^{(2)}(z)$. With the second
insertion at the origin, the special conformal Ward identity for
$Y=z^2$ gives
\begin{equation}
 \bigl(uz\partial_u+z^2\partial_z+2z\bigr)
 \bigl[f(u)\partial_z\delta^{(2)}(z)\bigr]
 =-\frac{C_{\mathrm E}}{u}\delta^{(2)}(z).
\end{equation}
Using $z\partial_z\delta^{(2)}=-\delta^{(2)}$ and
$z^2\partial_z^2\delta^{(2)}=2\delta^{(2)}$, we obtain
$f'(u)=C_{\mathrm E}/u^2$. Thus the time-dependent part of the mixed
correlator is $-C_{\mathrm E}\partial_z\delta^{(2)}(z)/u$.

As in the magnetic branch, the pairing with the correction on the
second insertion has vanishing time derivative because
$\partial_u\widehat{\mathcal J}_u=0$ at separated points. We can
therefore check conservation directly:
\begin{equation}
 \partial_u\langle\widehat{\mathcal J}_u^{(2)}
                   \widehat{\mathcal J}_z\rangle
 =\frac{C_{\mathrm E}}{u^2}\partial_z\delta^{(2)}(z)
 =\partial_z\langle\widehat{\mathcal J}_{\bar z}
                    \widehat{\mathcal J}_z\rangle .
\end{equation}

In both branches, the check for $b=\bar z$ follows by exchanging $z$
and $\bar z$. For $b=u$, the leading mixed correlators vanish, while
the sum of the two order-$c^2$ temporal pairings is independent of $u$
in the magnetic branch and vanishes in the electric branch. Thus
both branches satisfy current conservation.

\subsubsection{Upper multiplet}

For the upper multiplet, $\rho_u=\rho_z+2=\rho_{\bar z}+2$, so all
three terms in the conservation law enter at the same order. We can
therefore check conservation directly on the leading two-point functions:
\begin{equation}
 -\partial_u\langle\widehat{\mathcal J}_u\widehat{\mathcal J}_b\rangle
 +\partial_z\langle\widehat{\mathcal J}_{\bar z}\widehat{\mathcal J}_b\rangle
 +\partial_{\bar z}\langle\widehat{\mathcal J}_z\widehat{\mathcal J}_b\rangle
 =0 .
\end{equation}
In the two branches obtained above from the global conformal Carrollian
Ward identities, all leading two-point functions with an angular index
vanish. The equation is therefore satisfied for $b=z,\bar z$. For
$b=u$, it reduces to
$\partial_u\langle\widehat{\mathcal J}_u\widehat{\mathcal J}_u\rangle=0$.

In the magnetic branch, at $z\neq0$, the Ward identities give
\begin{equation}
 \langle\widehat{\mathcal J}_u\widehat{\mathcal J}_u\rangle_{\mathrm M}
 =\frac{C_{uu}^{\mathrm M}}{z^2\bar z^2}.
\end{equation}
This correlator is independent of $u$, so conservation leaves
$C_{uu}^{\mathrm M}$ arbitrary.

In the electric branch, at $u\neq0$, the Ward identities allow
\begin{equation}
 \langle\widehat{\mathcal J}_u\widehat{\mathcal J}_u\rangle_{\mathrm E}
 =\frac{C_{uu}^{\mathrm E}}{u^2}\,\delta^{(2)}(z).
\end{equation}
Imposing current conservation gives
\begin{equation}
 0=-\partial_u
 \langle\widehat{\mathcal J}_u\widehat{\mathcal J}_u\rangle_{\mathrm E}
 =\frac{2C_{uu}^{\mathrm E}}{u^3}\,\delta^{(2)}(z),
 \qquad\Longrightarrow\qquad C_{uu}^{\mathrm E}=0 .
\end{equation}
Thus the conserved upper multiplet admits a magnetic two-point function,
while its leading electric two-point function vanishes at separated
times. This agrees with the factor $\Delta-2$ in the electric $uu$
correlator obtained from the parent CFT.

\section{Supplementary material for Section \ref{sec:spinning-correlators} }
\label{app:section3-calculations}

\subsection{Two-point function computation}
\label{app:2pt-computation}

We first integrate the spin-$s$ two-point function
\eqref{eq:2pt-spin-s-CFT} over the transverse plane at finite $c$.
This integral gives the coefficient of the delta function in the
electric limit. We then take the magnetic and electric limits for
the lower and upper multiplets, recovering
Eqs.~\eqref{eq:2pt-spin-s-opposite}, \eqref{eq:2pt-spin-s-equal}
and~\eqref{eq:2pt-spin-s-upper-temporal}.

Let $h_i=m_i-n_i$ be the helicity of the component at $x_i$.
The angular integral selects $h_1+h_2=0$. On the independent basis
$m_i n_i=0$, such a pair has $h=|h_1|=|h_2|$ and
$l_1=l_2=l=s-h$. Expanding the symmetric tracefree projector in
\eqref{eq:2pt-spin-s-CFT} gives the opposite-helicity component.
The second line gives the maximal equal-helicity component needed for
the magnetic limit.
\begin{align}
 \left\langle
 \mathcal T^\Delta_{h,l,0}(x_1)\mathcal T^\Delta_{0,l,h}(x_2)
 \right\rangle
 &=
 \frac{C_s(\Delta)(2c^2)^l}{\binom{2s}{l}}
 \sum_{r=0}^{l}(-1)^r
 \binom{l}{r}\binom{s+h}{r}
 \frac{(-c^2u_{12}^2)^{s-r}(2|z_{12}|^2)^r}
      {(x_{12}^2+i\eta)^{\Delta+s}},
 \nonumber\\
 \left\langle
 \mathcal T^\Delta_{s,0,0}(x_1)\mathcal T^\Delta_{s,0,0}(x_2)
 \right\rangle
 &=
 C_s(\Delta)\frac{(-2)^s\bar z_{12}^{\,2s}}
 {(x_{12}^2+i\eta)^{\Delta+s}} .
 \label{eq:app-2pt-finite-helicity}
\end{align}
The reflected components follow by exchanging $z_{12}$ and $\bar z_{12}$.
Here $x_{12}^2=-c^2u_{12}^2+2|z_{12}|^2$, and $i\eta$ denotes the
Feynman boundary value taken at fixed $c>0$.

With the measure $d^2z=d(\operatorname{Re}z)\,d(\operatorname{Im}z)$
of~\eqref{eq:2pt-scalar-branches}, the radial integral is
\begin{equation}
 \int_{\mathbb C}d^2z_{12}\,
 \frac{(2|z_{12}|^2)^r}{(x_{12}^2+i\eta)^{\Delta+s}}
 =
 \frac{\pi}{2}
 \frac{r!\,\Gamma(\Delta+s-r-1)}{\Gamma(\Delta+s)}
 (-c^2u_{12}^2+i\eta)^{1+r-\Delta-s}.
 \label{eq:app-2pt-radial-integral}
\end{equation}
Indeed, after the angular integral, setting $t=2|z_{12}|^2$
gives the measure $(\pi/2)\,dt$. The resulting beta integral
converges at infinity for $\operatorname{Re}(\Delta+s)>r+1$.
One obtains~\eqref{eq:app-2pt-radial-integral} by evaluating it
with a positive real argument in place of $-c^2u_{12}^2$ and then
continuing to $-c^2u_{12}^2+i\eta$. At
non-contact point, each term in the first line of
\eqref{eq:app-2pt-finite-helicity} thus contributes the same power
$(-c^2u_{12}^2+i\eta)^{1-\Delta}$. The Chu--Vandermonde identity gives
\begin{align}
 \sum_{r=0}^{s-h}(-1)^r
 \binom{s-h}{r}\binom{s+h}{r}
 \frac{r!\,\Gamma(\Delta+s-r-1)}{\Gamma(\Delta+s)}
 &=
 \frac{\displaystyle\prod_{r=h+1}^{s}(\Delta-r-1)}
      {\displaystyle\prod_{r=h}^{s}(\Delta+r-1)}
 \nonumber\\
 &=
 \frac{\Gamma(\Delta+h-1)\Gamma(\Delta-h-1)}
      {\Gamma(\Delta+s)\Gamma(\Delta-s-1)} .
 \label{eq:app-2pt-helicity-sum}
\end{align}
The empty product is one. At weights where individual gamma functions
have poles, the finite product specifies the cancellations.

The trace relation~\eqref{eq:2pt-spin-s-trace} gives
$\mathcal T^\Delta_{m,l,n}=(2c^2)^{-1}
  \mathcal T^\Delta_{m-1,l+2,n-1}$ when $m,n>0$.
Using it to restore any dependent components, we obtain the finite-$c$
transverse integral
\begin{align}
 &\int_{\mathbb C}d^2z_{12}\,
 \left\langle
 \mathcal T^\Delta_{m_1,l_1,n_1}(x_1)
 \mathcal T^\Delta_{m_2,l_2,n_2}(x_2)
 \right\rangle
 \nonumber\\
 &\qquad =
 \delta_{h_1,-h_2}\,
 \frac{\pi C_s(\Delta)(2c^2)^{(l_1+l_2)/2}}
      {2\binom{2s}{s-h}}\,
 (-c^2u_{12}^2+i\eta)^{1-\Delta}
 \frac{\displaystyle\prod_{r=h+1}^{s}(\Delta-r-1)}
      {\displaystyle\prod_{r=h}^{s}(\Delta+r-1)} .
 \label{eq:app-2pt-general-integral}
\end{align}
In the multiplet limits below we return to the independent components
$m_i n_i=0$. This restriction matters, since reconstructing a
dependent component from the trace relation introduces inverse powers
of $c$.

To see why~\eqref{eq:app-2pt-general-integral} suffices for the
leading electric limit, test a component of the two-point function,
denoted here by $G(c;u,z)$, against a smooth compactly supported
function $f(z,\bar z)$, with $u=u_{12}\ne0$ and $z=z_{12}$.
Setting $z=cw$ in~\eqref{eq:2pt-spin-s-CFT} gives
\begin{equation*}
 c^{2\Delta-2}\int_{\mathbb C} d^2z\,G(c;u,z)f(z,\bar z)
 =c^{l_1+l_2}\int_{\mathbb C}d^2w\,
   G(1;u,w)f(cw,c\bar w).
\end{equation*}
Each lower $u$ index supplies a factor of $c$ upon writing the
Cartesian time as $x^0=cu$. For $\operatorname{Re}\Delta>1$ the
large-$|w|$ tail is integrable, and near the light cone
$f(cw,c\bar w)$ converges smoothly to $f(0,0)$. The integral on
the right therefore tends to $f(0,0)\int d^2w\,G(1;u,w)$.
Consequently only the zeroth transverse moment can survive the
electric rescalings below. This argument fixes the weak limit in
the transverse plane at separated times.

\subsubsection{Lower multiplet}

All independent components have the same leading scaling,
$\mathcal T^\Delta_{m,l,n}
=c^{\rho_{\mathcal T}}(\widehat{\mathcal T}^\Delta_{m,l,n}
+\mathcal O(c^2))$. The magnetic and electric two-point rescaling
factors are therefore $1$ and $c^{2\Delta-2}$, respectively.

For the magnetic limit, take $\rho_{\mathcal T}=0$ and fix
$z_{12}\ne0$. A correlator with $l_1+l_2>0$ is
$\mathcal O(c^{l_1+l_2})$. When $l_1=l_2=0$, the opposite-helicity
component in~\eqref{eq:app-2pt-finite-helicity} is
$\mathcal O(c^{2s})$, while the equal-helicity component has a finite
limit. Thus
\begin{equation*}
 \lim_{c\to0}
 \left\langle
 \mathcal T^\Delta_{m_1,l_1,n_1}(x_1)
 \mathcal T^\Delta_{m_2,l_2,n_2}(x_2)
 \right\rangle
 =
 \delta_{l_1,0}\delta_{l_2,0}\delta_{h_1,h_2}\,
 \frac{(-1)^s C_s(\Delta)}{(2|z_{12}|^2)^\Delta}
 \left(\frac{\bar z_{12}}{z_{12}}\right)^{h_1},
\end{equation*}
in agreement with Eq.~\eqref{eq:2pt-spin-s-equal}.

For the electric limit, take $\rho_{\mathcal T}=1-\Delta$.
Multiplication of~\eqref{eq:app-2pt-general-integral} by
$c^{2\Delta-2}$ leaves a factor $c^{l_1+l_2}$. Only $l_1=l_2=0$
survives, and the angular integral pairs opposite helicities. With
$h=s$, the product in~\eqref{eq:app-2pt-helicity-sum} reduces to
$1/(\Delta+s-1)$. Hence
\begin{equation*}
 \lim_{c\to0}c^{2\Delta-2}
 \left\langle
 \mathcal T^\Delta_{m_1,l_1,n_1}(x_1)
 \mathcal T^\Delta_{m_2,l_2,n_2}(x_2)
 \right\rangle
 =
 \delta_{l_1,0}\delta_{l_2,0}\delta_{h_1,-h_2}\,
 \frac{\pi C_s(\Delta)}{2(\Delta+s-1)}
 \frac{\delta^{(2)}(z_{12})}{(-u_{12}^2+i\eta)^{\Delta-1}},
\end{equation*}
as in Eq.~\eqref{eq:2pt-spin-s-opposite}.

\subsubsection{Upper multiplet}

For the upper multiplet,
$\mathcal T^\Delta_{m,l,n}
=c^{\rho_{\mathcal T}+2l}(\widehat{\mathcal T}^\Delta_{m,l,n}
+\mathcal O(c^2))$ on the independent basis.
The magnetic choice $\rho_{\mathcal T}=-s$ gives the two-point
rescaling factor $c^{2s-2(l_1+l_2)}$. At fixed $z_{12}\ne0$ the
rescaled correlator is $\mathcal O(c^{2s-l_1-l_2})$, so only
$l_1=l_2=s$ can survive. Setting $h=0$ and $l=s$ in
\eqref{eq:app-2pt-finite-helicity}, only the term $r=s$ survives
the rescaling. Using $2^s/\binom{2s}{s}=s!/(2s-1)!!$, we find
\begin{equation*}
 \lim_{c\to0}c^{2s-2(l_1+l_2)}
 \left\langle
 \mathcal T^\Delta_{m_1,l_1,n_1}(x_1)
 \mathcal T^\Delta_{m_2,l_2,n_2}(x_2)
 \right\rangle
 =
 \delta_{l_1,s}\delta_{l_2,s}\,
 \frac{(-1)^s s!\,C_s(\Delta)}
      {(2s-1)!!\,(2|z_{12}|^2)^\Delta}.
\end{equation*}

The electric choice $\rho_{\mathcal T}=1-\Delta-s$ gives the
rescaling factor $c^{2\Delta+2s-2-2(l_1+l_2)}$.
The test-function integral now carries the factor $c^{2s-l_1-l_2}$,
so again only $l_1=l_2=s$ can survive. Setting $h=0$
in~\eqref{eq:app-2pt-general-integral} gives
\begin{align*}
 &\lim_{c\to0}c^{2\Delta+2s-2-2(l_1+l_2)}
 \left\langle
 \mathcal T^\Delta_{m_1,l_1,n_1}(x_1)
 \mathcal T^\Delta_{m_2,l_2,n_2}(x_2)
 \right\rangle
 \\
 &\qquad=
 \delta_{l_1,s}\delta_{l_2,s}\,
 \frac{\pi s!\,C_s(\Delta)}{2(2s-1)!!}
 \frac{\Gamma(\Delta-1)^2}
      {\Gamma(\Delta-s-1)\Gamma(\Delta+s)}
 \frac{\delta^{(2)}(z_{12})}{(-u_{12}^2+i\eta)^{\Delta-1}} .
\end{align*}
These are the two branches of Eq.~\eqref{eq:2pt-spin-s-upper-temporal}.
At the conserved weight $\Delta=s+1$ ($s\ge1$), the upper electric
coefficient vanishes at $u_{12}\ne0$, whereas the lower opposite-helicity
coefficient remains finite. The weak limit used here makes no claim
about contact terms at full spacetime coincidence.

\subsection{Three-point function computation}
\label{app:3pt-computation}

We give the intermediate steps in the electric projection of the
Yang--Mills and $F^3$ three-point functions. We integrate over
$z_{12}$ and $z_{31}$ at fixed $c$, $u_i$ and distinct $\bar z_i$
as in~\eqref{eq:3pt-transverse-integral}. The electric correlators
on this branch are supported at $z_1=z_2=z_3$. At the conserved-current point
$\Delta_i=2$, the all-plus Yang--Mills projection has vanishing zeroth
and first transverse moments. For the mixed-helicity $F^3$ projection,
the electrically rescaled zeroth moment is of order $c^2$.

% Retain the existing Scalar transverse integral subsection here.
% The four tensor subsections below follow its derivation of K_c.

\subsubsection{Yang--Mills tensor structure}
\label{app:YM-tensor}

For $(\varepsilon_1,\varepsilon_2,\varepsilon_3)
=(\partial_{\bar z},\partial_z,\partial_z)$,
Eqs.~\eqref{eq:Hij} and~\eqref{eq:Vijk} give
\begin{align}
 V_1&=-\frac{z_{12}x_{31}^2+z_{31}x_{12}^2}{x_{23}^2},
 &H_{23}&=-2\bar z_{23}^2,\nonumber\\
 V_2&=\frac{\bar z_{12}\bar z_{23}}{\bar z_{31}}
       -\frac{c^2U^2}{\bar z_{31}x_{31}^2},
 &H_{31}&=-c^2u_{31}^2,\nonumber\\
 V_3&=\frac{\bar z_{23}\bar z_{31}}{\bar z_{12}}
       -\frac{c^2U^2}{\bar z_{12}x_{12}^2},
 &H_{12}&=-c^2u_{12}^2 .
 \label{eq:app-3pt-mixed-blocks}
\end{align}
Here $U=u_1\bar z_{23}+u_2\bar z_{31}+u_3\bar z_{12}$.
We used $z_{12}+z_{23}+z_{31}=0$ and the identity
\begin{equation*}
 \sum_{\mathrm{cyc}}\frac{x_{ij}^2}{\bar z_{ij}}
 =-c^2\sum_{\mathrm{cyc}}\frac{u_{ij}^2}{\bar z_{ij}}
 =\frac{c^2U^2}{\bar z_{12}\bar z_{23}\bar z_{31}} .
\end{equation*}
We first perform the kernel shifts at $U\ne0$. The resulting inverse
powers of $U$ carry the common boundary value
$U+i\eta\,\operatorname{sgn}(\bar z_{23})$ of
Eq.~\eqref{eq:master-integral}.

Substituting $2\bar z_{ij}z_{ij}=x_{ij}^2+c^2u_{ij}^2$ in $V_1$
reduces its integral to three scalar kernels,
\begin{align}
 &\int_K\frac{V_1\,dz_{12}\,dz_{31}}
                 {\prod_{\mathrm{cyc}}(x_{ij}^2)^{p_{ij}}}
 =\frac{\bar z_{23}}{2\bar z_{12}\bar z_{31}}
   K_c(p_{12}-1,p_{23}+1,p_{31}-1)\nonumber\\
 &\qquad-\frac{c^2u_{12}^2}{2\bar z_{12}}
   K_c(p_{12},p_{23}+1,p_{31}-1)
 -\frac{c^2u_{31}^2}{2\bar z_{31}}
   K_c(p_{12}-1,p_{23}+1,p_{31}) .
 \label{eq:app-3pt-mixed-V1}
\end{align}
The inverse intervals in $V_2$ and $V_3$ raise the corresponding
exponents by one. For instance, Eq.~\eqref{eq:master-integral}
implies
\begin{equation}
 p_{12}c^2U^2\,K_c(p_{12}+1,p_{23},p_{31})
 =(p_{12}+p_{23}+p_{31}-2)\bar z_{23}\bar z_{31}\,
 K_c(p_{12},p_{23},p_{31}),
 \label{eq:app-3pt-kernel-shifts}
\end{equation}
together with its cyclic permutations.

For the spin-one weights, write
$A=\tau_{12}+\tau_{23}+\tau_{31}-3=(\sum_i\Delta_i-3)/2$,
as in Eq.~\eqref{eq:YM-general-coefficients}. The scalar kernel with
arguments $(\tau_{12},\tau_{23},\tau_{31})$ then contains
$\Gamma(A+1)$. Summing $V_1V_2V_3+\sum_{\mathrm{cyc}}V_iH_{jk}$ and
including the vertex coefficient in~\eqref{eq:YM-conformal-three-point}
gives
\begin{align}
 F_c={}&\frac32\kappa_{\mathrm{YM}}
 \mathcal N_{\Delta_1,\Delta_2,\Delta_3}^{(1,1,1)}
 K_c(\tau_{12},\tau_{23},\tau_{31})
 \frac{c^2\bar z_{23}}{A\bar z_{12}\bar z_{31}}
 \nonumber\\
 &\times\left[
 XU^2+\frac12\left(
 Z u_{31}^2\bar z_{12}^2+H u_{12}^2\bar z_{31}^2\right)
 \right],
 \label{eq:Fbarzz}
\end{align}
with $X,Z,H$ as in Eq.~\eqref{eq:YM-general-coefficients}.
As in the main text, general weights describe the formal continuation
of the tensor structure.

At $\Delta_i=2$, $A=\tau_{12}=\tau_{23}=\tau_{31}=3/2$.
For example, the first shifted kernel in~\eqref{eq:app-3pt-mixed-V1}
is
\begin{equation*}
 K_c(\tfrac12,\tfrac52,\tfrac12)
 =\frac{\Gamma(\tfrac32)^4}{\Gamma(\tfrac12)^2\Gamma(\tfrac52)^2}
   \frac{c^2U^2}{\bar z_{23}^2}\,
   K_c(\tfrac32,\tfrac32,\tfrac32)
 =\frac{c^2U^2}{9\bar z_{23}^2}\,
   K_c(\tfrac32,\tfrac32,\tfrac32).
\end{equation*}
Applying the same shifts to the two parts of the tensor structure gives
\begin{align}
 &\int_K\frac{V_1V_2V_3\,dz_{12}\,dz_{31}}
                 {\prod_{\mathrm{cyc}}(x_{ij}^2)^{3/2}}
 =\frac{c^2\bar z_{23}}{\bar z_{12}\bar z_{31}}
 K_c(\tfrac32,\tfrac32,\tfrac32)
 \left[\frac59U^2-u_{12}^2\bar z_{31}^2-u_{31}^2\bar z_{12}^2\right],
 \label{eq:app-3pt-mixed-VVV}\\
 &\int_K\frac{\bigl(\sum_{\mathrm{cyc}}V_iH_{jk}\bigr)\,dz_{12}\,dz_{31}}
                 {\prod_{\mathrm{cyc}}(x_{ij}^2)^{3/2}}
 =\frac{c^2\bar z_{23}}{\bar z_{12}\bar z_{31}}
 K_c(\tfrac32,\tfrac32,\tfrac32)
 \left[-\frac19U^2+u_{12}^2\bar z_{31}^2+u_{31}^2\bar z_{12}^2\right].
 \label{eq:app-3pt-mixed-VH}
\end{align}
The $u_{12}^2$ and $u_{31}^2$ terms cancel in their sum, leaving
$4U^2/9$ in the square bracket. Since
\begin{equation*}
 K_c(\tfrac32,\tfrac32,\tfrac32)
 =\frac{6\pi}{c^5}
 \frac{\bar z_{12}\bar z_{23}\bar z_{31}}
      {\bigl(U+i\eta\,\operatorname{sgn}(\bar z_{23})\bigr)^5}
 \Theta(\bar z_{12}\bar z_{31}),
\end{equation*}
the electric extraction~\eqref{eq:carr-3pt-def} gives
\begin{align}
 &\left\langle\widehat{\mathcal J}_{\bar z}^{2}(x_1)
 \widehat{\mathcal J}_{z}^{2}(x_2)\widehat{\mathcal J}_{z}^{2}(x_3)
 \right\rangle_{K,\mathrm{el}}
 =\left[\lim_{c\to0}c^3 F_c\right]\delta(z_{12})\delta(z_{31})
 \nonumber\\
 &\qquad=4\pi\kappa_{\mathrm{YM}}\mathcal N_{2,2,2}^{(1,1,1)}
 \frac{\bar z_{23}^{\,2}}
      {\bigl(U+i\eta\,\operatorname{sgn}(\bar z_{23})\bigr)^3}
 \,\Theta(\bar z_{12}\bar z_{31})\delta(z_{12})\delta(z_{31}),
\end{align}
in agreement with Eq.~\eqref{eq:YM-Delta2-Carrollian-limit}.
The factor $4\pi$ includes the $3/2$ in the Yang--Mills vertex.

\subsubsection{All-plus Yang--Mills projection}
\label{app:ym-all-plus-direct}

For $\varepsilon_i=\partial_z$ at all three insertions,
\begin{equation*}
 V_i=\frac{\bar z_{ij}\bar z_{ki}}{\bar z_{jk}}
        -\frac{c^2U^2}{\bar z_{jk}x_{jk}^2},
 \qquad H_{jk}=-2\bar z_{jk}^2 ,
 \qquad (i,j,k)\ \text{cyclic}.
\end{equation*}
Expanding the product and using
$\sum_{\mathrm{cyc}} x_{ij}^2/\bar z_{ij}
 =c^2U^2/(\bar z_{12}\bar z_{23}\bar z_{31})$ gives
\begin{align}
 V_1V_2V_3&=\bar z_{12}\bar z_{23}\bar z_{31}
              -c^2U^2\sum_{\mathrm{cyc}}\frac{\bar z_{ij}}{x_{ij}^2},
 \nonumber\\
 \sum_{\mathrm{cyc}}V_iH_{jk}
 &=-6\bar z_{12}\bar z_{23}\bar z_{31}
              +2c^2U^2\sum_{\mathrm{cyc}}\frac{\bar z_{ij}}{x_{ij}^2}.
 \label{eq:app-3pt-all-plus-blocks}
\end{align}
The kernel shift~\eqref{eq:app-3pt-kernel-shifts} therefore yields
\begin{align}
 &\int_K\frac{\bigl(V_1V_2V_3+\sum_{\mathrm{cyc}}V_iH_{jk}\bigr)
                   \,dz_{12}\,dz_{31}}
                 {\prod_{\mathrm{cyc}}(x_{ij}^2)^{p_{ij}}}
 =\bar z_{12}\bar z_{23}\bar z_{31}\,K_c(p_{12},p_{23},p_{31})
 \nonumber\\
 &\hspace{32mm}\times
 \left[-5+(p_{12}+p_{23}+p_{31}-2)
                  \sum_{\mathrm{cyc}}\frac{1}{p_{ij}}\right].
 \label{eq:app-ym-plus-general-moment}
\end{align}
At the conserved point the bracket vanishes with $p_{ij}=3/2$.
It also vanishes if one exponent is lowered to $1/2$, since
\begin{equation*}
 -5+\frac52\left(\frac23+\frac23+\frac23\right)=0,
 \qquad
 -5+\frac32\left(2+\frac23+\frac23\right)=0 .
\end{equation*}
The first equality makes the zeroth transverse moment $F_c$ vanish
for every $c>0$. The second also makes both first moments vanish.
Indeed, inserting $2\bar z_{ij}z_{ij}=x_{ij}^2+c^2u_{ij}^2$ expresses
each first moment in terms of the two vanishing zeroth moments, giving
\begin{equation*}
 \int_K\frac{z_{ij}\bigl(V_1V_2V_3+\sum_{\mathrm{cyc}}V_iH_{jk}\bigr)
                      \,dz_{12}\,dz_{31}}
                 {\prod_{\mathrm{cyc}}(x_{ij}^2)^{3/2}}
 =0,\qquad ij=12,31 .
\end{equation*}
The first-moment check matters here because the electrically rescaled
all-plus zeroth moment is generically of order $c^{-2}$ before the
conserved-weight cancellation. With $z_{ij}=c^2w_{ij}$, a first
moment could therefore have contributed at order $c^0$. At
$\Delta_i=2$ both cancellations hold, giving
\begin{equation}
 \left\langle\prod_{i=1}^{3}\widehat{\mathcal J}_z^{2}(x_i)
 \right\rangle_{K,\mathrm{el}}=0 .
 \label{eq:app-e-ym-plus-final}
\end{equation}
This is a statement about the integrated electric projection.
The all-plus tensor numerator itself need not vanish at finite $c$.

\subsubsection{All-plus \texorpdfstring{$F^3$}{F3} projection}
\label{app:F3-tensor-structure}

For $F^3$, the same building blocks~\eqref{eq:app-3pt-all-plus-blocks}
enter with a relative coefficient of five. Their sum is
\begin{equation*}
 5V_1V_2V_3+\sum_{\mathrm{cyc}}V_iH_{jk}
 =-\bar z_{12}\bar z_{23}\bar z_{31}
   -3c^2U^2\sum_{\mathrm{cyc}}\frac{\bar z_{ij}}{x_{ij}^2}.
\end{equation*}
Including the vertex coefficient $3c^2\kappa_{F^3}\mathcal N^{(1,1,1)}$
of Eq.~\eqref{eq:3pt-F3} and using~\eqref{eq:app-3pt-kernel-shifts},
we obtain
\begin{align}
 F_c={}&3c^2\kappa_{F^3}\mathcal N_{\Delta_1,\Delta_2,\Delta_3}^{(1,1,1)}
 \bar z_{12}\bar z_{23}\bar z_{31}\,K_c(\tau_{12},\tau_{23},\tau_{31})
 \nonumber\\
 &\times\left[-1-3(A+1)\sum_{\mathrm{cyc}}\frac1{\tau_{ij}}\right].
 \label{eq:F3-general-result}
\end{align}
The bracket is $X_{F^3}$ in Eq.~\eqref{eq:F3-general-coefficient},
since $A+1=\tau_{23}+\Delta_1-1$ and cyclically.
At $\Delta_i=2$ it equals $-1-3(5/2)(3\times2/3)=-16$.
Consequently,
\begin{align}
 &\left\langle\prod_{i=1}^{3}\widehat{\mathcal J}_z^{2}(x_i)
 \right\rangle_{K,\mathrm{el}}
 =\left[\lim_{c\to0}c^3F_c\right]\delta(z_{12})\delta(z_{31})
 \nonumber\\
 &\qquad=-288\pi\kappa_{F^3}\mathcal N_{2,2,2}^{(1,1,1)}
 \frac{(\bar z_{12}\bar z_{23}\bar z_{31})^2}
      {\bigl(U+i\eta\,\operatorname{sgn}(\bar z_{23})\bigr)^5}
 \Theta(\bar z_{12}\bar z_{31})\delta(z_{12})\delta(z_{31}),
\end{align}
as in Eq.~\eqref{eq:Fzzz}.

\subsubsection{Mixed-helicity \texorpdfstring{$F^3$}{F3} projection}
\label{app:f3-mixed-direct}

For $(\partial_{\bar z},\partial_z,\partial_z)$ at $\Delta_i=2$,
multiply~\eqref{eq:app-3pt-mixed-VVV} by five and
add~\eqref{eq:app-3pt-mixed-VH}. Including the $F^3$ vertex gives
\begin{align}
 F_c={}&3c^2\kappa_{F^3}\mathcal N_{2,2,2}^{(1,1,1)}
 \frac{c^2\bar z_{23}}{\bar z_{12}\bar z_{31}}
 K_c(\tfrac32,\tfrac32,\tfrac32)
 \left[\frac83 U^2-4\bigl(u_{12}^2\bar z_{31}^2+
                               u_{31}^2\bar z_{12}^2\bigr)\right]
 \nonumber\\
 ={}&\frac{3\pi\kappa_{F^3}\mathcal N_{2,2,2}^{(1,1,1)}}{c}
 \Theta(\bar z_{12}\bar z_{31})\,\bar z_{23}^2
 \left[\frac{16}{U^3}
       -24\frac{u_{12}^2\bar z_{31}^2+u_{31}^2\bar z_{12}^2}{U^5}
 \right],
 \label{eq:app-e-f3-mixed-result}
\end{align}
with the common boundary prescription specified above.
The finite-$c$ moment is generically nonzero and scales as $c^{-1}$.
After electric rescaling, $c^3F_c=\mathcal O(c^2)$, so
\begin{equation}
 \left\langle\widehat{\mathcal J}_{\bar z}^{2}(x_1)
 \widehat{\mathcal J}_z^{2}(x_2)\widehat{\mathcal J}_z^{2}(x_3)
 \right\rangle_{K,\mathrm{el}}=0 .
 \label{eq:app-e-f3-mixed-final}
\end{equation}
The suppression also follows at generic nonsingular weights by setting
$z_{ij}=c^2w_{ij}$ at fixed $\bar z_i$ and $u_i$. All-plus $V_i$ and
$H_{jk}$ are of order $c^0$. Changing one polarisation from
$\partial_z$ to $\partial_{\bar z}$ supplies an extra $c^2$ in each
term of the numerator, as seen in~\eqref{eq:app-3pt-mixed-blocks}.
With one or two $\partial_{\bar z}$ polarisations the electric
rescaling therefore leaves a factor $c^2$ or $c^4$, respectively.
Exchanging $z$ and $\bar z$ gives the parity-conjugate results on the
other branch.

\section*{References}
\bibliographystyle{style}
\renewcommand\refname{\vskip -1.3cm}%removes the title of the references
\bibliography{references.bib}

\end{document}